\documentclass[%
reprint,
superscriptaddress,
nobibnotes,
nofootinbib,
prl,
floatfix,
amsmath,
raggedbottom,
amssymb,
aps]{revtex4-2}

\usepackage{graphicx}
\usepackage{rotating}
\usepackage{amsmath,amssymb,mathtools}
\usepackage{bbm}
\usepackage{subfigure}
\usepackage{color}
\usepackage[dvipsnames]{xcolor}
\usepackage{multirow}
\usepackage{braket}
\usepackage{tikz}
\usepackage{silence}
\usepackage{booktabs}          
\usepackage{hyperref}
\usepackage{numprint}
\usepackage{todonotes}
\hypersetup{colorlinks, 
	linkcolor={blue!75!black!80!yellow},
	citecolor={blue!75!black!80!yellow}, 
	urlcolor={blue!75!black!80!yellow}
	}

\usepackage{array}
\newcommand{\PreserveBackslash}[1]{\let\temp=\\#1\let\\=\temp}
\newcolumntype{C}[1]{>{\PreserveBackslash\centering}p{#1}}
\newcolumntype{R}[1]{>{\PreserveBackslash\raggedleft}p{#1}}
\newcolumntype{L}[1]{>{\PreserveBackslash\raggedright}p{#1}}

\newcommand{\kcal}{\,kcal\,mol$^{-1}$}
\newcommand{\Soo}{\langle S^2\rangle}

\newcommand{\panellabel}[1]{\par\noindent{\sffamily\bfseries #1}\par\nobreak\vspace{1pt}}

\makeatletter \renewcommand\@make@capt@title[2]{%
\@ifx@empty\float@link{\@firstofone}{\expandafter\href\expandafter{\float@link}}%
\sffamily{\textbf{#1}}\@caption@fignum@sep#2 }

\usepackage{microtype}
\begin{document}
\setcounter{secnumdepth}{2}

\author{Janko \v{C}ivi\'{c}}
\thanks{These authors contributed equally to this work.}
\affiliation{\fontsize{10pt}{10pt}\selectfont Algorithmiq S.r.l., c/o STLex Via della Chiusa 15 20123 Milano Italy}
\affiliation{\fontsize{10pt}{10pt}\selectfont Department of Chemistry, KU Leuven – Celestijnenlaan 200F, Box 2404, 3001 Leuven, Belgium.}

\author{Fabian Langkabel}
\thanks{These authors contributed equally to this work.}
\affiliation{\fontsize{10pt}{10pt}\selectfont Algorithmiq S.r.l., c/o STLex Via della Chiusa 15 20123 Milano Italy}

\author{Pi A. B. Haase}
\thanks{These authors contributed equally to this work.}
\affiliation{\fontsize{10pt}{10pt}\selectfont Algorithmiq S.r.l., c/o STLex Via della Chiusa 15 20123 Milano Italy}

\author{{\"O}zlem Salehi}
\affiliation{\fontsize{10pt}{10pt}\selectfont Algorithmiq S.r.l., c/o STLex Via della Chiusa 15 20123 Milano Italy}

\author{Adam Glos}
\affiliation{\fontsize{10pt}{10pt}\selectfont Algorithmiq S.r.l., c/o STLex Via della Chiusa 15 20123 Milano Italy}

\author{Fabio Tarocco}
\affiliation{\fontsize{10pt}{10pt}\selectfont Algorithmiq S.r.l., c/o STLex Via della Chiusa 15 20123 Milano Italy}

\author{Cecilia Chiaracane}
\affiliation{\fontsize{10pt}{10pt}\selectfont Algorithmiq S.r.l., c/o STLex Via della Chiusa 15 20123 Milano Italy}

\author{Caterina Foti}
\affiliation{\fontsize{10pt}{10pt}\selectfont Algorithmiq S.r.l., c/o STLex Via della Chiusa 15 20123 Milano Italy}

\author{Daniele Sartori}
\affiliation{\fontsize{10pt}{10pt}\selectfont Uppsala Monitoring Centre, Uppsala, Sweden}

\author{Jeremy N. Harvey}
\affiliation{\fontsize{10pt}{10pt}\selectfont Department of Chemistry, KU Leuven – Celestijnenlaan 200F, Box 2404, 3001 Leuven, Belgium.}

\author{Stefan Knecht}
\affiliation{\fontsize{10pt}{10pt}\selectfont Algorithmiq S.r.l., c/o STLex Via della Chiusa 15 20123 Milano Italy}

\author{Fabijan Pavo\v{s}evi\'{c}}
\email[Corresponding author: ]{fabijan.pavosevic@algorithmiq.tech}
\affiliation{\fontsize{10pt}{10pt}\selectfont Algorithmiq S.r.l., c/o STLex Via della Chiusa 15 20123 Milano Italy}

\date{\today}

\title[]
{From Enzyme Modeling to Fault-Tolerant Quantum Computing: A Case Study of Warfarin Metabolism by CYP2C9}

\begin{abstract}
\noindent

Predicting drug metabolism from first principles remains a major challenge in pharmaceutical research, owing to the complex electronic structure of catalytic centers and their interplay with the protein environment. Here we establish an end-to-end classical--quantum computational framework for cytochrome P450-mediated drug metabolism, using warfarin hydroxylation by CYP2C9 as a pharmacologically relevant example. Large-scale coupled-cluster calculations yield an electronic activation barrier of 20.17\kcal, close to activation free energies inferred from experimental kinetics. Density matrix renormalization group calculations spanning 100 active orbitals reveal substantial multiconfigurational character and demonstrate the importance of electron correlation beyond the active space. Combining these complementary approaches yields reaction barriers largely insensitive to active-space size. Classically optimized 100-qubit circuits achieve squared overlaps exceeding 91\% with correlated reference states using fewer than 6000 $T$ gates. Our findings establish a stringent classical benchmark for quantum computational advantage and provide a foundation for integrating fault-tolerant quantum computing into predictive drug metabolism.

\end{abstract}

\maketitle

\section{Introduction}
\label{Section:Introduction}


Drug metabolism is a major determinant of drug exposure, efficacy and safety, and its prediction is central to pharmaceutical research and development~\cite{zanger2013cytochrome,rydberg2014use}. Cytochrome P450 (CYP) enzymes are the principal catalysts of oxidative drug metabolism, mediating the biotransformation of a large proportion of clinically used drugs~\cite{guengerich2008cytochrome,zanger2013cytochrome,rendic2015survey}. They catalyze diverse chemical transformations, including hydroxylation, epoxidation, heteroatom oxidation and dealkylation~\cite{meunier2004mechanism,denisov2005structure,shaik2005theoretical}. Although these reactions generally facilitate drug elimination, they can also generate reactive or toxic metabolites~\cite{guengerich2008cytochrome}.

\begin{figure}[!tbp]
\centering
\includegraphics[width=\columnwidth]{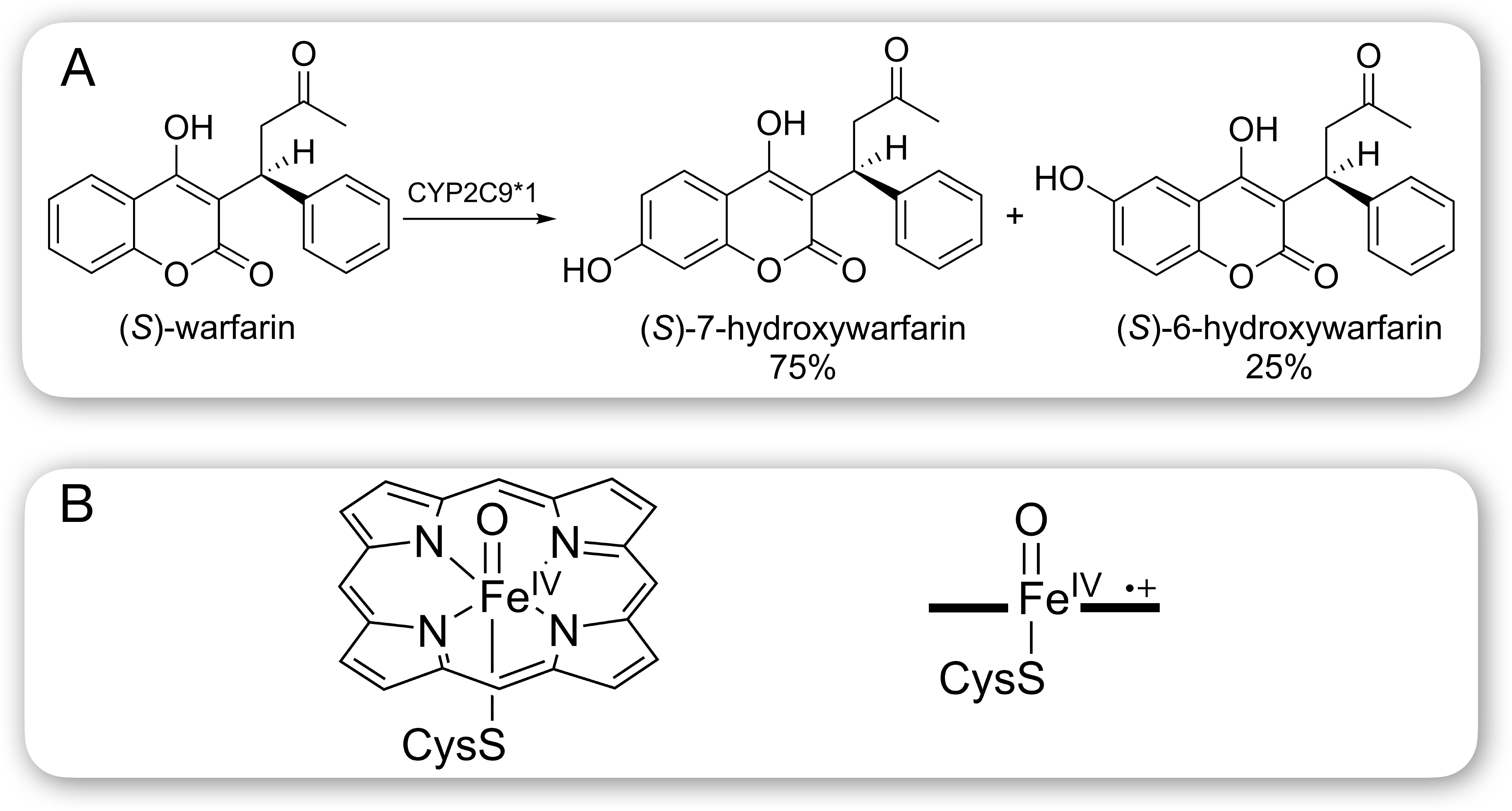}
\caption{\textbf{A}, Hydroxylation of ($S$)-warfarin by wild-type CYP2C9*1 gives predominantly
($S$)-7-hydroxywarfarin ($\approx$75\%) and, as the minor product, ($S$)-6-hydroxywarfarin
($\approx$25\%)~\cite{kaminsky1997human}. \textbf{B}, Compound~I of cytochrome~P450,
[(Por$^{\bullet+}$)Fe$^{\mathrm{IV}}${=}O(Cys-S$^{-}$)]. Left: structure with the porphyrin side
chains omitted for clarity. Right: schematic representation, with the porphyrin drawn as a bold
line.}
\label{fig:system}
\end{figure}

Among the major human drug-metabolizing CYP isoforms, CYP2C9 is responsible for the metabolism of
approximately 15--18\% of clinically used drugs, including warfarin, phenytoin, diclofenac,
ibuprofen and tolbutamide~\cite{rettie2005clinical,maekawa2017structural,gill1999effect}. Warfarin
is of particular interest because of its narrow therapeutic index: insufficient anticoagulation
increases the risk of thromboembolic events, whereas excessive anticoagulation can lead to serious
bleeding~\cite{aithal1999association,johnson2017cpic}. The more pharmacologically active
(\textit{S})-enantiomer of warfarin is metabolized predominantly by CYP2C9 through aromatic
hydroxylation, with 7-hydroxywarfarin as the major product and 6-hydroxywarfarin as the minor one,
as summarized in Fig.~\ref{fig:system}A~\cite{rettie1992hydroxylation,kaminsky1997human}. Genetic
variation in CYP2C9 can substantially alter this metabolism. In particular, the CYP2C9*2 and CYP2C9*3 variants exhibit reduced activity toward warfarin relative to wild type CYP2C9*1, contributing to interindividual differences in warfarin metabolism and dose requirements~\cite{aithal1999association,kirchheiner2005clinical,du2016functional,johnson2017cpic}; the frequencies of these alleles also differ markedly between
populations~\cite{Zhou2023CYP2C9}.

Accurate prediction of CYP-mediated reaction energetics requires accounting for both the protein environment and the complex electronic structure of the reactive center. Whereas isolated Compound~I models favor C$_6$ attack, QM/MM calculations incorporating the CYP2C9 environment favor C$_7$, in agreement with experiment~\cite{lonsdale2013qmmm}, illustrating the importance of environmental effects~\cite{warshel1976theoretical,senn2009qmmm,shaik2010p450,lonsdale2012practical}. Compound~I, which electronic structure is particularly challenging, consists of an iron(IV)--oxo unit, a porphyrin radical cation and an axial cysteinate ligand (Fig.~\ref{fig:system}B)~\cite{rittle2010cytochrome}, giving rise to three effectively unpaired electrons and low-lying doublet and quartet states~\cite{schoneboom2002elusive,shaik2005theoretical,harvey2006qmmm,shaik2010p450}. Although density functional theory is widely employed to investigate P450 reactivity~\cite{bathelt2003aromatic,bathelt2008qmmm,lai2016hydrogen,rydberg2014use}, the resulting barriers depend strongly on the functional, dispersion corrections and treatment of static correlation~\cite{lonsdale2010inclusion,lonsdale2012effects,chen2011multireference}.

Correlated wave-function methods provide a systematically improvable description of electronic structure. Coupled-cluster theory offers a hierarchy of approximations for recovering electron correlation~\cite{cizek1966correlation,purvis1982full,bartlett2007coupled}, while the density matrix renormalization group (DMRG) enables multiconfigurational calculations beyond the reach of exact diagonalization~\cite{white1992density,white1999abinitio,chan2011density,baiardi2020density}, with computational costs governed by the bond dimension and orbital entanglement~\cite{goings2022reliably}. Accurate reaction energetics, however, require a balanced description of electron correlation within and outside the active space for both the reactant and transition state.

Quantum computing offers a potential route toward solving electronic-structure problems beyond classical capabilities~\cite{aspuru2005simulated,cao2019quantum,bauer2020quantum}. Previous quantum resource estimates for P450 considered isolated active-site models without substrates~\cite{goings2022reliably}, while quantum simulations of chemical reactions have focused on smaller molecules~\cite{liepuoniute2024simulation,zhao2025quantum}. Extending these studies to realistic enzymatic reactions requires chemically representative Hamiltonians and efficient preparation of correlated initial states. The latter is particularly important for fault-tolerant quantum phase estimation (QPE)~\cite{kitaev1995quantum,abrams1999quantum,lee2021even}, whose success probability depends on the squared overlap between the initial state and the target eigenstate~\cite{tubman2018postponing,lee2023evaluating,fomichev2024initial}.

\begin{figure*}[!t]
\centering
\includegraphics[width=\textwidth]{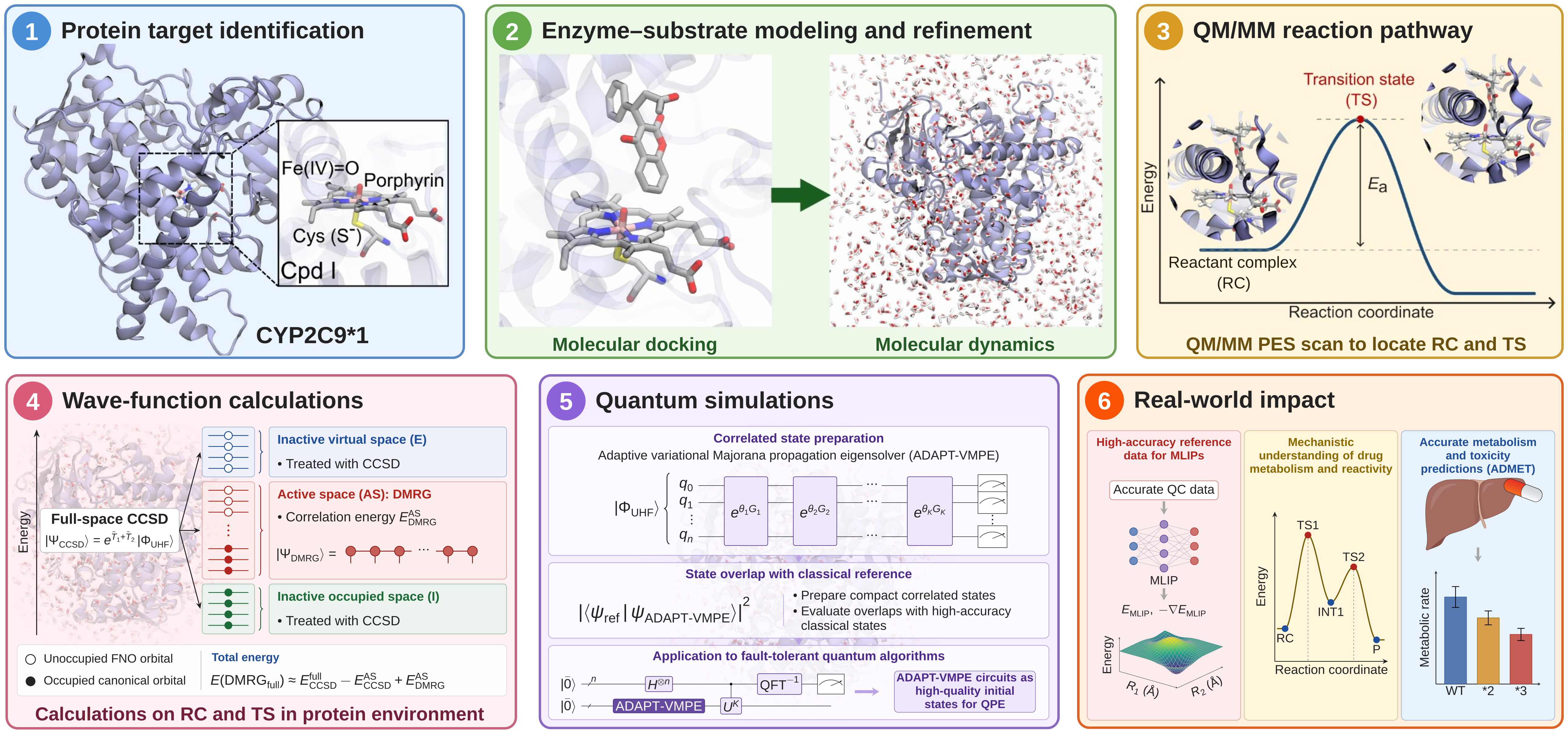}
\caption{\textbf{End-to-end workflow, from enzyme modeling to fault-tolerant quantum resource analysis.}
(1) The CYP2C9*1 model with the Compound~I center;
(2) enzyme--substrate modeling by docking and molecular dynamics;
(3) QM/MM scans along the O$_{\mathrm{oxo}}$--C$_7$ coordinate locating the reactant complex (RC) and transition state (TS);
(4) correlated wave-function calculations, combining full-space coupled-cluster benchmarks with two complementary active-space selection strategies: systematically enlarged Fermi-level-based active spaces and chemically motivated active spaces;
(5) correlated state preparation with ADAPT-VMPE for the Fermi-level-based Hamiltonians, overlap evaluation against DMRG references, and fault-tolerant cost analysis;
(6) the applications the workflow is intended to serve.}
\label{fig:workflow}
\end{figure*}

Here, we investigate the C$_7$ hydroxylation of ($S$)-warfarin by CYP2C9 Compound~I, integrating enzyme modeling, high-level classical electronic-structure calculations and fault-tolerant quantum resource analysis (Fig.~\ref{fig:workflow}). We establish protein-embedded electronic-structure benchmarks for the reactant complex (RC) and transition state (TS) using large-scale coupled-cluster and DMRG calculations. Two complementary active-space selection strategies are employed: a systematically enlarged Fermi-level-based series for assessing composite electronic-structure approaches and quantum resource scaling, and a chemically motivated series for investigating multiconfigurational character and the computational limits of classical methods. Using the Fermi-level-based Hamiltonians, we construct compact correlated initial states with the adaptive variational Majorana propagation eigensolver (ADAPT-VMPE)~\cite{chakraborty2026scalablequantumcircuitgeneration}, optimized entirely on classical hardware, and quantify their fault-tolerant state-preparation costs. Our results establish electronic-structure benchmarks for a metabolic reaction and identify key chemical and computational challenges for future quantum simulations of drug metabolism.


\section{Theory and Computational Methods}
\label{Section:Theory and Computational Methods}


\subsection{Protein preparation and docking}
\label{subsection:Protein Structure Preparation and Docking}
CYP2C9 was modeled from the crystal structure 1R9O~\cite{westerStructureHumanCytochrome2004}. All
cofactors but the heme were removed, the heme was modeled in the Compound~I
state~\cite{newcombCytochromeP450Compound2006}, and co-crystallized waters were retained. Missing loop
residues were added with PDBFixer~\cite{eastmanOpenMM8Molecular2023}, protonation states at pH~7.4
assigned with PROPKA3.0~\cite{olssonPROPKA3ConsistentTreatment2011a,sondergaardImprovedTreatmentLigands2011a}
and hydrogens added with \texttt{reduce} from AmberTools23~\cite{caseAmberTools2023b}. Warfarin was
docked with AutoDock Vina~\cite{trottAutoDockVinaImproving2010,eberhardtAutoDockVina1202021} into a
rigid receptor prepared with Open Babel~\cite{oboyleOpenBabelOpen2011}, with the ligand prepared in
Meeko~\cite{santos-martinsMeekoMoleculeParametrization2025} and all torsions free, using a
$20\times20\times20$~\AA{} box centered on the heme iron, the default scoring function, an
exhaustiveness of 32 and 100 generated poses.

\subsection{Molecular dynamics}
\label{subsection:Molecular Dynamics Simulations}
Warfarin was modeled deprotonated (p$K_a$ 5.04~\cite{hiskeySpectrophotometricStudyAqueous1962a}) with
GAFF2~\cite{heFastHighqualityCharge2020a} and RESP
charges~\cite{baylyWellbehavedElectrostaticPotential1993b,zhaoPyRESPProgramElectrostatic2022} fitted
to a HF/6-31G* electrostatic potential (Gaussian~16~\cite{gaussian16}) at a B3LYP/6-31G* geometry.
Compound~I used the parameters of Shahrokh \textit{et al.}~\cite{shahrokhQuantumMechanicallyDerived2012a},
the protein ff19SB~\cite{tianFf19SBAminoAcidSpecificProtein2020a}, water
TIP3P~\cite{jorgensenComparisonSimplePotential1983a} and ions the Li--Merz 12-6
set~\cite{senguptaParameterizationMonovalentIons2021a}, in a truncated octahedral box with a 12~\AA{}
solute--edge distance and 0.15~M NaCl. Simulations ran in OpenMM~\cite{eastmanOpenMM8Molecular2023,JankocivicOpenmmcliCommandline}
with particle-mesh Ewald~\cite{petersenAccuracyEfficiencyParticle1995a}, a 10~\AA{} real-space cutoff,
constrained bonds involving hydrogens and a 2~fs timestep, at 300~K with a Langevin middle integrator (1~ps$^{-1}$)
and, at constant pressure, a Monte Carlo barostat at 1~bar. After minimization, heating and staged
release of restraints, 100~ns production trajectories were propagated in the NPT ensemble with frames saved
every 100~ps and analyzed with MDTraj~\cite{McGibbon2015MDTraj}. The full protocol is given in Supplementary Note~1.

\subsection{QM/MM calculations}
\label{subsection:QM/MM Calculations}
Relaxed electrostatic-embedding scans were run in ASH~\cite{bjornssonASHMultiScaleMultiTheory2026},
interfacing OpenMM, xTB~\cite{bannwarthExtendedTightbindingQuantum2021} and
ORCA~6.0~\cite{ORCA,neese2025orca6}. The QM region comprised the porphyrin with the iron--oxo group,
the coordinating cysteine side chain and warfarin, with hydrogen link atoms at the boundary. Scans
along the O$_{\mathrm{oxo}}$--C$_7$ distance ran from 3.5 to 1.5~\AA{} in 0.1~\AA{} steps at
GFN2-xTB/MM~\cite{bannwarth2019gfn2} level in the quartet state, relaxing all residues within 5~\AA{} of
warfarin or Compound~I, followed by B3LYP-D4/def2-TZVP single
point calculations~\cite{beckeDensityfunctionalThermochemistryIII1993,leeDevelopmentColleSalvettiCorrelationenergy1988,caldeweyherGenerallyApplicableAtomiccharge2019,weigend2005balanced}
in the doublet state. Because geometries were optimized in the quartet state at a semi-empirical
level, the maxima are not true saddle points of the doublet DFT
surface.

\subsection{Hartree--Fock reference and active-space Hamiltonians}

Unrestricted Hartree--Fock (UHF) calculations~\cite{pople1954self} for the doublet state of the RC and TS, with the protein represented by MM point charges, were performed using ORCA~6.1.0~\cite{neese2025orca6} with the cc-pVDZ basis~\cite{dunning1989gaussian,balabanov2005systematically}. The resulting UHF molecular orbitals were used to construct two complementary series of active spaces following the selection strategies described below.

The first strategy, hereafter referred to as the Fermi-level-based active-space selection, constructs a systematic sequence of active spaces by selecting the highest-energy occupied orbitals below the Fermi level and compressing the virtual space using frozen natural orbitals (FNOs)~\cite{sosa1989selection,taube2005frozen,taube2008frozen,landau2010frozen}, obtained by diagonalizing the virtual--virtual block of the MP2 one-particle density matrix~\cite{moller1934note,lowdin1955quantum} separately for each spin component. This procedure yields incrementally enlarged active-space Hamiltonians, ranging from $(11e,10o)$ to $(51e,50o)$, and provides a systematic framework for assessing composite electronic-structure methods and quantum state-preparation resource scaling. The second strategy, hereafter referred to as the chemically motivated active-space selection, prioritizes orbitals according to their chemical relevance. Occupied orbitals were selected following Pipek--Mezey localization~\cite{Pipek1989} and fragment assignment with AEGISS~\cite{tarocco2025aegiss}, together with the corresponding FNO virtual orbitals. This strategy was employed to construct the $(51e,50o)$, $(77e,76o)$ and $(77e,100o)$ active spaces to improve the representation of chemically relevant electron correlation, investigate the multiconfigurational character of correlated wave functions, and explore the computational limits of large-scale DMRG calculations. The numbers of selected occupied orbitals per fragment are given in Supplementary Table~S7, and the corresponding localized and canonicalized occupied orbitals for the $(51e,50o)$ active spaces are shown in Supplementary Figs.~S5--S8.

For both active-space selection strategies, the molecular integrals were transformed using an in-house modified PySCF~\cite{sun2018pyscf,sun2020recent}, retaining the electrostatic contributions from the MM point charges in the active-space Hamiltonians. Details of both selection strategies and Hamiltonian construction are provided in Supplementary Note~5. The Fermi-level-based Hamiltonians were used for FNO-based coupled-cluster calculations with singles and doubles (FNO-CCSD) and with full triples (FNO-CCSDT), DMRG calculations, composite electronic-structure calculations, and all quantum state-preparation and resource analyses. The chemically motivated Hamiltonians were used primarily to investigate correlation-energy recovery, multiconfigurational character, and the computational limits of large-scale DMRG calculations.

\subsection{Coupled-cluster calculations}
\label{subsection:CC}
Full-space unrestricted CCSD (UCCSD) and CCSD with perturbative triples
[UCCSD(T)]~\cite{purvis1982full,raghavachari1989fifth,bartlett2007coupled} energies were
computed with our in-house distributed multi-node, multi-GPU coupled-cluster program. The 63 lowest occupied orbitals per
spin were frozen, leaving 834 correlated spatial orbitals and 255 electrons in cc-pVDZ (897 basis
functions); integrals were fitted with cc-pVDZ-RI~\cite{weigend2002efficient} and, for Fe,
def2-TZVP-RI~\cite{weigend1998rimp2}. Convergence thresholds,
timings and benchmarks are provided in Supplementary Note~4 and Supplementary Table~S5. FNO-CCSD, FNO-CCSD(T), and
FNO-CCSDT in the active spaces were run with PySCF~\cite{sun2018pyscf,sun2020recent}.

\subsection{DMRG calculations}
\label{subsection:DMRG}
DMRG~\cite{white1992density,white1993density,schollwock2011density} calculations were performed using \texttt{exa-dmrg}~\cite{langkabel2026exadmrg}, our open-source distributed multi-node, multi-GPU code, in a spin-unrestricted formalism targeting $2S_z=1$. Renormalized operators are distributed across Message Passing Interface (MPI) processes with one GPU each, contractions are batched into dense matrix multiplications, and operator blocks are paged between GPU memory, host memory and disk, overcoming single-GPU and single-node memory limitations. For the Fermi-level-based series, calculations at the largest bond dimension were followed by evaluation of $\Soo$ and reduced density matrices and by calculations at four successively smaller bond dimensions, obtained by projecting and re-optimizing the preceding state. Energies were extrapolated linearly in the discarded weight~\cite{legeza1996accuracy,olivares2015abinitio}. The largest Fermi-level-based active space, $(51e,50o)$, was treated at $D=8000$ using 16 NVIDIA H100 GPUs. The chemically motivated active-space calculations follow the protocol reported with the release of \texttt{exa-dmrg}~\cite{langkabel2026exadmrg}. Maximum bond dimensions of 7000, 10\,000 and 12\,000 were employed for the $(51e,50o)$, $(77e,76o)$ and $(77e,100o)$ active spaces on 32, 96 and 128 NVIDIA H100 GPUs, respectively, with energies extrapolated directly in the bond dimension. Computational protocols, timings, electronic energies, extrapolation procedures and evaluation of $\Soo$ are detailed in Supplementary Note~6.

\subsection{State preparation}
\label{subsection:State Preparation}
ADAPT-VMPE~\cite{chakraborty2026scalablequantumcircuitgeneration} builds the state
\begin{equation}
\begin{aligned}
|\Psi(\boldsymbol{\theta},\boldsymbol{\kappa})\rangle
&= U_{\mathrm{orb}}(\boldsymbol{\kappa})\prod_{k=1}^{K}\exp(\theta_k G_k)\,|\mathrm{HF}\rangle,\\
U_{\mathrm{orb}}(\boldsymbol{\kappa})
&= \exp\Bigl[\sum_{pq}\kappa_{pq}\bigl(a_p^{\dagger}a_q - a_q^{\dagger}a_p\bigr)\Bigr],
\end{aligned}
\label{eq:ansatz}
\end{equation}
appending one anti-Hermitian fermionic generator $G_k$ per iteration, selected from a pool of
fermionic-local operators, and re-optimizing all parameters, including the spin-unrestricted orbital
rotations $\boldsymbol{\kappa}$, after each addition. Energies and gradients come from Majorana
propagation~\cite{miller2025simulation}: with
$\gamma_{2p}=a_p+a_p^{\dagger}$ and $\gamma_{2p+1}=-\mathrm{i}(a_p-a_p^{\dagger})$, the Hamiltonian is
written as a combination of Majorana monomials $\Gamma_\mu$ and propagated through the circuit,
discarding monomials longer than a cutoff $c$. Our MPI-distributed implementation
\texttt{monoprop}~\cite{miller2026monoprop} indexes the monomials containing each Majorana operator,
reducing the cost per gate from $\mathcal{O}(KN)$ to $\mathcal{O}(K/N)$ for $K$ monomials on $N$
modes. Runs used $c=8$ for 20 and 40 qubits and $c=6$ above, 200 iterations, and pool trimming to the
highest-ranked 5\% of candidates between full pool evaluations every 20 iterations; these settings
and their convergence with the cutoff are documented in Supplementary Note~7.

\begin{figure*}[!t]
\centering
\includegraphics[width=0.72\textwidth]{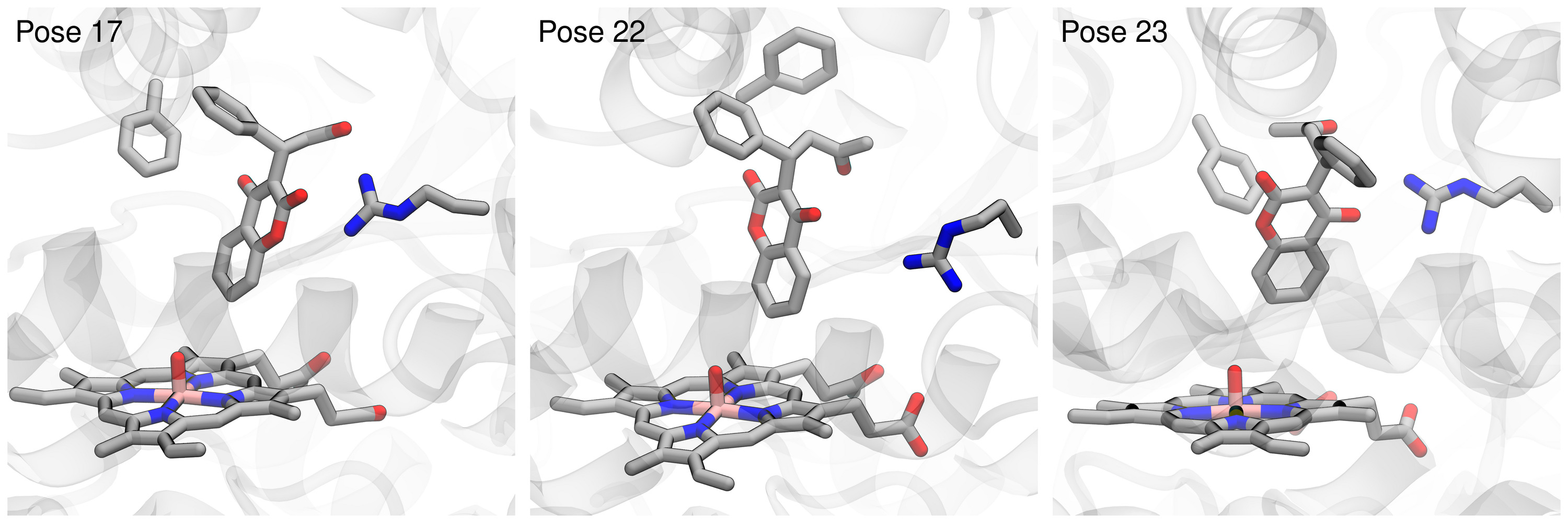}
\caption{\textbf{Binding modes of ($S$)-warfarin in CYP2C9 Compound~I.}
Average structures over the stable part of each trajectory: pose~17 (47--100~ns, left), pose~22
(full 100~ns, middle) and pose~23 (27--100~ns, right). Warfarin, the heme, Arg108 and
Phe476 are drawn as sticks and the backbone as a transparent cartoon. In poses~17 and~23 warfarin interacts with Arg108 through the lactone and the enolate group respectively, but not in pose~22.}
\label{fig:poses}
\end{figure*}

\subsection{Overlaps, dressing and compilation}
Orbital rotations were absorbed into the Hamiltonian,
$\tilde{H} = U_{\mathrm{orb}}^{\dagger} H U_{\mathrm{orb}}$, with spin-dependent transformed
integrals; the same dressed Hamiltonians define the DMRG reference states used for the overlaps, so
that circuit and reference share an orbital basis (Supplementary Note~8). Overlaps
were obtained by simulating the rotation-free circuits with a sparse-wave-function
simulator~\cite{steiger2024sparse} against the DMRG state, with bounds derived from the discarded norm
(Supplementary Note~9). Circuits were compiled to Clifford gates and single-qubit
$Z$ rotations under the Jordan--Wigner mapping~\cite{jordan1928uber,miller2026treespilation} and each
rotation synthesized to Clifford$+T$ with PyGridSynth~\cite{yamamoto2026pygridsynth} using the
Ross--Selinger algorithm~\cite{ross2014optimal} at tolerance
$\varepsilon = 2\sin(\arcsin\sqrt{\eta}/K)$ for $K$ rotations, which guarantees a total infidelity
below $\eta$ (Supplementary Note~10); we used $\eta = 0.01$.


\section{Results and Discussion}
\label{Section:Results and Discussion}


\subsection{Protein-embedded reactant and transition-state models}

Docking ($S$)-warfarin into the CYP2C9 Compound~I model produced 100 poses, of which 14 combined a
favorable score with an O$_{\mathrm{oxo}}$--C$_{6/7}$ distance below 4.5~\AA{}
(Supplementary Table~S1 and Supplementary Fig.~S1). The three best-scoring of these ($-8.06$, $-7.86$
and $-7.77$\kcal) were carried into 100~ns of molecular dynamics. Poses~17 and~23 settled, after 47
and 27~ns respectively, into binding modes held by the positively charged side chain of Arg108
(Fig.~\ref{fig:poses}). In experiments, replacing that residue (R108F) abolishes warfarin turnover~\cite{dickmannDifferentialRolesArg972004,westerStructureHumanCytochrome2004}. The two
modes differ in which group of the deprotonated substrate accepts the contact, the lactone in
pose~17 and the enolate in pose~23, and resonance distributes the negative charge over both, so
neither can be excluded on electrostatic grounds. Both also make hydrophobic contact with Phe476, a second residue identified experimentally as important for warfarin binding~\cite{mosherFunctionalAnalysisPhenylalanine2008}. Pose~22 remained bound for the full
trajectory but never interacted with Arg108, so we have not considered it further. Averaged over the stable parts of the trajectories,
C$_7$ lies closer to the ferryl oxygen than C$_6$ in both retained poses (3.6 versus 4.1~\AA{} in
pose~17; 3.7 versus 4.5~\AA{} in pose~23), in line with the observed regioselectivity. The structural evolution of the three binding poses during the molecular dynamics simulations is shown in Supplementary Fig.~S2.

Eight snapshots from each retained trajectory gave 16 independent relaxed QM/MM scans along the
O$_{\mathrm{oxo}}$--C$_7$ distance, evaluated at B3LYP-D4/def2-TZVP in the doublet state. The
barriers span 27.73--37.88\kcal\ for pose~17 and 28.80--38.45\kcal\ for pose~23 (Supplementary
Table~S2). That spread of roughly 10\kcal\ across configurations of the same complex indicates that for this system the instantaneous protein configuration can move
the barrier by as much as the differences between electronic-structure methods discussed below, so
single-snapshot barriers should be interpreted with that spread in mind. 
At the B3LYP-D4 level the changes in electronic structure along the reaction coordinate are the same in every profile. The reactant region shows the spin population expected for Compound~I: Mulliken spin populations of 1.28--1.38 on iron and 0.76--0.84 on the ferryl oxygen, coupled
antiferromagnetically to negative spin populations on the porphyrin and the axial cysteinate, with essentially none on warfarin. 
Spin contamination is modest, $\Soo = 1.79$--1.81 against 1.75 for three unpaired electrons, as expected of a broken-symmetry unrestricted
description~\cite{noodleman1981valence}. 
Approaching the transition state the spin population on iron rises to 1.83--2.13 while on ferryl oxygen it falls to 0.07--0.27, warfarin develops a spin
population of $-0.50$ to $-0.69$, and its Mulliken charge rises from near $-1$ to between $-0.56$
and $-0.74$. The developing spin population on warfarin and the accompanying change in its Mulliken charge indicate substrate radical character and electron-density transfer to Compound~I. The reduction in the porphyrin spin population is consistent with partial quenching of its radical character, although the Mulliken populations do not establish a unique assignment of the transferred electron density. Attempts to converge an alternative electronic configuration involving the ferryl unit as the primary electron acceptor~\cite{shaik2005theoretical} were unsuccessful at this level of theory. Populations for all 16 scans are collected in Supplementary Note~2, Supplementary Tables~S3 and~S4. The lowest-barrier
profile of pose~23 (snapshot~644, 28.80\kcal) was selected for the correlated calculations that
follow, since it combines a catalytically plausible, stable binding mode with one of the two
lowest barriers.

A comparison with experiment at this stage is instructive but limited. Transition-state theory
applied to measured turnover rates gives activation free energies near
20.3--22.0\kcal~\cite{eyring1935activated,du2016functional,liu2012decreased,sullivan1996role}, about
7\kcal\ below our lowest QM/MM value. 
The two quantities are not equivalent; we compute a potential-energy barrier for one elementary step, whereas the experimental turnover rate describes the whole catalytic cycle. The scan maxima are also only approximate transition states, not optimized saddle points.
An earlier QM/MM study of the same reaction reported 15.1\kcal~\cite{lonsdale2013qmmm}. That study differs from ours in several ways: it used neutral rather than anionic warfarin, a QM region of warfarin limited to the coumarin ring, a restrained reaction coordinate and a 7000-atom model rather than our 56{,}000-atom solvated system. We have not determined which of them accounts for the difference.

Several independent uncertainties therefore enter these barriers: the conformational spread, the approximate transition state and the setup choices discussed above.
In addition, every barrier reported so far was computed at the DFT level, and computed P450 barriers are known to depend strongly on the choice of functional and on the treatment of static correlation~\cite{lonsdale2010inclusion,lonsdale2012effects,chen2011multireference}. In the following sections we therefore turn to correlated wave-function based methods, which inherit the same geometries and the same embedding and so address the description of the electronic structure alone.

\begin{figure}[!t]
\centering
\includegraphics[width=\columnwidth]{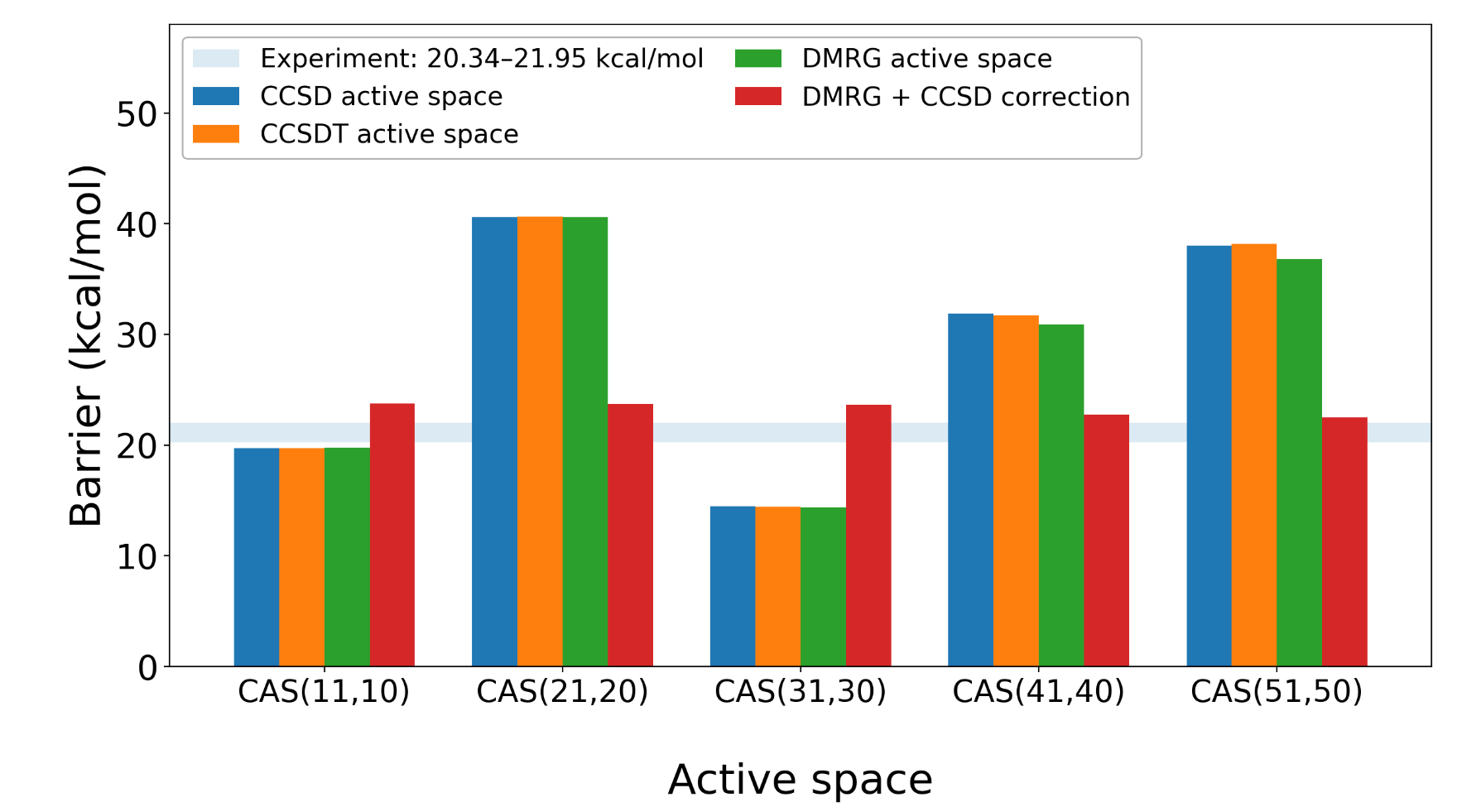}
\caption{\textbf{Reaction barriers across the Fermi-level-based active spaces.}
Active-space CCSD (blue), CCSDT (orange) and DMRG extrapolated to infinite bond dimension (green), and the composite of Eq.~\eqref{eq:composite} combining active-space DMRG with the CCSD estimate of external-space correlation (red). The shaded band represents the apparent activation free energies inferred from experimental ($S$)-warfarin 7-hydroxylation kinetics, rather than directly measured electronic activation energies.}
\label{fig:activespace}
\end{figure}

\subsection{A correlated benchmark for the reaction barrier}

At the unrestricted Hartree--Fock (UHF) level, with the protein represented by MM point charges, the Mulliken spin populations of the ferryl unit (FeO), porphyrin (Por), axial thiolate (SR) and warfarin (War) are
\begin{equation}
\begin{aligned}
\mathrm{RC}:\;& (\mathrm{FeO})^{+1.98}(\mathrm{Por})^{-0.95}(\mathrm{SR})^{-0.04}(\mathrm{War})^{+0.01},\\
\mathrm{TS}:\;& (\mathrm{FeO})^{+2.39}(\mathrm{Por})^{-0.95}(\mathrm{SR})^{+0.06}(\mathrm{War})^{-0.51},
\end{aligned}
\label{eq:fragment_spin}
\end{equation}
also given as Supplementary Eq.~(S1). The RC exhibits the characteristic electronic structure of Compound~I, with two unpaired electrons on the ferryl unit antiferromagnetically coupled to one on the porphyrin. At the TS, warfarin acquires substantial negative spin density and the ferryl contribution increases, while the porphyrin remains unchanged. The corresponding Mulliken charges change from $+1.08$, $-0.55$, $-0.52$ and $-1.01$ to $+0.94$, $-0.70$, $-0.60$ and $-0.64$, indicating a transfer of $0.37\,e$ from warfarin to Compound~I, consistent with earlier analyses of arene addition~\cite{bathelt2003aromatic,bathelt2008qmmm,lonsdale2013qmmm}. Both UHF wave functions exhibit substantial spin contamination, with $\Soo = 4.975$ (RC) and $6.070$ (TS), well above the idealized broken-symmetry reference value of 1.75 for three unpaired electrons. Further analysis is presented in Supplementary Note~3.

\begin{table}[!t]
\centering
\caption{\textbf{Full-space correlated benchmark for C$_7$ hydroxylation.} Total energies of the
reactant complex and transition state correlating 255 electrons in 834 orbitals (cc-pVDZ, 63 frozen
occupied orbitals per spin, protein included as MM point charges), and the resulting barrier
$\Delta E^{\ddagger} = E(\mathrm{TS})-E(\mathrm{RC})$.}
\label{tab:fullspace}
\footnotesize
\setlength{\tabcolsep}{4pt}
\begin{tabular}{lrrr}
\toprule
Method & $E(\mathrm{RC})$ & $E(\mathrm{TS})$ & $\Delta E^{\ddagger}$ \\
       & (Ha) & (Ha) & (kcal\,mol$^{-1}$) \\
\midrule
UHF        & $-3784.740931$ & $-3784.707050$ & 21.26 \\
UMP2       & $-3791.662144$ & $-3791.593600$ & 43.01 \\
UCCSD      & $-3792.014422$ & $-3791.976574$ & 23.75 \\
UCCSD(T)   & $-3792.368542$ & $-3792.336406$ & 20.17 \\
\bottomrule
\end{tabular}
\end{table}

Full-space coupled-cluster calculations correlating 255 electrons in 834 orbitals were performed using our in-house distributed multi-GPU implementation (Sec.~\ref{Section:Theory and Computational Methods} and Supplementary Note~4). The UHF, UMP2, UCCSD and UCCSD(T) barriers are 21.26, 43.01, 23.75 and 20.17\kcal, respectively (Table~\ref{tab:fullspace}). The substantial UMP2 overestimation may reflect deficiencies of the spin-contaminated UHF reference and the absence of orbital-relaxation effects captured by coupled-cluster singles~\cite{neese2009assessment,lee2018regularized}.

The $T_1$ diagnostics~\cite{lee1989diagnostic} of 0.0649 (RC) and 0.0739 (TS), maximum singles amplitudes of 0.360 and 0.321, and substantial spin contamination indicate deficiencies of the UHF reference~\cite{jiang2012multireference}, although large singles amplitudes may also reflect orbital relaxation. The maximum doubles amplitudes of 0.045 (RC) and 0.060 (TS) are comparable to previous P450 results~\cite{goings2022reliably} and remain below the threshold of 0.1 commonly associated with pronounced strong correlation. Nevertheless, the larger TS value suggests a more demanding correlated electronic structure. These diagnostics motivate the multiconfigurational analysis below.

B3LYP Kohn--Sham orbitals yield higher barriers of 42.57\kcal\ for the reference determinant and 32.87\kcal\ at the CCSD level, possibly reflecting differences in electronic structure. This reference was not investigated further (Supplementary Note~4 and Supplementary Table~S6).

\subsection{Fermi-level-based active spaces and composite reaction barriers}

To distinguish between electron correlation within and outside the active space and construct Hamiltonians for subsequent quantum calculations, we employed the Fermi-level-based selection strategy described in Sec.~\ref{Section:Theory and Computational Methods}. The active spaces ranged from $(11e,10o)$ to $(51e,50o)$, with the corresponding orbitals shown in Supplementary Fig.~S4. Each was treated with CCSD, CCSDT and DMRG at bond dimensions up to $D=8000$, with DMRG energies extrapolated linearly in the discarded weight (Supplementary Tables~S8,~S10--S12).

Two features of Fig.~\ref{fig:activespace} are particularly noteworthy. First, the active-space barriers vary strongly and non-monotonically, from 14.38 to 40.65\kcal, showing no clear convergence as orbitals are added. Orbital-space truncation alone therefore does not provide a systematically convergent description of the barrier over the range considered. Second, CCSD, CCSDT and extrapolated DMRG yield nearly identical barriers for the three smallest active spaces, with differences emerging only at $(41e,40o)$ and $(51e,50o)$, where DMRG yields lower barriers.

To account for external-space electron correlation, we employed a composite approach that corrects the active-space DMRG barrier by the difference between the full-space and active-space CCSD barriers,
\begin{equation}
\begin{aligned}
\Delta E^{\ddagger}_{\mathrm{DMRG+CCSD}}
={}& \Delta E^{\ddagger}_{\mathrm{DMRG,AS}}\\
&+ \bigl(\Delta E^{\ddagger}_{\mathrm{CCSD,full}}
   - \Delta E^{\ddagger}_{\mathrm{CCSD,AS}}\bigr).
\end{aligned}
\label{eq:composite}
\end{equation}
This correction substantially reduces the active-space dependence, yielding composite barriers of 22.75 and 22.52\kcal\ for $(41e,40o)$ and $(51e,50o)$, respectively, just above the experimentally inferred range.

Direct comparison with experiment requires accounting for zero-point, thermal and entropic contributions, conformational sampling and competing reaction pathways. Moreover, experimental turnover rates reflect the overall catalytic cycle rather than exclusively the elementary oxygen-addition step. The electronic activation energy therefore provides a chemically meaningful benchmark for evaluating high-accuracy classical electronic-structure methods and fault-tolerant quantum computational requirements.

Enlarging the Fermi-level-based active spaces reduces spin contamination, with $\Soo$ decreasing from 4.975 (RC) and 6.070 (TS) at the UHF level to 4.214 and 5.324 at $(51e,50o)$ at DMRG level, respectively. Both remain substantially above the idealized broken-symmetry reference value of 1.75 for three unpaired electrons. The evaluation of $\Soo$ for the full state, including inactive-orbital contributions, is described in Supplementary Note~6, with results reported in Supplementary Table~S14.

For the two largest Fermi-level-based active spaces, extrapolated DMRG energies exceed the corresponding FNO-CCSD energies by 1.8~mHa (RC) and 0.2~mHa (TS) at $(41e,40o)$ and by 4.0~mHa (RC) and 2.0~mHa (TS) at $(51e,50o)$. Although CCSD is not variational, these differences and the observed bond-dimension dependence suggest incomplete DMRG convergence. The larger deviations for the RC result in composite barriers falling 1.0 and 1.2\kcal\ below the full-space CCSD barrier. The corresponding values in Fig.~\ref{fig:activespace} should therefore be regarded as indicative rather than fully converged. This limitation affects neither the full-space coupled-cluster benchmark nor the assessment of quantum state preparation relative to the corresponding DMRG reference states.

\subsection{Chemically motivated active spaces and multireference character}

To investigate correlation-energy recovery and the multiconfigurational character of the system, we employed the chemically motivated active-space selection strategy described in Sec.~\ref{Section:Theory and Computational Methods}. For the $(51e,50o)$ active space, this strategy recovers 48.3\% (RC) and 53.4\% (TS) more correlation energy than its Fermi-level-based counterpart, while yielding a similar CCSD barrier (37.13 versus 38.03\kcal), highlighting the importance of orbital selection. Table~\ref{tab:selected_series} summarizes the DMRG results for the $(51e,50o)$, $(77e,76o)$ and $(77e,100o)$ active spaces, obtained at maximum bond dimensions of 7\,000, 10\,000 and 12\,000, respectively. The energies were extrapolated directly in $D$~\cite{zhai2026extrapolation}, rather than in the discarded weight, following the procedures described in Supplementary Note~6. With increasing active-space size, the DMRG barrier decreases systematically from $38.41\pm0.16$ to $35.29\pm0.30$ and $32.90\pm0.20$\kcal. Nevertheless, even when correlating 77 electrons in 100 orbitals, the DMRG barrier remains approximately 11\kcal\ above the upper end of the experimentally inferred range, highlighting the importance of accounting for electron correlation outside the active space.

\begin{table}[tbp]
\centering
\caption{\textbf{Chemically motivated active spaces.} Maximum bond dimension
$D_{\mathrm{max}}$, reaction barrier from energies extrapolated in $D$, and the weight
$|\langle\mathrm{HF}|\Psi\rangle|^{2}$ of the Hartree--Fock determinant in the variational DMRG
ground state of the reactant complex and transition state. Total energies, the extrapolation
protocol and its hold-out validation are provided in Supplementary Note~6 and
Supplementary Table~S13.}
\label{tab:selected_series}
\footnotesize
\begin{tabular}{lrcrr}
\toprule
 & & $\Delta E^{\ddagger}$ & \multicolumn{2}{c}{$|\langle\mathrm{HF}|\Psi\rangle|^{2}$} \\
\cmidrule(lr){4-5}
Active space & $D_{\mathrm{max}}$ & (kcal\,mol$^{-1}$) & RC & TS \\
\midrule
$(51e,50o)$   & 7\,000  & $38.41\pm0.16$ & 51.9\% & 55.1\% \\
$(77e,76o)$   & 10\,000 & $35.29\pm0.30$ & 45.1\% & 46.6\% \\
$(77e,100o)$  & 12\,000 & $32.90\pm0.20$ & 39.8\% & 40.7\% \\
\bottomrule
\end{tabular}
\end{table}

Coupled-cluster calculations in the same three active spaces (Supplementary Table~S9) enable the evaluation of the composite approach of Eq.~\eqref{eq:composite} across the entire chemically motivated series. The resulting composite barriers are 25.02, 24.97 and 25.04\kcal\ for 50, 76 and 100 orbitals, respectively, corresponding to a variation of only 0.08\kcal\ upon doubling the active-space size. The decrease in the active-space DMRG barrier of approximately 5.5\kcal\ is almost exactly compensated by the increase in the external-space CCSD correction. Including perturbative triples in both the full-space and active-space coupled-cluster contributions yields composite barriers of 20.55, 20.24 and 20.04\kcal, respectively, close to the lower end of the experimentally inferred range. The residual variation of approximately 0.5\kcal\ across the series originates from the different contributions of perturbative triples within and outside the active space. 

Beyond reaction energetics, the chemically motivated active spaces allow us to investigate the multiconfigurational character of the correlated wave functions and its implications for quantum state preparation. A quantity of particular relevance to quantum phase estimation is the weight of the Hartree--Fock determinant in the correlated ground state. We obtained this quantity directly from the DMRG wave functions by contracting the matrix product state along the occupation pattern of the Hartree--Fock determinant. As shown in Table~\ref{tab:selected_series}, the Hartree--Fock weights decrease systematically with increasing active-space size. For the $(51e,50o)$ active space, the weights are 51.9\% and 55.1\% for the RC and TS, respectively, decreasing to 45.1\% and 46.6\% at $(77e,76o)$ and to 39.8\% and 40.7\% at $(77e,100o)$. Thus, a single determinant accounts for less than 41\% of the correlated ground state in the largest active space considered here.

This systematic decrease in the Hartree--Fock weight has direct implications for quantum phase estimation, for which the probability of obtaining the target ground-state energy is governed by the squared overlap between the initial state and the correlated ground state. Based on the Hartree--Fock weights obtained here, the expected number of phase-estimation repetitions increases by approximately one third for both structures when enlarging the active space from 50 to 100 orbitals. These results highlight that enlarging the active space to improve the electronic-structure description can simultaneously increase the cost of quantum simulations, motivating the development of efficient quantum state-preparation strategies beyond the Hartree--Fock approximation.

\subsection{Compact correlated states from classical training}

Preparing a better initial state of the form of Eq.~\eqref{eq:ansatz} on a quantum computer usually
means a variational optimization
whose energy evaluations run on quantum hardware, with the measurement overhead and noise that
entails~\cite{peruzzo2014variational,mcclean2016theory,gonthier2022measurements,grimsley2023adapt}.
We avoid that by optimizing the circuit entirely classically with the adaptive variational
Majorana propagation eigensolver
(ADAPT-VMPE)~\cite{chakraborty2026scalablequantumcircuitgeneration}. Majorana
propagation~\cite{miller2025simulation} evaluates energies and gradients of a parameterized
fermionic circuit by back-propagating the Hamiltonian's Majorana monomials through the gates and
discarding those longer than a cutoff, so the many-electron state vector is never constructed.
Since the truncation does not depend on the parameters, the propagation is stored once as a
surrogate graph from which energies and analytic gradients follow cheaply
(Sec.~\ref{subsection:State Preparation}). Starting from the Hartree--Fock determinant, the
circuit grows one fermionic generator at a time, with every parameter, including the active-space
orbital rotations, re-optimized at each step.

\begin{figure*}[!t]
\centering
\begin{minipage}[t]{0.40\textwidth}
\panellabel{a}\includegraphics[width=\textwidth]{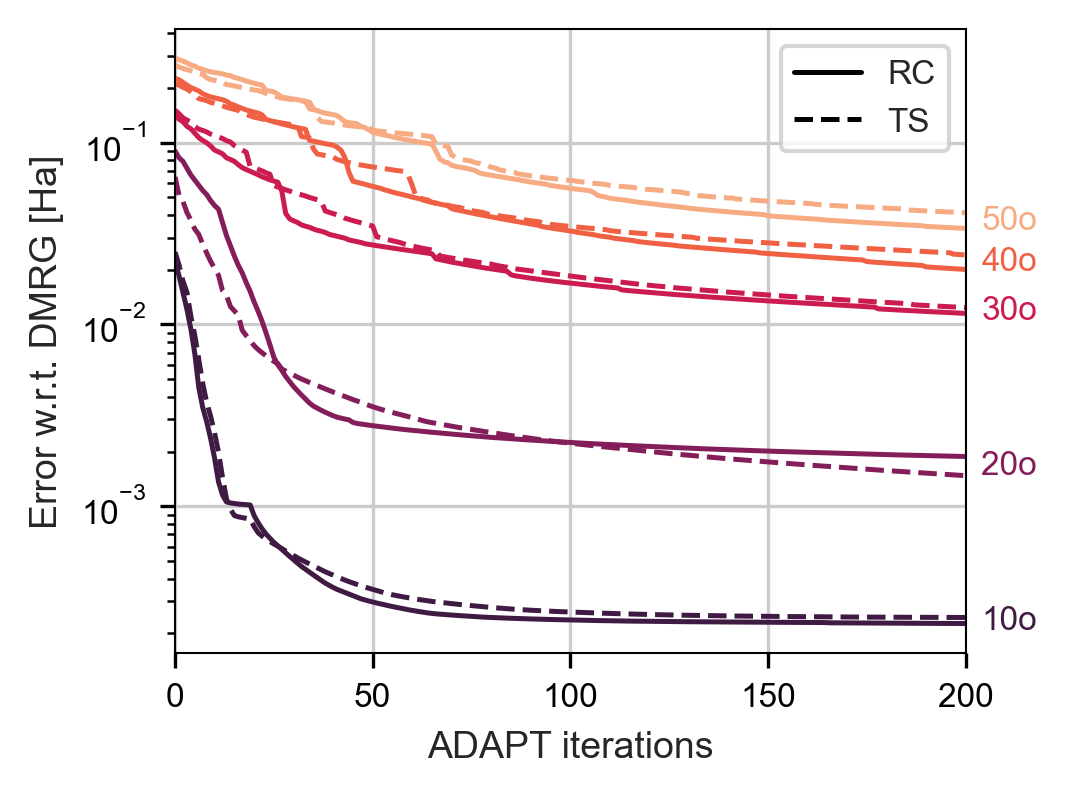}
\end{minipage}\hspace{14pt}%
\begin{minipage}[t]{0.40\textwidth}
\panellabel{b}\includegraphics[width=\textwidth]{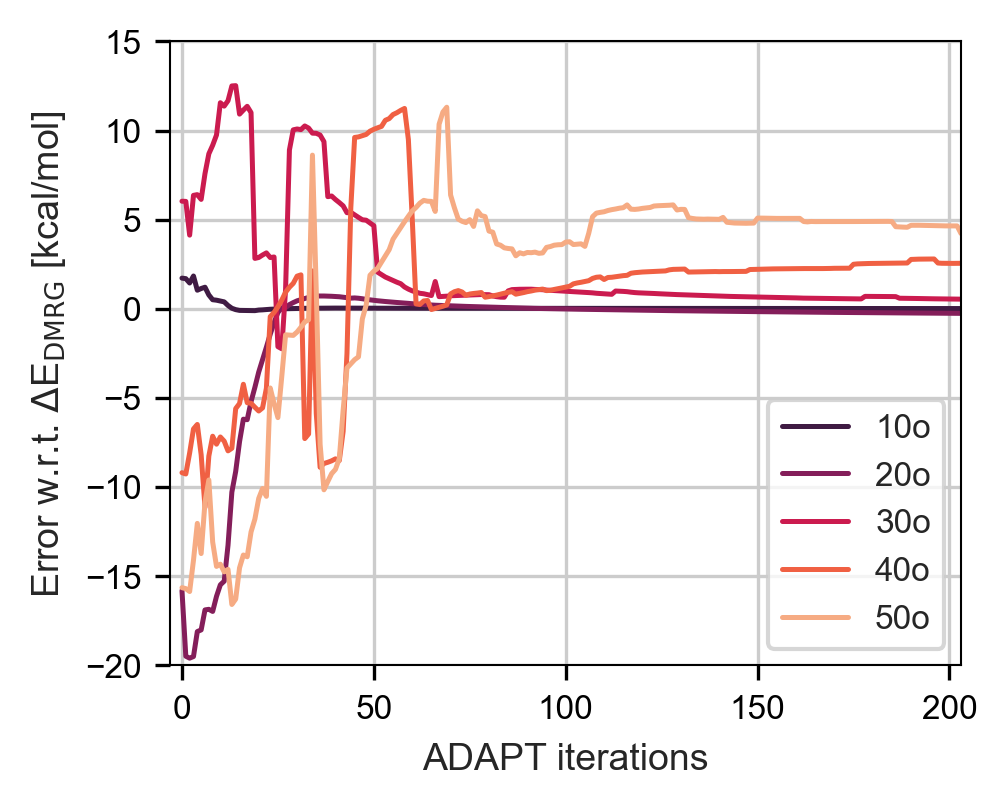}
\end{minipage}\\[4pt]
\begin{minipage}[t]{0.40\textwidth}
\panellabel{c}\includegraphics[width=\textwidth,trim=0pt 0pt 360pt 0pt,clip]{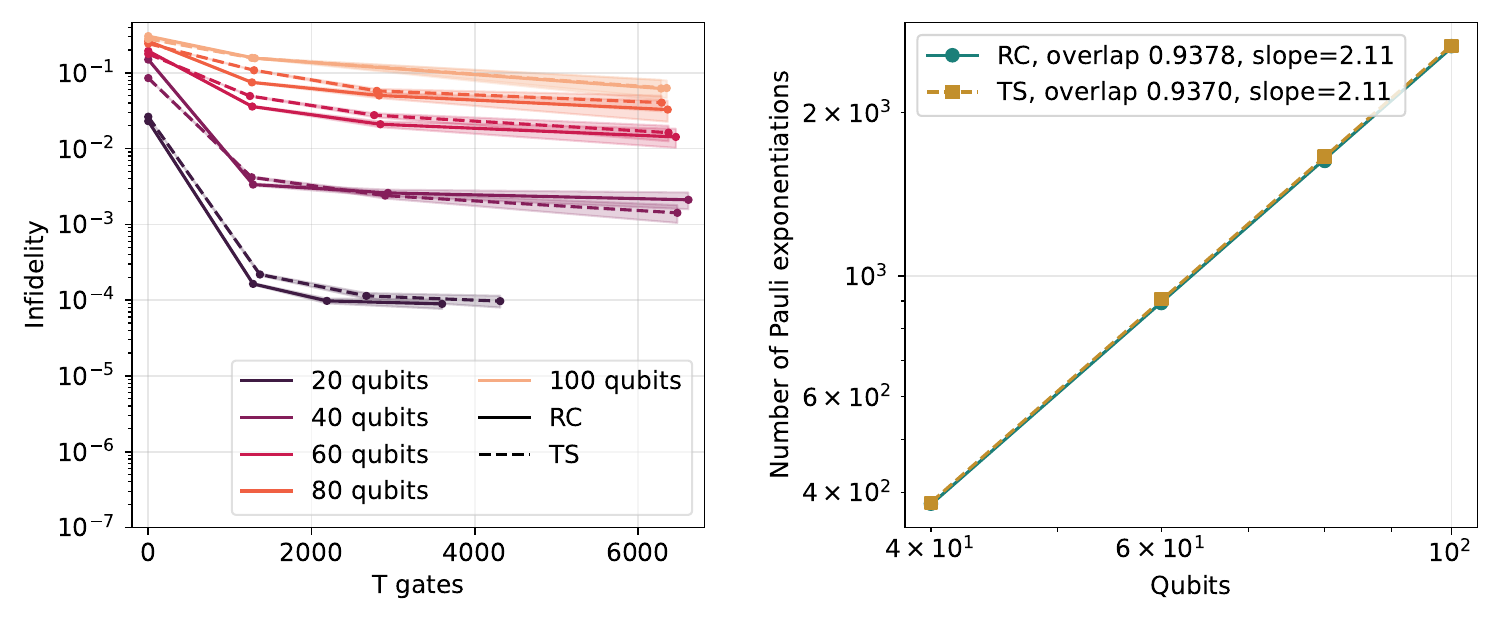}
\end{minipage}\hspace{14pt}%
\begin{minipage}[t]{0.40\textwidth}
\panellabel{d}\includegraphics[width=\textwidth,trim=360pt 0pt 0pt 0pt,clip]{figs/fig5cd_overlap_tcount.pdf}
\end{minipage}
\caption{\textbf{Classically optimized state preparation and its fault-tolerant cost.}
\textbf{a}, Absolute error of the ADAPT-VMPE energy against the extrapolated DMRG energy of the same
active space, versus the number of adaptive iterations (solid, RC; dashed, TS; color, active-space
size). \textbf{b}, Error in the reaction barrier against the DMRG barrier, in kcal\,mol$^{-1}$.
\textbf{c}, Infidelity with the correlated ground state against $T$-gate count, with the orbital
rotations dressed into the Hamiltonian; markers denote the Hartree--Fock state (no $T$ gates) and 50,
100 and 200 iterations, and shaded regions the rigorous bounds from the sparse-wave-function
simulation on the original ADAPT-VMPE circuit. The reported infidelities are evaluated against the DMRG reference states before Clifford$+T$ synthesis. The $T$ counts were computed for a target synthesis infidelity of $\eta=0.01$ using \texttt{pygridsynth}. \textbf{d}, Number of Pauli exponentials needed to reach a fixed overlap (93.78\% for the
RC, 93.70\% for the TS) against qubit count, on logarithmic axes; the fitted slopes are 2.11 for both
states.}
\label{fig:adapt}
\end{figure*}

We applied this to the RC and TS Hamiltonians of all five FNO active spaces, that is, 20 to 100
qubits, for 200 iterations each. The energy error relative to the extrapolated DMRG reference falls
monotonically with circuit size for every space and both structures (Fig.~\ref{fig:adapt}a). The
barrier error (Fig.~\ref{fig:adapt}b) is the more exacting test, since errors in the two states may
cancel or compound: it oscillates strongly while the two ansätze are still being assembled, and
settles within about 0.5\kcal\ at 60 qubits and about 5\kcal\ at 100 qubits after 200 iterations.
Re-evaluating the final circuits at higher Majorana cutoffs changes every energy by less than 1~mHa, indicating that the residual truncation error is small for the circuits considered here (Supplementary Table~S15). Although the variational circuit energies do not reach chemical accuracy for the largest active spaces, the objective here is to prepare correlated initial states for subsequent quantum phase estimation rather than to obtain final reaction energies directly from the variational circuits.

\subsection{Fault-tolerant cost of the prepared states}

For a constructed initial state to be useful for the phase estimation procedure, it should satisfy three conditions: a substantially larger overlap with the ground state than that of the Hartree--Fock determinant, a state-preparation cost that is small relative to the cost of phase estimation, and no substantial increase in the complexity of Hamiltonian simulation. Our results support all three conditions for the systems investigated here.

\begin{table*}[tp]
\centering
\caption{\textbf{State preparation and fault-tolerant cost at the largest active space for which circuits were optimized.}
[$(51e,50o)$, 100 qubits, 200 adaptive iterations]. Squared overlaps with the correlated ground
state; $T$ counts for a compiled circuit guaranteed to retain fidelity $\ge 0.99$ with the exact
circuit state; and the implied reduction in the expected number of phase-estimation repetitions
relative to a Hartree--Fock initial state.}
\label{tab:resources}
\small
\begin{tabular}{lcc}
\toprule
 & RC & TS \\
\midrule
Squared overlap, Hartree--Fock state & 69.5\% & 71.9\% \\
Squared overlap, ADAPT-VMPE (estimate) & 93.78\% & 93.70\% \\
Squared overlap, ADAPT-VMPE (rigorous lower bound) & 91.9\% & 92.0\% \\
$T$ count, orbital rotations dressed into the Hamiltonian & \multicolumn{2}{c}{$<6\times10^{3}$} \\
$T$ count, orbital rotations implemented explicitly & \multicolumn{2}{c}{$\approx 2\times10^{5}$} \\
Reduction in expected QPE repetitions & $\ge 24.4\%$ & $\ge 21.8\%$ \\
\midrule
Published QPE cost, P450 Compound~I models, 84--120 qubits~\cite{goings2022reliably}
 & \multicolumn{2}{c}{$3$--$8\times10^{9}$ Toffoli} \\
\bottomrule
\end{tabular}
\end{table*}

Because Majorana propagation never builds the wave function, overlaps are obtained separately, by
simulating the circuits without their orbital rotations in a sparse-wave-function
simulator~\cite{steiger2024sparse} and evaluating the overlap with the DMRG state of the
correspondingly dressed Hamiltonian; the norm discarded in the truncation yields rigorous lower
and upper bounds (Supplementary Note~9). At 100 qubits and 200 iterations the estimated squared
overlaps are 93.78\% (RC) and 93.70\% (TS), with lower bounds of 91.9\% and 92.0\%, against 69.5\%
and 71.9\% for the Hartree--Fock determinant in the same spaces (Table~\ref{tab:resources}).

Compiling these circuits into Clifford$+T$ form, with a synthesis tolerance that provably keeps
the fidelity between compiled and exact circuit states above 0.99 (Supplementary Note~10), the
100-qubit, 200-gate circuits require fewer than $6\times10^3$ $T$ gates when the optimized orbital
rotations are absorbed into the Hamiltonian, and about $2\times10^5$ when they are implemented
explicitly (Fig.~\ref{fig:adapt}c and Supplementary Fig.~S10). Absorbing them is exact: an orbital
rotation is a fermionic Gaussian unitary, so dressing leaves the spectrum and the outcome
distribution of phase estimation unchanged (Supplementary Note~8). Importantly, absorbing the orbital rotations into the Hamiltonian does not appear to increase its simulation complexity, as assessed by the two cost indicators considered here. The $L_1$ norm of the qubit-Hamiltonian coefficients determines the query complexity of standard qubitization at a fixed target precision~\cite{babbush2018encoding,low2019hamiltonian}. The number of Pauli terms required to recover 99\% of the Hamiltonian norm provides a complementary indicator of Hamiltonian complexity. Both indicators decrease with the number of ADAPT-VMPE iterations (Supplementary Fig.~S9). This observation is consistent with the known use of orbital transformations to reduce the $L_1$ norm~\cite{koridon2021orbital}.

Against published phase-estimation estimates these state-preparation costs are negligible. The
most directly comparable study treats model active spaces of P450 Compound~I, the same reactive
intermediate, and reports roughly $3\times10^{9}$ Toffoli gates for 42--46 orbitals and
$6$--$8\times10^{9}$ for 55--60 orbitals~\cite{goings2022reliably}; at four $T$ gates per Toffoli,
phase estimation at 100 qubits needs at least $10^{10}$ $T$ gates, five to six orders of magnitude
more than our circuits. More recent algorithmic work narrows but does not close the gap: for a
60-qubit nanographene Hamiltonian, $9\times10^{6}$ Toffoli gates have been
reported~\cite{bay2026quantum}, still some three orders of magnitude above our 60-qubit circuits,
and other recent estimates fall in the same range or
higher~\cite{rocca2024reducing,mohseni2024build,low2025fast,mehendale2025estimating,ku2026benchmarking}.
Finally, the number of Pauli exponentials needed to reach a fixed overlap grows as $N^{2.11}$ over 40 to 100 qubits for both structures (Fig.~\ref{fig:adapt}d) -- an empirical fit over a limited range, not
an asymptotic statement, but the same exponent for two different electronic structures.

The practical consequence is a reduction in repetitions. Since the probability of a successful phase
estimation is proportional to the squared overlap, and the proportionality constant cancels in the
ratio,
\begin{equation}
1 - \frac{N^{\mathrm{ADAPT}}_{\mathrm{QPE}}}{N^{\mathrm{HF}}_{\mathrm{QPE}}}
= 1 - \frac{p_{\mathrm{HF}}}{p_{\mathrm{ADAPT}}}
\gtrsim
\begin{cases}
24.4\%, & \mathrm{RC},\\
21.8\%, & \mathrm{TS},
\end{cases}
\label{eq:qpe_reduction}
\end{equation}
Before Clifford$+T$ synthesis, these conservative bounds indicate that more than 20\% of the expected phase-estimation executions can be avoided relative to a Hartree--Fock initial state.

These results were obtained for the Fermi-level-based $(51e,50o)$ active spaces, where the Hartree--Fock weights are 69.5--71.9\%. In contrast, the chemically motivated active spaces exhibit substantially lower Hartree--Fock weights of 51.9--55.1\% at 50 orbitals and 39.8--40.7\% at 100 orbitals (Table~\ref{tab:selected_series}). A Hartree--Fock initial state in the latter 100-orbital spaces would therefore require approximately 2.5 times as many phase-estimation executions as an exact initial state, compared with approximately 1.4 times for the Fermi-level-based $(51e,50o)$ spaces, assuming the DMRG reference states accurately represent the target eigenstates. These results suggest that correlated state preparation could become increasingly beneficial for larger and more strongly correlated active spaces, although the performance of ADAPT-VMPE in these spaces remains to be established.

\subsection{Where the classical frontier now stands}

Quantum resource estimates must be assessed against contemporary classical electronic-structure methods. For their 58-orbital P450 model, Goings \textit{et al.}\ estimated a phase-estimation runtime of 73~h with 4.6~million physical qubits and four Toffoli factories, 135~h with two factories, or approximately 25~h under more optimistic physical error-rate assumptions. A DMRG calculation at $D=3000$ was estimated to require 36\,564 CPU-hours, corresponding to approximately one month of wall time~\cite{goings2022reliably}. Subsequent advances in GPU-accelerated DMRG have extended the classical computational frontier to P450 active-site models with 63 electrons in 58 orbitals~\cite{menczer2024parallel}.

Our DMRG calculations for the 50-orbital CYP2C9--warfarin Hamiltonians at $D=8000$ took 33.8~h (RC) and 26.9~h (TS) on 16 NVIDIA H100 GPUs, totaling approximately 61~h at a nearly threefold larger bond dimension. Taking 73~h as an illustrative per-state quantum benchmark, computing a barrier would require 146~h in the ideal case, approximately 159~h with our overlap bounds and 207~h with a Hartree--Fock initial state, yielding a saving of 48~h. Under the optimistic 25~h scenario, the quantum runtime decreases to approximately 54~h, approaching our measured classical runtime. Differences in Hamiltonians, active spaces and hardware assumptions make these comparisons illustrative rather than quantitative resource estimates for our system. Nevertheless, GPU-accelerated DMRG remains competitive at 50 orbitals and tractable at 100 orbitals, suggesting that quantum advantage must come from (i) larger and more strongly correlated active spaces, (ii) more efficient Hamiltonian simulation, or (iii) improved quantum hardware, rather than reductions in state-preparation costs, which are already negligible relative to phase estimation.

The classical frontier has already surpassed the largest P450 Hamiltonians for which phase-estimation costs have been published. Our chemically motivated $(77e,100o)$ active space (Table~\ref{tab:selected_series}) corresponds to 200 qubits, compared with 84--120 qubits for the isolated Compound~I models of Ref.~\cite{goings2022reliably}. We treat this space at $D=12\,000$, four times the bond dimension considered in the DMRG resource estimate of Goings \textit{et al.}, requiring approximately 14~h per state for 14 sweeps on 128 NVIDIA H100 GPUs. The extrapolated reaction barrier has an estimated uncertainty of $\pm$0.20~kcal\,mol$^{-1}$, with the hold-out test reproducing the largest-$D$ energies within 30~$\mu$Ha. This space also exhibits the strongest multiconfigurational character in our series, with Hartree--Fock weights below 41\% for both structures. Nevertheless, the difference between the DMRG barrier of 32.90\kcal\ and the full-space UCCSD(T) barrier of 20.17\kcal\ highlights the importance of external-space electron correlation, which cannot be recovered by improving the active-space solver alone. These findings substantially raise the classical benchmark for demonstrating quantum computational advantage in drug metabolism. Future comparisons must address not only active-space size and correlation complexity but also the accuracy of reaction energetics, targeting spaces sufficiently large to close the external-correlation gap rather than the approximately 50-orbital models considered in earlier studies.

\section{Summary and Conclusion}
\label{Section:Summary and Conclusion}

In this work, we have established an integrated classical--quantum computational framework for investigating drug metabolism in realistic biological environments, connecting enzyme modeling, high-level electronic-structure calculations and fault-tolerant quantum resource analysis. Using CYP2C9-mediated hydroxylation of ($S$)-warfarin as a pharmacologically relevant application, we performed full-space coupled-cluster calculations correlating 255 electrons in 834 spatial orbitals and DMRG calculations extending to 100 active spatial orbitals at a bond dimension of 12\,000.

Our results demonstrate that accurate solutions of active-space Hamiltonians do not necessarily yield accurate reaction energetics. Chemically motivated orbital selection substantially improves correlation-energy recovery and reveals increasing multiconfigurational character with active-space size, while electron correlation outside the active space remains essential for describing the reaction barrier. Combining active-space DMRG with external-space coupled-cluster corrections provides a promising route toward addressing these complementary electronic-structure challenges.

The quantum computational results demonstrate that compact correlated initial states can be constructed entirely on classical hardware. At 100 qubits, ADAPT-VMPE circuits achieve squared overlaps of at least 0.919 with the corresponding DMRG reference states, require fewer than 6000 $T$ gates and reduce the expected number of phase-estimation repetitions by more than 20\% relative to Hartree--Fock initial states, using the DMRG states as proxies for the target eigenstates. Together with our large-scale classical electronic-structure calculations, these results establish a stringent benchmark for assessing future quantum computational advantage in chemically realistic enzymatic systems~\cite{goings2022reliably}.

Quantitative predictions of metabolic rates require further methodological developments. The approximately 10\kcal\ variation in reaction barriers across protein configurations highlights the importance of conformational sampling alongside electronic-structure accuracy. Future investigations should incorporate larger basis sets, transition-state optimization, free-energy calculations and alternative treatments of external-space electron correlation~\cite{angeli2001introduction,kinoshita2005coupled,veis2016coupled,limanni2014multiconfiguration}. High-accuracy classical and, eventually, quantum electronic-structure calculations could provide training data for machine-learned interatomic potentials~\cite{behler2007generalized,unke2021machine}, enabling extensive molecular simulations with near wave-function accuracy to investigate reaction mechanisms, competing metabolic pathways and protein dynamics. Beyond warfarin, extending this framework to other drug substrates and genetic enzyme variants, such as CYP2C9*2 and CYP2C9*3, could provide molecular-level insights into individual differences in drug metabolism and response~\cite{aithal1999association,kirchheiner2005clinical,maekawa2017structural,johnson2017cpic}, while studying prodrug activation could elucidate the molecular determinants of drug efficacy and toxicity. Combined with kinetic and pharmacokinetic models, this framework could support mechanistic investigations of drug--drug interactions and the interpretation of pharmacogenetic and pharmacovigilance observations. Ultimately, these predictive capabilities could facilitate the early identification of metabolic liabilities and potentially harmful metabolites, informing compound selection and optimization throughout drug discovery and development~\cite{zanger2013cytochrome,rydberg2014use,guengerich2008cytochrome}.

Ultimately, the integration of high-accuracy electronic-structure theory, high-performance classical computing, quantum algorithms and machine learning offers a promising route toward predictive drug metabolism. The framework established here provides a foundation for this integration, connecting advances in quantum computational chemistry with the molecular challenges underlying drug safety and pharmaceutical innovation. Its long-term potential lies in enabling more reliable predictions of drug biotransformation, supporting the development of safer and more effective medicines, and improving our understanding of individual variability in drug response.


\section*{Acknowledgments}
This work was carried out as part of a submission to XPRIZE Quantum Applications, sponsored by Google Quantum AI as Title Sponsor. This project was also supported by the Open Quantum Institute (OQI), and conducted in collaboration with the
Uppsala Monitoring Centre. OQI itself is an initiative hosted by CERN, born at GESDA, supported by UBS.
The coupled-cluster and DMRG calculations were performed on the Mary Coombs system at the STFC
Hartree Centre, and we thank the Hartree Centre for access to these resources and for technical
support. We thank Deloitte for discussions on the impact of this work. J.\v{C}. carried out the work
reported here entirely as part of a remote visiting research period at Algorithmiq.
J.\v{C}. acknowledges the support of the Research Foundation – Flanders (FWO) through grant 1120025N.

\section*{Author contributions}
F.P.~conceived and supervised the project and proposed drug metabolism as the overarching
application. S.K.~secured and led the project's participation in the XPRIZE Quantum Applications and the early phases of the OQI project, and helped shape the project's direction and scope. D.S.~suggested warfarin as the specific use case. J.\v{C}.~performed the classical
preprocessing, molecular dynamics, QM/MM and embedding calculations. F.L.~implemented the DMRG and
coupled-cluster methods and performed the DMRG and full-space CCSD and CCSD(T) calculations.
P.A.B.H.~performed the ADAPT-VMPE calculations and active-space orbital selection. F.T.~contributed
to Hamiltonian dressing and DMRG implementation. F.P. performed the search for Hartree--Fock
reference states. F.P.~and P.A.B.H.~implemented the FNO Hamiltonian generation workflow and
performed FNO-CC calculations. \"{O}.S.~and A.G.~performed the overlap analysis and fault-tolerant
resource estimates. C.C.~and C.F.~contributed to the discussion and writing of pharmaceutical applications and
impact. J.\v{C}., F.L., P.A.B.H., F.T., \"{O}.S., A.G.~and
F.P.~prepared the initial manuscript and figures. All authors discussed the results and reviewed the
final manuscript.

\section*{Competing interests}
Elements of this work are the subject of one or more pending patent applications filed by companies of the Algorithmiq group. F.L., P.A.B.H., \"{O}.S., A.G., F.T., C.C., C.F., S.K., and F.P.~are employees of, consultants to, and/or hold equity in companies of the Algorithmiq group. The remaining authors declare no competing interests.

\section*{Data availability}
The data supporting the findings of this study are available in the main text and Supplementary Information. 

\section*{Code availability}
\texttt{exa-dmrg} is open source under the Apache-2.0 license at
\url{https://github.com/Algorithmiq/exa-dmrg}~\cite{langkabel2026exadmrg}, and
\texttt{monoprop}~\cite{miller2026monoprop} is described in the accompanying reference.

\section*{AI usage statement}

Generative artificial intelligence (AI) tools, including ChatGPT (OpenAI) and Claude (Anthropic), were used to assist with manuscript preparation, language editing, and improvements in clarity and readability. AI tools were also used to assist with code development and optimization, mathematical reasoning, and technical derivations. All AI-assisted code was reviewed, tested, and validated by the authors. All mathematical derivations, scientific results, technical conclusions, and manuscript text were reviewed and verified by the authors, who take full responsibility for the accuracy and integrity of the reported work.

\linespread{1}\selectfont
\bibliography{references}

@article{cao2019quantum,
  title = {Quantum Chemistry in the Age of Quantum Computing},
  author = {Cao, Yudong and Romero, Jonathan and Olson, Jonathan P. and Degroote, Matthias and Johnson, Peter D. and Kieferov{\'a}, M{\'a}ria and Kivlichan, Ian D. and Menke, Tim and Peropadre, Borja and Sawaya, Nicolas P. D. and Sim, Sukin and Veis, Libor and Aspuru-Guzik, Al{\'a}n},
  journal = {Chem. Rev.},
  volume = {119},
  number = {19},
  pages = {10856--10915},
  year = {2019},
  doi = {10.1021/acs.chemrev.8b00803}
}

@article{bauer2020quantum,
  title = {Quantum Algorithms for Quantum Chemistry and Quantum Materials Science},
  author = {Bauer, Bela and Bravyi, Sergey and Motta, Mario and Chan, Garnet Kin-Lic},
  journal = {Chem. Rev.},
  volume = {120},
  number = {22},
  pages = {12685--12717},
  year = {2020},
  doi = {10.1021/acs.chemrev.9b00829}
}

@article{westerStructureHumanCytochrome2004,
  title = {The {Structure} of {Human} {Cytochrome} {P450} {2C9} {Complexed} with {Flurbiprofen} at 2.0-Å {Resolution}*},
  volume = {279},
  doi = {10.1074/jbc.M405427200},
  number = {34},
  journal = {J. Biol. Chem.},
  author = {Wester, Michael R. and Yano, Jason K. and Schoch, Guillaume A. and Yang, Christine and Griffin, Keith J. and Stout, C. David and Johnson, Eric F.},
  year = {2004},
  pages = {35630--35637}
}

@article{eastmanOpenMM8Molecular2023,
  title = {{OpenMM} 8: {Molecular} {Dynamics} {Simulation} with {Machine} {Learning} {Potentials}},
  volume = {128},
  doi = {10.1021/acs.jpcb.3c06662},
  number = {1},
  journal = {J. Phys. Chem. B},
  author = {Eastman, Peter and Galvelis, Raimondas and Peláez, Raúl P. and Abreu, Charlles R. A. and Farr, Stephen E. and Gallicchio, Emilio and Gorenko, Anton and Henry, Michael M. and Hu, Frank and Huang, Jing and Krämer, Andreas and Michel, Julien and Mitchell, Joshua A. and Pande, Vijay S. and Rodrigues, João PGLM and Rodriguez-Guerra, Jaime and Simmonett, Andrew C. and Singh, Sukrit and Swails, Jason and Turner, Philip and Wang, Yuanqing and Zhang, Ivy and Chodera, John D. and De Fabritiis, Gianni and Markland, Thomas E.},
  year = {2023},
  pages = {109--116}
}

@article{sondergaardImprovedTreatmentLigands2011a,
  title = {Improved {Treatment} of {Ligands} and {Coupling} {Effects} in {Empirical} {Calculation} and {Rationalization} of {pKa} {Values}},
  volume = {7},
  doi = {10.1021/ct200133y},
  number = {7},
  journal = {J. Chem. Theory Comput.},
  author = {Søndergaard, Chresten R. and Olsson, Mats H. M. and Rostkowski, Michał and Jensen, Jan H.},
  year = {2011},
  pages = {2284--2295}
}

@article{olssonPROPKA3ConsistentTreatment2011a,
  title = {{PROPKA3}: {Consistent} {Treatment} of {Internal} and {Surface} {Residues} in {Empirical} {pKa} {Predictions}},
  volume = {7},
  doi = {10.1021/ct100578z},
  number = {2},
  journal = {J. Chem. Theory Comput.},
  author = {Olsson, Mats H. M. and Søndergaard, Chresten R. and Rostkowski, Michal and Jensen, Jan H.},
  year = {2011},
  pages = {525--537}
}

@article{trottAutoDockVinaImproving2010,
  title = {{AutoDock} {Vina}: {Improving} the speed and accuracy of docking with a new scoring function, efficient optimization, and multithreading},
  volume = {31},
  doi = {10.1002/jcc.21334},
  number = {2},
  journal = {J. Comput. Chem.},
  author = {Trott, Oleg and Olson, Arthur J.},
  year = {2010},
  pages = {455--461}
}

@article{eberhardtAutoDockVina1202021,
  title = {{AutoDock} {Vina} 1.2.0: {New} {Docking} {Methods}, {Expanded} {Force} {Field}, and {Python} {Bindings}},
  volume = {61},
  doi = {10.1021/acs.jcim.1c00203},
  number = {8},
  journal = {J. Chem. Inf. Model.},
  author = {Eberhardt, Jerome and Santos-Martins, Diogo and Tillack, Andreas F. and Forli, Stefano},
  year = {2021},
  pages = {3891--3898}
}

@article{santos-martinsMeekoMoleculeParametrization2025,
  title = {Meeko: {Molecule} {Parametrization} and {Software} {Interoperability} for {Docking} and {Beyond}},
  volume = {65},
  doi = {10.1021/acs.jcim.5c02271},
  number = {24},
  journal = {J. Chem. Inf. Model.},
  author = {Santos-Martins, Diogo and He, Yiran and Eberhardt, Jerome and Sharma, Parnika and Bruciaferri, Niccolò and Holcomb, Matthew and Llanos, Manuel A. and Hansel-Harris, Althea and Barkdull, Allison Pearl and Tillack, Andreas Frank and Bianco, Giulia and Paulsen, May-Linn and Mato, Joani and Taneja, Ishan and Forli, Stefano},
  year = {2025},
  pages = {13045--13050}
}

@article{oboyleOpenBabelOpen2011,
  title = {Open {Babel}: {An} open chemical toolbox},
  volume = {3},
  doi = {10.1186/1758-2946-3-33},
  number = {1},
  journal = {J. Cheminform.},
  author = {O'Boyle, Noel M. and Banck, Michael and James, Craig A. and Morley, Chris and Vandermeersch, Tim and Hutchison, Geoffrey R.},
  year = {2011},
  pages = {33}
}

@misc{JankocivicOpenmmcliCommandline,
  title = {jankocivic/openmm-cli: {A} command-line interface for running standard molecular dynamics simulations with {OpenMM} and analysis with {MDTraj}.},
  author = {Civi{\'c}, Janko},
  url = {https://github.com/jankocivic/openmm-cli},
  year = {2026},
  note = {GitHub repository, accessed July 2026}
}

@article{heFastHighqualityCharge2020a,
  title = {A fast and high-quality charge model for the next generation general {AMBER} force field},
  volume = {153},
  doi = {10.1063/5.0019056},
  number = {11},
  journal = {J. Chem. Phys.},
  author = {He, Xibing and Man, Viet H. and Yang, Wei and Lee, Tai-Sung and Wang, Junmei},
  year = {2020},
  pages = {114502}
}

@article{baylyWellbehavedElectrostaticPotential1993b,
  title = {A well-behaved electrostatic potential based method using charge restraints for deriving atomic charges: the {RESP} model},
  volume = {97},
  doi = {10.1021/j100142a004},
  number = {40},
  journal = {J. Phys. Chem.},
  author = {Bayly, Christopher I. and Cieplak, Piotr and Cornell, Wendy and Kollman, Peter A.},
  year = {1993},
  pages = {10269--10280}
}

@article{caseAmberTools2023b,
  title = {{AmberTools}},
  volume = {63},
  doi = {10.1021/acs.jcim.3c01153},
  number = {20},
  journal = {J. Chem. Inf. Model.},
  author = {Case, David A. and Aktulga, Hasan Metin and Belfon, Kellon and Cerutti, David S. and Cisneros, G. Andrés and Cruzeiro, Vinícius Wilian D. and Forouzesh, Negin and Giese, Timothy J. and Götz, Andreas W. and Gohlke, Holger and Izadi, Saeed and Kasavajhala, Koushik and Kaymak, Mehmet C. and King, Edward and Kurtzman, Tom and Lee, Tai-Sung and Li, Pengfei and Liu, Jian and Luchko, Tyler and Luo, Ray and Manathunga, Madushanka and Machado, Matias R. and Nguyen, Hai Minh and O’Hearn, Kurt A. and Onufriev, Alexey V. and Pan, Feng and Pantano, Sergio and Qi, Ruxi and Rahnamoun, Ali and Risheh, Ali and Schott-Verdugo, Stephan and Shajan, Akhil and Swails, Jason and Wang, Junmei and Wei, Haixin and Wu, Xiongwu and Wu, Yongxian and Zhang, Shi and Zhao, Shiji and Zhu, Qiang and Cheatham, III, Thomas E. and Roe, Daniel R. and Roitberg, Adrian and Simmerling, Carlos and York, Darrin M. and Nagan, Maria C. and Merz, Jr., Kenneth M.},
  year = {2023},
  pages = {6183--6191}
}

@article{zhaoPyRESPProgramElectrostatic2022,
  title = {{PyRESP}: {A} {Program} for {Electrostatic} {Parameterizations} of {Additive} and {Induced} {Dipole} {Polarizable} {Force} {Fields}},
  volume = {18},
  doi = {10.1021/acs.jctc.2c00230},
  number = {6},
  journal = {J. Chem. Theory Comput.},
  author = {Zhao, Shiji and Wei, Haixin and Cieplak, Piotr and Duan, Yong and Luo, Ray},
  year = {2022},
  pages = {3654--3670}
}

@misc{gaussian16,
  author = {M. J. Frisch and G. W. Trucks and H. B. Schlegel and G. E. Scuseria and M. A. Robb and J. R. Cheeseman and G. Scalmani and V. Barone and G. A. Petersson and H. Nakatsuji and X. Li and M. Caricato and A. V. Marenich and J. Bloino and B. G. Janesko and R. Gomperts and B. Mennucci and H. P. Hratchian and J. V. Ortiz and A. F. Izmaylov and J. L. Sonnenberg and D. Williams-Young and F. Ding and F. Lipparini and F. Egidi and J. Goings and B. Peng and A. Petrone and T. Henderson and D. Ranasinghe and V. G. Zakrzewski and J. Gao and N. Rega and G. Zheng and W. Liang and M. Hada and M. Ehara and K. Toyota and R. Fukuda and J. Hasegawa and M. Ishida and T. Nakajima and Y. Honda and O. Kitao and H. Nakai and T. Vreven and K. Throssell and Montgomery, {Jr.}, J. A. and J. E. Peralta and F. Ogliaro and M. J. Bearpark and J. J. Heyd and E. N. Brothers and K. N. Kudin and V. N. Staroverov and T. A. Keith and R. Kobayashi and J. Normand and K. Raghavachari and A. P. Rendell and J. C. Burant and S. S. Iyengar and J. Tomasi and M. Cossi and J. M. Millam and M. Klene and C. Adamo and R. Cammi and J. W. Ochterski and R. L. Martin and K. Morokuma and O. Farkas and J. B. Foresman and D. J. Fox},
  title = {Gaussian~16 {R}evision {C}.01},
  year = {2016},
  note = {Gaussian Inc. Wallingford CT}
}

@article{shahrokhQuantumMechanicallyDerived2012a,
  title = {Quantum mechanically derived {AMBER}-compatible heme parameters for various states of the cytochrome {P450} catalytic cycle},
  volume = {33},
  doi = {10.1002/jcc.21922},
  number = {2},
  journal = {J. Comput. Chem.},
  author = {Shahrokh, Kiumars and Orendt, Anita and Yost, Garold S. and Cheatham III, Thomas E.},
  year = {2012},
  pages = {119--133}
}

@article{newcombCytochromeP450Compound2006,
  title = {Cytochrome {P450} {Compound} {I}},
  volume = {128},
  doi = {10.1021/ja060048y},
  number = {14},
  journal = {J. Am. Chem. Soc.},
  author = {Newcomb, Martin and Zhang, Rui and Chandrasena, R. Esala P. and Halgrimson, James A. and Horner, John H. and Makris, Thomas M. and Sligar, Stephen G.},
  year = {2006},
  pages = {4580--4581}
}

@article{leeDevelopmentColleSalvettiCorrelationenergy1988,
  title = {Development of the {Colle}-{Salvetti} correlation-energy formula into a functional of the electron density},
  volume = {37},
  doi = {10.1103/PhysRevB.37.785},
  number = {2},
  journal = {Phys. Rev. B},
  publisher = {American Physical Society},
  author = {Lee, Chengteh and Yang, Weitao and Parr, Robert G.},
  year = {1988},
  pages = {785--789}
}

@article{beckeDensityfunctionalThermochemistryIII1993,
  title = {Density‐functional thermochemistry. {III}. {The} role of exact exchange},
  volume = {98},
  doi = {10.1063/1.464913},
  number = {7},
  journal = {J. Chem. Phys.},
  author = {Becke, Axel D.},
  year = {1993},
  pages = {5648--5652}
}

@article{senguptaParameterizationMonovalentIons2021a,
  title = {Parameterization of {Monovalent} {Ions} for the {OPC3}, {OPC}, {TIP3P}-{FB}, and {TIP4P}-{FB} {Water} {Models}},
  volume = {61},
  doi = {10.1021/acs.jcim.0c01390},
  number = {2},
  journal = {J. Chem. Inf. Model.},
  author = {Sengupta, Arkajyoti and Li, Zhen and Song, Lin Frank and Li, Pengfei and Merz, Jr., Kenneth M.},
  year = {2021},
  pages = {869--880}
}

@article{tianFf19SBAminoAcidSpecificProtein2020a,
  title = {{ff19SB}: {Amino}-{Acid}-{Specific} {Protein} {Backbone} {Parameters} {Trained} against {Quantum} {Mechanics} {Energy} {Surfaces} in {Solution}},
  volume = {16},
  doi = {10.1021/acs.jctc.9b00591},
  number = {1},
  journal = {J. Chem. Theory Comput.},
  author = {Tian, Chuan and Kasavajhala, Koushik and Belfon, Kellon A. A. and Raguette, Lauren and Huang, He and Migues, Angela N. and Bickel, John and Wang, Yuzhang and Pincay, Jorge and Wu, Qin and Simmerling, Carlos},
  year = {2020},
  pages = {528--552}
}

@article{jorgensenComparisonSimplePotential1983a,
  title = {Comparison of simple potential functions for simulating liquid water},
  volume = {79},
  doi = {10.1063/1.445869},
  number = {2},
  journal = {J. Chem. Phys.},
  author = {Jorgensen, William L. and Chandrasekhar, Jayaraman and Madura, Jeffry D. and Impey, Roger W. and Klein, Michael L.},
  year = {1983},
  pages = {926--935}
}

@article{hiskeySpectrophotometricStudyAqueous1962a,
  title = {Spectrophotometric {Study} of {Aqueous} {Solutions} of {Warfarin} {Sodium}},
  volume = {51},
  doi = {10.1002/jps.2600510106},
  number = {1},
  journal = {J. Pharm. Sci.},
  author = {Hiskey, C. F. and Bullock, E. and Whitman, G.},
  year = {1962},
  pages = {43--46}
}

@article{ORCA,
  author = {Neese, Frank},
  title = {The ORCA program system},
  journal = {WIREs Comput. Mol. Sci.},
  volume = {2},
  number = {1},
  pages = {73-78},
  doi = {10.1002/wcms.81},
  year = {2012}
}

@article{bjornssonASHMultiScaleMultiTheory2026,
  title = {{ASH}: {A} {Multi}-{Scale}, {Multi}-{Theory} {Modeling} {Program}},
  volume = {47},
  doi = {10.1002/jcc.70359},
  number = {8},
  journal = {J. Comput. Chem.},
  author = {Bjornsson, Ragnar},
  year = {2026},
  pages = {e70359}
}

@article{petersenAccuracyEfficiencyParticle1995a,
  title = {Accuracy and efficiency of the particle mesh {Ewald} method},
  volume = {103},
  doi = {10.1063/1.470043},
  number = {9},
  journal = {J. Chem. Phys.},
  author = {Petersen, Henrik G.},
  year = {1995},
  pages = {3668--3679}
}

@article{McGibbon2015MDTraj,
  title = {MDTraj: A Modern Open Library for the Analysis of
    Molecular Dynamics Trajectories},
  author = {McGibbon, Robert T. and Beauchamp, Kyle A. and Harrigan,
    Matthew P. and Klein, Christoph and Swails, Jason M. and
    Hern{\'a}ndez, Carlos X.  and Schwantes, Christian R. and Wang,
    Lee-Ping and Lane, Thomas J. and Pande, Vijay S.},
  journal = {Biophys. J.},
  volume = {109},
  number = {8},
  pages = {1528 -- 1532},
  year = {2015},
  doi = {10.1016/j.bpj.2015.08.015}
}

@article{bannwarthExtendedTightbindingQuantum2021,
  title = {Extended tight-binding quantum chemistry methods},
  volume = {11},
  doi = {10.1002/wcms.1493},
  number = {2},
  journal = {WIREs Comput. Mol. Sci.},
  author = {Bannwarth, Christoph and Caldeweyher, Eike and Ehlert, Sebastian and Hansen, Andreas and Pracht, Philipp and Seibert, Jakob and Spicher, Sebastian and Grimme, Stefan},
  year = {2021},
  pages = {e1493}
}

@article{caldeweyherGenerallyApplicableAtomiccharge2019,
  title = {A generally applicable atomic-charge dependent {London} dispersion correction},
  volume = {150},
  doi = {10.1063/1.5090222},
  number = {15},
  journal = {J. Chem. Phys.},
  author = {Caldeweyher, Eike and Ehlert, Sebastian and Hansen, Andreas and Neugebauer, Hagen and Spicher, Sebastian and Bannwarth, Christoph and Grimme, Stefan},
  year = {2019},
  pages = {154122}
}

@article{dickmannDifferentialRolesArg972004,
  title = {Differential {Roles} of {Arg97}, {Asp293}, and {Arg108} in {Enzyme} {Stability} and {Substrate} {Specificity} of {CYP2C9}},
  volume = {65},
  doi = {10.1124/mol.65.4.842},
  number = {4},
  journal = {Mol. Pharmacol.},
  publisher = {Elsevier},
  author = {Dickmann, Leslie J. and Locuson, Charles W. and Jones, Jeffrey P. and Rettie, Allan E.},
  year = {2004},
  pages = {842--850}
}

@article{mosherFunctionalAnalysisPhenylalanine2008,
  title = {Functional {Analysis} of {Phenylalanine} {Residues} in the {Active} {Site} of {Cytochrome} {P450} {2C9}},
  volume = {47},
  doi = {10.1021/bi801231m},
  number = {45},
  journal = {Biochemistry},
  author = {Mosher, Carrie M. and Hummel, Matthew A. and Tracy, Timothy S. and Rettie, Allan E.},
  year = {2008},
  pages = {11725--11734}
}

@article{sosa1989selection,
  title = {Selection of the reduced virtual space for correlated calculations. {A}n application to the energy and dipole moment of {H$_2$O}},
  author = {Sosa, Carlos and Geertsen, Jan and Trucks, Gary W. and Bartlett, Rodney J. and Franz, James A.},
  journal = {Chem. Phys. Lett.},
  volume = {159},
  number = {2--3},
  pages = {148--154},
  year = {1989},
  doi = {10.1016/0009-2614(89)87399-3}
}

@article{grimsley2019adapt,
  title = {An adaptive variational algorithm for exact molecular simulations on a quantum computer},
  author = {Grimsley, Harper R. and Economou, Sophia E. and Barnes, Edwin and Mayhall, Nicholas J.},
  journal = {Nat. Commun.},
  volume = {10},
  number = {1},
  pages = {3007},
  year = {2019},
  doi = {10.1038/s41467-019-10988-2}
}

@misc{chakraborty2026scalablequantumcircuitgeneration,
  title = {Scalable quantum circuit generation for iterative ground state approximation using {M}ajorana Propagation},
  author = {Rahul Chakraborty and Aaron Miller and Anton Nykänen and Özlem Salehi and Fabio Tarocco and Fabijan Pavošević and Pi. A. B. Haase and Martina Stella and Adam Glos},
  year = {2026},
  eprint = {2603.23444},
  archiveprefix = {arXiv},
  primaryclass = {quant-ph}
}

@misc{miller2025simulation,
  title = {Simulation of Fermionic circuits using Majorana Propagation},
  author = {Aaron Miller and Joachim Favre and Zoë Holmes and Özlem Salehi and Rahul Chakraborty and Anton Nykänen and Zoltán Zimborás and Adam Glos and Guillermo García-Pérez},
  year = {2025},
  eprint = {2503.18939},
  archiveprefix = {arXiv},
  primaryclass = {quant-ph}
}

@article{du2016functional,
  title = {Functional Characterization of Human {CYP2C9} Allelic Variants in {COS-7} Cells},
  author = {Du, Huihui and Wei, Zhiyun and Yan, Yucai and Xiong, Yuyu and Zhang, Xiaoqing and Shen, Lu and Ruan, Yunfeng and Wu, Xi and Xu, Qingqing and He, Lin and Qin, Shengying},
  journal = {Front. Pharmacol.},
  volume = {7},
  pages = {98},
  year = {2016},
  doi = {10.3389/fphar.2016.00098}
}

@article{liu2012decreased,
  title = {Decreased Warfarin Clearance Associated With the {CYP2C9} {R150H} (*8) Polymorphism},
  author = {Liu, Y. and Jeong, H. and Takahashi, H. and Drozda, K. and Patel, S. R. and Shapiro, N. L. and Nutescu, E. A. and Cavallari, L. H.},
  journal = {Clin. Pharmacol. Ther.},
  volume = {91},
  number = {4},
  pages = {660--665},
  year = {2012},
  doi = {10.1038/clpt.2011.269}
}

@article{sullivan1996role,
  title = {The role of the {CYP2C9}-{Leu359} allelic variant in the tolbutamide polymorphism},
  author = {Sullivan-Klose, Theresa H. and Ghanayem, Burhan I. and Bell, Douglas A. and Zhang, Zhi-Yi and Kaminsky, Laurence S. and Shenfield, Gillian M. and Miners, John O. and Birkett, Donald J. and Goldstein, Joyce A.},
  journal = {Pharmacogenetics},
  volume = {6},
  number = {4},
  pages = {341--349},
  year = {1996},
  doi = {10.1097/00008571-199608000-00007}
}

@article{shaik2005theoretical,
  title = {Theoretical Perspective on the Structure and Mechanism of Cytochrome {P450} Enzymes},
  author = {Shaik, Sason and Kumar, Devesh and de Visser, Samu{\"e}l P. and Altun, Ahmet and Thiel, Walter},
  journal = {Chem. Rev.},
  volume = {105},
  number = {6},
  pages = {2279--2328},
  year = {2005},
  doi = {10.1021/cr030722j}
}

@article{bathelt2003aromatic,
  title = {Aromatic Hydroxylation by Cytochrome {P450}: Model Calculations of Mechanism and Substituent Effects},
  author = {Bathelt, Christine M. and Ridder, Lars and Mulholland, Adrian J. and Harvey, Jeremy N.},
  journal = {J. Am. Chem. Soc.},
  volume = {125},
  number = {49},
  pages = {15004--15005},
  year = {2003},
  doi = {10.1021/ja035590q}
}

@article{bathelt2008qmmm,
  title = {{QM}/{MM} Modeling of Benzene Hydroxylation in Human Cytochrome {P450} {2C9}},
  author = {Bathelt, Christine M. and Mulholland, Adrian J. and Harvey, Jeremy N.},
  journal = {J. Phys. Chem. A},
  volume = {112},
  number = {50},
  pages = {13149--13156},
  year = {2008},
  doi = {10.1021/jp8016908}
}

@article{shaik2014tutorial,
  title = {A tutorial for understanding chemical reactivity through the valence bond approach},
  author = {Usharani, Dandamudi and Lai, Wenzhen and Li, Chunsen and Chen, Hui and Danovich, David and Shaik, Sason},
  journal = {Chem. Soc. Rev.},
  volume = {43},
  number = {14},
  pages = {4968--4988},
  year = {2014},
  doi = {10.1039/C4CS00043A}
}

@article{goings2022reliably,
  title = {Reliably assessing the electronic structure of cytochrome {P450} on today's classical computers and tomorrow's quantum computers},
  author = {Goings, Joshua J. and White, Alec and Lee, Joonho and Tautermann, Christofer S. and Degroote, Matthias and Gidney, Craig and Shiozaki, Toru and Babbush, Ryan and Rubin, Nicholas C.},
  journal = {Proc. Natl Acad. Sci. USA},
  volume = {119},
  number = {38},
  pages = {e2203533119},
  year = {2022},
  doi = {10.1073/pnas.2203533119}
}

@article{lai2016hydrogen,
  title = {Hydrogen Abstraction of Camphor Catalyzed by Cytochrome {P450$_{cam}$}: A {QM}/{MM} Study},
  author = {Lai, Rui and Li, Hui},
  journal = {J. Phys. Chem. B},
  volume = {120},
  number = {48},
  pages = {12312--12320},
  year = {2016},
  doi = {10.1021/acs.jpcb.6b09923}
}

@article{lonsdale2010inclusion,
  title = {Inclusion of Dispersion Effects Significantly Improves Accuracy of Calculated Reaction Barriers for Cytochrome {P450} Catalyzed Reactions},
  author = {Lonsdale, Richard and Harvey, Jeremy N. and Mulholland, Adrian J.},
  journal = {J. Phys. Chem. Lett.},
  volume = {1},
  number = {21},
  pages = {3232--3237},
  year = {2010},
  doi = {10.1021/jz101279n}
}

@article{lonsdale2012effects,
  title = {Effects of Dispersion in Density Functional Based Quantum Mechanical/Molecular Mechanical Calculations on Cytochrome {P450} Catalyzed Reactions},
  author = {Lonsdale, Richard and Harvey, Jeremy N. and Mulholland, Adrian J.},
  journal = {J. Chem. Theory Comput.},
  volume = {8},
  number = {11},
  pages = {4637--4645},
  year = {2012},
  doi = {10.1021/ct300329h}
}

@article{lonsdale2013qmmm,
  title = {Quantum Mechanics/Molecular Mechanics Modeling of Regioselectivity of Drug Metabolism in Cytochrome {P450} {2C9}},
  author = {Lonsdale, Richard and Houghton, Kerensa T. and {\.Z}urek, Jolanta and Bathelt, Christine M. and Foloppe, Nicolas and de Groot, Marcel J. and Harvey, Jeremy N. and Mulholland, Adrian J.},
  journal = {J. Am. Chem. Soc.},
  volume = {135},
  number = {21},
  pages = {8001--8015},
  year = {2013},
  doi = {10.1021/ja402016p}
}

@article{maekawa2017structural,
  title = {Structural Basis of Single-Nucleotide Polymorphisms in Cytochrome {P450} {2C9}},
  author = {Maekawa, Keiko and Adachi, Motoyasu and Matsuzawa, Yumiko and Zhang, Qinghai and Kuroki, Ryota and Saito, Yoshiro and Shah, Manish B.},
  journal = {Biochemistry},
  volume = {56},
  number = {41},
  pages = {5476--5480},
  year = {2017},
  doi = {10.1021/acs.biochem.7b00795}
}

@article{rydberg2014use,
  title = {Use of density functional theory in drug metabolism studies},
  author = {Rydberg, Patrik and J{\o}rgensen, Flemming Steen and Olsen, Lars},
  journal = {Expert Opin. Drug Metab. Toxicol.},
  volume = {10},
  number = {2},
  pages = {215--227},
  year = {2014},
  doi = {10.1517/17425255.2014.864278}
}

@article{gill1999effect,
  title = {The effect of genetic polymorphisms in {CYP2C9} on sulphamethoxazole {N}-hydroxylation},
  author = {Gill, Helen J. and Tjia, John F. and Kitteringham, Neil R. and Pirmohamed, Munir and Back, David J. and Park, B. Kevin},
  journal = {Pharmacogenetics},
  volume = {9},
  number = {1},
  pages = {43--54},
  year = {1999},
  doi = {10.1097/00008571-199902000-00007}
}

@article{guengerich2008cytochrome,
  title = {Cytochrome {P450} and Chemical Toxicology},
  author = {Guengerich, F. Peter},
  journal = {Chem. Res. Toxicol.},
  volume = {21},
  number = {1},
  pages = {70--83},
  year = {2008},
  doi = {10.1021/tx700079z}
}

@article{zanger2013cytochrome,
  title = {Cytochrome {P450} enzymes in drug metabolism: regulation of gene expression, enzyme activities, and impact of genetic variation},
  author = {Zanger, Ulrich M. and Schwab, Matthias},
  journal = {Pharmacol. Ther.},
  volume = {138},
  number = {1},
  pages = {103--141},
  year = {2013},
  doi = {10.1016/j.pharmthera.2012.12.007}
}

@article{rendic2015survey,
  title = {Survey of Human Oxidoreductases and Cytochrome {P450} Enzymes Involved in the Metabolism of Xenobiotic and Natural Chemicals},
  author = {Rendic, Slobodan and Guengerich, F. Peter},
  journal = {Chem. Res. Toxicol.},
  volume = {28},
  number = {1},
  pages = {38--42},
  year = {2015},
  doi = {10.1021/tx500444e}
}

@article{meunier2004mechanism,
  title = {Mechanism of Oxidation Reactions Catalyzed by Cytochrome {P450} Enzymes},
  author = {Meunier, Bernard and de Visser, Samu{\"e}l P. and Shaik, Sason},
  journal = {Chem. Rev.},
  volume = {104},
  number = {9},
  pages = {3947--3980},
  year = {2004},
  doi = {10.1021/cr020443g}
}

@article{denisov2005structure,
  title = {Structure and Chemistry of Cytochrome {P450}},
  author = {Denisov, Ilia G. and Makris, Thomas M. and Sligar, Stephen G. and Schlichting, Ilme},
  journal = {Chem. Rev.},
  volume = {105},
  number = {6},
  pages = {2253--2278},
  year = {2005},
  doi = {10.1021/cr0307143}
}

@article{rettie1992hydroxylation,
  title = {Hydroxylation of warfarin by human {cDNA}-expressed cytochrome {P-450}: a role for {P-4502C9} in the etiology of {(S)}-warfarin-drug interactions},
  author = {Rettie, Allan E. and Korzekwa, Kenneth R. and Kunze, Kent L. and Lawrence, Ross F. and Eddy, A. Craig and Aoyama, Toshifumi and Gelboin, Harry V. and Gonzalez, Frank J. and Trager, William F.},
  journal = {Chem. Res. Toxicol.},
  volume = {5},
  number = {1},
  pages = {54--59},
  year = {1992},
  doi = {10.1021/tx00025a009}
}

@article{kaminsky1997human,
  title = {Human {P450} metabolism of warfarin},
  author = {Kaminsky, Laurence S. and Zhang, Zhi-Yi},
  journal = {Pharmacol. Ther.},
  volume = {73},
  number = {1},
  pages = {67--74},
  year = {1997},
  doi = {10.1016/S0163-7258(96)00140-4}
}

@article{rettie2005clinical,
  title = {Clinical and toxicological relevance of {CYP2C9}: Drug-drug interactions and pharmacogenetics},
  author = {Rettie, Allan E. and Jones, Jeffrey P.},
  journal = {Annu. Rev. Pharmacol. Toxicol.},
  volume = {45},
  number = {1},
  pages = {477--494},
  year = {2005},
  doi = {10.1146/annurev.pharmtox.45.120403.095821}
}

@article{aithal1999association,
  title = {Association of polymorphisms in the cytochrome {P450} {CYP2C9} with warfarin dose requirement and risk of bleeding complications},
  author = {Aithal, Guruprasad P. and Day, Christopher P. and Kesteven, Patrick J. L. and Daly, Ann K.},
  journal = {Lancet},
  volume = {353},
  number = {9154},
  pages = {717--719},
  year = {1999},
  doi = {10.1016/S0140-6736(98)04474-2}
}

@article{kirchheiner2005clinical,
  title = {Clinical consequences of cytochrome {P450} {2C9} polymorphisms},
  author = {Kirchheiner, Julia and Brockm{\"o}ller, J{\"u}rgen},
  journal = {Clin. Pharmacol. Ther.},
  volume = {77},
  number = {1},
  pages = {1--16},
  year = {2005},
  doi = {10.1016/j.clpt.2004.08.009}
}

@article{johnson2017cpic,
  title = {Clinical Pharmacogenetics Implementation Consortium ({CPIC}) Guideline for Pharmacogenetics-Guided Warfarin Dosing: 2017 Update},
  author = {Johnson, Julie A. and Caudle, Kelly E. and Gong, Li and Whirl-Carrillo, Michelle and Stein, C. Michael and Scott, Stuart A. and Lee, Ming Ta Michael and Gage, Brian F. and Kimmel, Stephen E. and Perera, Minoli A. and Anderson, Jeffrey L. and Pirmohamed, Munir and Klein, Teri E. and Limdi, Nita A. and Cavallari, Larisa H. and Wadelius, Mia},
  journal = {Clin. Pharmacol. Ther.},
  volume = {102},
  number = {3},
  pages = {397--404},
  year = {2017},
  doi = {10.1002/cpt.668}
}

@article{warshel1976theoretical,
  title = {Theoretical studies of enzymic reactions: Dielectric, electrostatic and steric stabilization of the carbonium ion in the reaction of lysozyme},
  author = {Warshel, Arieh and Levitt, Michael},
  journal = {J. Mol. Biol.},
  volume = {103},
  number = {2},
  pages = {227--249},
  year = {1976},
  doi = {10.1016/0022-2836(76)90311-9}
}

@article{senn2009qmmm,
  title = {{QM/MM} Methods for Biomolecular Systems},
  author = {Senn, Hans Martin and Thiel, Walter},
  journal = {Angew. Chem. Int. Ed.},
  volume = {48},
  number = {7},
  pages = {1198--1229},
  year = {2009},
  doi = {10.1002/anie.200802019}
}

@article{shaik2010p450,
  title = {{P450} Enzymes: Their Structure, Reactivity, and Selectivity---Modeled by {QM/MM} Calculations},
  author = {Shaik, Sason and Cohen, Shimrit and Wang, Yong and Chen, Hui and Kumar, Devesh and Thiel, Walter},
  journal = {Chem. Rev.},
  volume = {110},
  number = {2},
  pages = {949--1017},
  year = {2010},
  doi = {10.1021/cr900121s}
}

@article{lonsdale2012practical,
  title = {A practical guide to modelling enzyme-catalysed reactions},
  author = {Lonsdale, Richard and Harvey, Jeremy N. and Mulholland, Adrian J.},
  journal = {Chem. Soc. Rev.},
  volume = {41},
  number = {8},
  pages = {3025--3038},
  year = {2012},
  doi = {10.1039/c2cs15297e}
}

@article{schoneboom2002elusive,
  title = {The Elusive Oxidant Species of Cytochrome {P450} Enzymes: Characterization by Combined Quantum Mechanical/Molecular Mechanical ({QM/MM}) Calculations},
  author = {Sch{\"o}neboom, Jan C. and Lin, Hai and Reuter, Nathalie and Thiel, Walter and Cohen, Shimrit and Ogliaro, Fran{\c{c}}ois and Shaik, Sason},
  journal = {J. Am. Chem. Soc.},
  volume = {124},
  number = {27},
  pages = {8142--8151},
  year = {2002},
  doi = {10.1021/ja026279w}
}

@article{cizek1966correlation,
  title = {On the Correlation Problem in Atomic and Molecular Systems. Calculation of Wavefunction Components in {Ursell}-Type Expansion Using Quantum-Field Theoretical Methods},
  author = {{\v{C}}{\'i}{\v{z}}ek, Ji{\v{r}}{\'i}},
  journal = {J. Chem. Phys.},
  volume = {45},
  number = {11},
  pages = {4256--4266},
  year = {1966},
  doi = {10.1063/1.1727484}
}

@article{purvis1982full,
  title = {A full coupled-cluster singles and doubles model: The inclusion of disconnected triples},
  author = {Purvis III, George D. and Bartlett, Rodney J.},
  journal = {J. Chem. Phys.},
  volume = {76},
  number = {4},
  pages = {1910--1918},
  year = {1982},
  doi = {10.1063/1.443164}
}

@article{bartlett2007coupled,
  title = {Coupled-cluster theory in quantum chemistry},
  author = {Bartlett, Rodney J. and Musia{\l}, Monika},
  journal = {Rev. Mod. Phys.},
  volume = {79},
  number = {1},
  pages = {291--352},
  year = {2007},
  doi = {10.1103/RevModPhys.79.291}
}

@article{raghavachari1989fifth,
  title = {A fifth-order perturbation comparison of electron correlation theories},
  author = {Raghavachari, Krishnan and Trucks, Gary W. and Pople, John A. and Head-Gordon, Martin},
  journal = {Chem. Phys. Lett.},
  volume = {157},
  number = {6},
  pages = {479--483},
  year = {1989},
  doi = {10.1016/S0009-2614(89)87395-6}
}

@article{white1992density,
  title = {Density matrix formulation for quantum renormalization groups},
  author = {White, Steven R.},
  journal = {Phys. Rev. Lett.},
  volume = {69},
  number = {19},
  pages = {2863--2866},
  year = {1992},
  doi = {10.1103/PhysRevLett.69.2863}
}

@article{white1993density,
  title = {Density-matrix algorithms for quantum renormalization groups},
  author = {White, Steven R.},
  journal = {Phys. Rev. B},
  volume = {48},
  number = {14},
  pages = {10345--10356},
  year = {1993},
  doi = {10.1103/PhysRevB.48.10345}
}

@article{white1999abinitio,
  title = {{Ab initio} quantum chemistry using the density matrix renormalization group},
  author = {White, Steven R. and Martin, Richard L.},
  journal = {J. Chem. Phys.},
  volume = {110},
  number = {9},
  pages = {4127--4130},
  year = {1999},
  doi = {10.1063/1.478295}
}

@article{chan2011density,
  title = {The Density Matrix Renormalization Group in Quantum Chemistry},
  author = {Chan, Garnet Kin-Lic and Sharma, Sandeep},
  journal = {Annu. Rev. Phys. Chem.},
  volume = {62},
  number = {1},
  pages = {465--481},
  year = {2011},
  doi = {10.1146/annurev-physchem-032210-103338}
}

@article{baiardi2020density,
  title = {The density matrix renormalization group in chemistry and molecular physics: Recent developments and new challenges},
  author = {Baiardi, Alberto and Reiher, Markus},
  journal = {J. Chem. Phys.},
  volume = {152},
  number = {4},
  pages = {040903},
  year = {2020},
  doi = {10.1063/1.5129672}
}

@article{aspuru2005simulated,
  title = {Simulated Quantum Computation of Molecular Energies},
  author = {Aspuru-Guzik, Al{\'a}n and Dutoi, Anthony D. and Love, Peter J. and Head-Gordon, Martin},
  journal = {Science},
  volume = {309},
  number = {5741},
  pages = {1704--1707},
  year = {2005},
  doi = {10.1126/science.1113479}
}

@article{lee2021even,
  title = {Even More Efficient Quantum Computations of Chemistry Through Tensor Hypercontraction},
  author = {Lee, Joonho and Berry, Dominic W. and Gidney, Craig and Huggins, William J. and McClean, Jarrod R. and Wiebe, Nathan and Babbush, Ryan},
  journal = {PRX Quantum},
  volume = {2},
  number = {3},
  pages = {030305},
  year = {2021},
  doi = {10.1103/PRXQuantum.2.030305}
}

@article{abrams1999quantum,
  title = {Quantum Algorithm Providing Exponential Speed Increase for Finding Eigenvalues and Eigenvectors},
  author = {Abrams, Daniel S. and Lloyd, Seth},
  journal = {Phys. Rev. Lett.},
  volume = {83},
  number = {24},
  pages = {5162--5165},
  year = {1999},
  doi = {10.1103/PhysRevLett.83.5162}
}

@article{lee2023evaluating,
  title = {Evaluating the evidence for exponential quantum advantage in ground-state quantum chemistry},
  author = {Lee, Seunghoon and Lee, Joonho and Zhai, Huanchen and Tong, Yu and Dalzell, Alexander M. and Kumar, Ashutosh and Helms, Phillip and Gray, Johnnie and Cui, Zhi-Hao and Liu, Wenyuan and Kastoryano, Michael and Babbush, Ryan and Preskill, John and Reichman, David R. and Campbell, Earl T. and Valeev, Edward F. and Lin, Lin and Chan, Garnet Kin-Lic},
  journal = {Nat. Commun.},
  volume = {14},
  number = {1},
  pages = {1952},
  year = {2023},
  doi = {10.1038/s41467-023-37587-6}
}

@article{fomichev2024initial,
  title = {Initial State Preparation for Quantum Chemistry on Quantum Computers},
  author = {Fomichev, Stepan and Hejazi, Kasra and Zini, Modjtaba Shokrian and Kiser, Matthew and Fraxanet, Joana and Casares, Pablo Antonio Moreno and Delgado, Alain and Huh, Joonsuk and Voigt, Arne-Christian and Mueller, Jonathan E. and Arrazola, Juan Miguel},
  journal = {PRX Quantum},
  volume = {5},
  number = {4},
  pages = {040339},
  year = {2024},
  doi = {10.1103/PRXQuantum.5.040339}
}

@article{pople1954self,
  title = {Self-Consistent Orbitals for Radicals},
  author = {Pople, J. A. and Nesbet, R. K.},
  journal = {J. Chem. Phys.},
  volume = {22},
  number = {3},
  pages = {571--572},
  year = {1954},
  doi = {10.1063/1.1740120}
}

@article{dunning1989gaussian,
  title = {{G}aussian basis sets for use in correlated molecular calculations. {I}. {T}he atoms boron through neon and hydrogen},
  author = {Dunning, Jr., Thom H.},
  journal = {J. Chem. Phys.},
  volume = {90},
  number = {2},
  pages = {1007--1023},
  year = {1989},
  doi = {10.1063/1.456153}
}

@article{balabanov2005systematically,
  title = {Systematically convergent basis sets for transition metals. {I}. {A}ll-electron correlation consistent basis sets for the 3d elements {Sc}--{Zn}},
  author = {Balabanov, Nikolai B. and Peterson, Kirk A.},
  journal = {J. Chem. Phys.},
  volume = {123},
  number = {6},
  pages = {064107},
  year = {2005},
  doi = {10.1063/1.1998907}
}

@article{neese2025orca6,
  title = {Software Update: The {ORCA} Program System---Version 6.0},
  author = {Neese, Frank},
  journal = {WIREs Comput. Mol. Sci.},
  volume = {15},
  number = {2},
  pages = {e70019},
  year = {2025},
  doi = {10.1002/wcms.70019}
}

@article{sun2018pyscf,
  title = {{PySCF}: the {P}ython-based simulations of chemistry framework},
  author = {Sun, Qiming and Berkelbach, Timothy C. and Blunt, Nick S. and Booth, George H. and Guo, Sheng and Li, Zhendong and Liu, Junzi and McClain, James D. and Sayfutyarova, Elvira R. and Sharma, Sandeep and Wouters, Sebastian and Chan, Garnet Kin-Lic},
  journal = {WIREs Comput. Mol. Sci.},
  volume = {8},
  number = {1},
  pages = {e1340},
  year = {2018},
  doi = {10.1002/wcms.1340}
}

@article{sun2020recent,
  title = {Recent developments in the {PySCF} program package},
  author = {Sun, Qiming and Zhang, Xing and Banerjee, Samragni and Bao, Peng and Barbry, Marc and Blunt, Nick S. and Bogdanov, Nikolay A. and Booth, George H. and Chen, Jia and Cui, Zhi-Hao and Eriksen, Janus J. and Gao, Yang and Guo, Sheng and Hermann, Jan and Hermes, Matthew R. and Koh, Kevin and Koval, Peter and Lehtola, Susi and Li, Zhendong and Liu, Junzi and Mardirossian, Narbe and McClain, James D. and Motta, Mario and Mussard, Bastien and Pham, Hung Q. and Pulkin, Artem and Purwanto, Wirawan and Robinson, Paul J. and Ronca, Enrico and Sayfutyarova, Elvira R. and Scheurer, Maximilian and Schurkus, Henry F. and Smith, James E. T. and Sun, Chong and Sun, Shi-Ning and Upadhyay, Shiv and Wagner, Lucas K. and Wang, Xiao and White, Alec and Whitfield, James Daniel and Williamson, Mark J. and Wouters, Sebastian and Yang, Jun and Yu, Jason M. and Zhu, Tianyu and Berkelbach, Timothy C. and Sharma, Sandeep and Sokolov, Alexander Yu. and Chan, Garnet Kin-Lic},
  journal = {J. Chem. Phys.},
  volume = {153},
  number = {2},
  pages = {024109},
  year = {2020},
  doi = {10.1063/5.0006074}
}

@article{moller1934note,
  title = {Note on an Approximation Treatment for Many-Electron Systems},
  author = {M{\o}ller, Chr. and Plesset, M. S.},
  journal = {Phys. Rev.},
  volume = {46},
  number = {7},
  pages = {618--622},
  year = {1934},
  doi = {10.1103/PhysRev.46.618}
}

@article{lowdin1955quantum,
  title = {Quantum Theory of Many-Particle Systems. {I}. {P}hysical Interpretations by Means of Density Matrices, Natural Spin-Orbitals, and Convergence Problems in the Method of Configurational Interaction},
  author = {L{\"o}wdin, Per-Olov},
  journal = {Phys. Rev.},
  volume = {97},
  number = {6},
  pages = {1474--1489},
  year = {1955},
  doi = {10.1103/PhysRev.97.1474}
}

@article{taube2005frozen,
  title = {Frozen Natural Orbitals: Systematic Basis Set Truncation for Coupled-Cluster Theory},
  author = {Taube, Andrew G. and Bartlett, Rodney J.},
  journal = {Collect. Czechoslov. Chem. Commun.},
  volume = {70},
  number = {6},
  pages = {837--850},
  year = {2005},
  doi = {10.1135/cccc20050837}
}

@article{taube2008frozen,
  title = {Frozen natural orbital coupled-cluster theory: Forces and application to decomposition of nitroethane},
  author = {Taube, Andrew G. and Bartlett, Rodney J.},
  journal = {J. Chem. Phys.},
  volume = {128},
  number = {16},
  pages = {164101},
  year = {2008},
  doi = {10.1063/1.2902285}
}

@article{xiang1996density,
  title = {Density-matrix renormalization-group method in momentum space},
  author = {Xiang, T.},
  journal = {Phys. Rev. B},
  volume = {53},
  number = {16},
  pages = {R10445--R10448},
  year = {1996},
  doi = {10.1103/PhysRevB.53.R10445}
}

@article{chan2002highly,
  title = {Highly correlated calculations with a polynomial cost algorithm: {A} study of the density matrix renormalization group},
  author = {Chan, Garnet Kin-Lic and Head-Gordon, Martin},
  journal = {J. Chem. Phys.},
  volume = {116},
  number = {11},
  pages = {4462--4476},
  year = {2002},
  doi = {10.1063/1.1449459}
}

@article{davidson1975iterative,
  title = {The iterative calculation of a few of the lowest eigenvalues and corresponding eigenvectors of large real-symmetric matrices},
  author = {Davidson, Ernest R.},
  journal = {J. Comput. Phys.},
  volume = {17},
  number = {1},
  pages = {87--94},
  year = {1975},
  doi = {10.1016/0021-9991(75)90065-0}
}

@article{legeza1996accuracy,
  title = {Accuracy of the density-matrix renormalization-group method},
  author = {Legeza, {\"O}rs and F{\'a}th, G{\'a}bor},
  journal = {Phys. Rev. B},
  volume = {53},
  number = {21},
  pages = {14349--14358},
  year = {1996},
  doi = {10.1103/PhysRevB.53.14349}
}

@article{olivares2015abinitio,
  title = {The \textit{ab-initio} density matrix renormalization group in practice},
  author = {Olivares-Amaya, Roberto and Hu, Weifeng and Nakatani, Naoki and Sharma, Sandeep and Yang, Jun and Chan, Garnet Kin-Lic},
  journal = {J. Chem. Phys.},
  volume = {142},
  number = {3},
  pages = {034102},
  year = {2015},
  doi = {10.1063/1.4905329}
}

@article{xiang2024distributed,
  title = {Distributed Multi-{GPU} Ab Initio Density Matrix Renormalization Group Algorithm with Applications to the {P}-Cluster of Nitrogenase},
  author = {Xiang, Chunyang and Jia, Weile and Fang, Wei-Hai and Li, Zhendong},
  journal = {J. Chem. Theory Comput.},
  volume = {20},
  number = {2},
  pages = {775--786},
  year = {2024},
  doi = {10.1021/acs.jctc.3c01228}
}

@article{menczer2024parallel,
  title = {Parallel Implementation of the Density Matrix Renormalization Group Method Achieving a Quarter {petaFLOPS} Performance on a Single {DGX-H100} {GPU} Node},
  author = {Menczer, Andor and van Damme, Maarten and Rask, Alan and Huntington, Lee and Hammond, Jeff and Xantheas, Sotiris S. and Ganahl, Martin and Legeza, {\"O}rs},
  journal = {J. Chem. Theory Comput.},
  volume = {20},
  number = {19},
  pages = {8397--8404},
  year = {2024},
  doi = {10.1021/acs.jctc.4c00903}
}

@article{peruzzo2014variational,
  title = {A variational eigenvalue solver on a photonic quantum processor},
  author = {Peruzzo, Alberto and McClean, Jarrod and Shadbolt, Peter and Yung, Man-Hong and Zhou, Xiao-Qi and Love, Peter J. and Aspuru-Guzik, Al{\'a}n and O'Brien, Jeremy L.},
  journal = {Nat. Commun.},
  volume = {5},
  number = {1},
  pages = {4213},
  year = {2014},
  doi = {10.1038/ncomms5213}
}

@article{mcclean2016theory,
  title = {The theory of variational hybrid quantum-classical algorithms},
  author = {McClean, Jarrod R. and Romero, Jonathan and Babbush, Ryan and Aspuru-Guzik, Al{\'a}n},
  journal = {New J. Phys.},
  volume = {18},
  number = {2},
  pages = {023023},
  year = {2016},
  doi = {10.1088/1367-2630/18/2/023023}
}

@article{tang2021qubit,
  title = {Qubit-{ADAPT-VQE}: {A}n Adaptive Algorithm for Constructing Hardware-Efficient Ans{\"a}tze on a Quantum Processor},
  author = {Tang, Ho Lun and Shkolnikov, V. O. and Barron, George S. and Grimsley, Harper R. and Mayhall, Nicholas J. and Barnes, Edwin and Economou, Sophia E.},
  journal = {PRX Quantum},
  volume = {2},
  number = {2},
  pages = {020310},
  year = {2021},
  doi = {10.1103/PRXQuantum.2.020310}
}

@article{grimsley2023adapt,
  title = {Adaptive, problem-tailored variational quantum eigensolver mitigates rough parameter landscapes and barren plateaus},
  author = {Grimsley, Harper R. and Barron, George S. and Barnes, Edwin and Economou, Sophia E. and Mayhall, Nicholas J.},
  journal = {npj Quantum Inf.},
  volume = {9},
  number = {1},
  pages = {19},
  year = {2023},
  doi = {10.1038/s41534-023-00681-0}
}

@article{chen2011multireference,
  title = {Multireference and Multiconfiguration Ab Initio Methods in Heme-Related Systems: What Have We Learned So Far?},
  author = {Chen, Hui and Lai, Wenzhen and Shaik, Sason},
  journal = {J. Phys. Chem. B},
  volume = {115},
  number = {8},
  pages = {1727--1742},
  year = {2011},
  doi = {10.1021/jp110016u}
}

@article{lee2019distinguishing,
  title = {Distinguishing artificial and essential symmetry breaking in a single determinant: approach and application to the {C$_{60}$}, {C$_{36}$}, and {C$_{20}$} fullerenes},
  author = {Lee, Joonho and Head-Gordon, Martin},
  journal = {Phys. Chem. Chem. Phys.},
  volume = {21},
  number = {9},
  pages = {4763--4778},
  year = {2019},
  doi = {10.1039/C8CP07613H}
}

@article{lee1989diagnostic,
  title = {A diagnostic for determining the quality of single-reference electron correlation methods},
  author = {Lee, Timothy J. and Taylor, Peter R.},
  journal = {Int. J. Quantum Chem.},
  volume = {36},
  number = {S23},
  pages = {199--207},
  year = {1989},
  doi = {10.1002/qua.560360824}
}

@article{jiang2012multireference,
  title = {Multireference Character for 3d Transition-Metal-Containing Molecules},
  author = {Jiang, Wanyi and DeYonker, Nathan J. and Wilson, Angela K.},
  journal = {J. Chem. Theory Comput.},
  volume = {8},
  number = {2},
  pages = {460--468},
  year = {2012},
  doi = {10.1021/ct2006852}
}

@article{neese2009assessment,
  title = {Assessment of Orbital-Optimized, Spin-Component Scaled Second-Order Many-Body Perturbation Theory for Thermochemistry and Kinetics},
  author = {Neese, Frank and Schwabe, Tobias and Kossmann, Simone and Schirmer, Birgitta and Grimme, Stefan},
  journal = {J. Chem. Theory Comput.},
  volume = {5},
  number = {11},
  pages = {3060--3073},
  year = {2009},
  doi = {10.1021/ct9003299}
}

@article{lee2018regularized,
  title = {Regularized Orbital-Optimized Second-Order {M{\o}ller--Plesset} Perturbation Theory: A Reliable Fifth-Order-Scaling Electron Correlation Model with Orbital Energy Dependent Regularizers},
  author = {Lee, Joonho and Head-Gordon, Martin},
  journal = {J. Chem. Theory Comput.},
  volume = {14},
  number = {10},
  pages = {5203--5219},
  year = {2018},
  doi = {10.1021/acs.jctc.8b00731}
}

@article{eyring1935activated,
  title = {The Activated Complex in Chemical Reactions},
  author = {Eyring, Henry},
  journal = {J. Chem. Phys.},
  volume = {3},
  number = {2},
  pages = {107--115},
  year = {1935},
  doi = {10.1063/1.1749604}
}

@article{kinoshita2005coupled,
  title = {Coupled-cluster method tailored by configuration interaction},
  author = {Kinoshita, Tomoko and Hino, Osamu and Bartlett, Rodney J.},
  journal = {J. Chem. Phys.},
  volume = {123},
  number = {7},
  pages = {074106},
  year = {2005},
  doi = {10.1063/1.2000251}
}

@article{veis2016coupled,
  title = {Coupled Cluster Method with Single and Double Excitations Tailored by Matrix Product State Wave Functions},
  author = {Veis, Libor and Antal{\'i}k, Andrej and Brabec, Ji{\v{r}}{\'i} and Neese, Frank and Legeza, {\"O}rs and Pittner, Ji{\v{r}}{\'i}},
  journal = {J. Phys. Chem. Lett.},
  volume = {7},
  number = {20},
  pages = {4072--4078},
  year = {2016},
  doi = {10.1021/acs.jpclett.6b01908}
}

@article{harvey2006qmmm,
  title = {{QM/MM} modeling of compound {I} active species in cytochrome {P450}, cytochrome {C} peroxidase, and ascorbate peroxidase},
  author = {Harvey, Jeremy N. and Bathelt, Christine M. and Mulholland, Adrian J.},
  journal = {J. Comput. Chem.},
  volume = {27},
  number = {12},
  pages = {1352--1362},
  year = {2006},
  doi = {10.1002/jcc.20446}
}

@article{rittle2010cytochrome,
  title = {Cytochrome {P450} Compound {I}: Capture, Characterization, and {C-H} Bond Activation Kinetics},
  author = {Rittle, Jonathan and Green, Michael T.},
  journal = {Science},
  volume = {330},
  number = {6006},
  pages = {933--937},
  year = {2010},
  doi = {10.1126/science.1193478}
}

@misc{kitaev1995quantum,
  title = {Quantum measurements and the {Abelian} Stabilizer Problem},
  author = {Kitaev, A. Yu.},
  year = {1995},
  eprint = {quant-ph/9511026},
  archiveprefix = {arXiv},
  primaryclass = {quant-ph}
}

@misc{tubman2018postponing,
  title = {Postponing the Orthogonality Catastrophe: Efficient State Preparation for Electronic Structure Simulations on Quantum Devices},
  author = {Tubman, Norm M. and Mejuto-Zaera, Carlos and Epstein, Jeffrey M. and Hait, Diptarka and Levine, Daniel S. and Huggins, William and Jiang, Zhang and McClean, Jarrod R. and Babbush, Ryan and Head-Gordon, Martin and Whaley, K. Birgitta},
  year = {2018},
  eprint = {1809.05523},
  archiveprefix = {arXiv},
  primaryclass = {quant-ph}
}

@article{ross2014optimal,
  title = {Optimal ancilla-free {C}lifford+{T} approximation of z-rotations},
  author = {Ross, Neil J. and Selinger, Peter},
  journal = {Quantum Inf. Comput.},
  volume = {16},
  number = {11--12},
  pages = {901--953},
  year = {2016},
  eprint = {1403.2975},
  archiveprefix = {arXiv}
}

@misc{bay2026quantum,
  title = {Quantum simulation of nanographenes and Trotter error cancellation},
  author = {Bay-Smidt, Andreas Juul and Glaser, Nina and Fabian, Marcel D and Campbell, Earl T and Blunt, Nick S and Solomon, Gemma C},
  year = {2026},
  eprint = {2605.00745},
  archiveprefix = {arXiv},
  primaryclass = {quant-ph}
}

@article{ku2026benchmarking,
  title = {Benchmarking quantum simulation of chemical {H}amiltonians using the sorted-list encoding},
  author = {Ku, Calvin and Chen, Yu-Cheng and Hu, Alice and Hsieh, Min-Hsiu},
  journal = {Phys. Rev. Res.},
  volume = {8},
  number = {3},
  pages = {033091},
  year = {2026},
  doi = {10.1103/6q7b-h9db}
}

@article{mehendale2025estimating,
  title = {Estimating {T}rotter approximation errors to optimize {H}amiltonian partitioning for lower eigenvalue errors},
  author = {Mehendale, Shashank G. and Mart{\'\i}nez-Mart{\'\i}nez, Luis A. and Kamath, Prathami Divakar and Izmaylov, Artur F.},
  journal = {Digit. Discov.},
  volume = {4},
  number = {12},
  pages = {3540--3551},
  year = {2025},
  doi = {10.1039/D5DD00185D}
}

@misc{mohseni2024build,
  title = {How to Build a Quantum Supercomputer: Scaling from Hundreds to Millions of Qubits},
  author = {Mohseni, Masoud and Scherer, Artur and Johnson, K. Grace and Wertheim, Oded and Otten, Matthew and Anand, Namit and Aadit, Navid Anjum and Alexeev, Yuri and Ben-Shach, Gilad and Bresniker, Kirk M. and others},
  year = {2024},
  eprint = {2411.10406},
  archiveprefix = {arXiv},
  primaryclass = {quant-ph}
}

@article{low2025fast,
  title = {Fast Quantum Simulation of Electronic Structure by Spectral Amplification},
  author = {Low, Guang Hao and King, Robbie and Berry, Dominic W. and Han, Qiushi and DePrince III, A. Eugene and White, Alec F. and Babbush, Ryan and Somma, Rolando D. and Rubin, Nicholas C.},
  journal = {Phys. Rev. X},
  volume = {15},
  number = {4},
  pages = {041016},
  year = {2025},
  doi = {10.1103/pb2g-j9cw}
}

@article{babbush2018encoding,
  title = {Encoding Electronic Spectra in Quantum Circuits with Linear {T} Complexity},
  author = {Babbush, Ryan and Gidney, Craig and Berry, Dominic W. and Wiebe, Nathan and McClean, Jarrod and Paler, Alexandru and Fowler, Austin and Neven, Hartmut},
  journal = {Phys. Rev. X},
  volume = {8},
  number = {4},
  pages = {041015},
  year = {2018},
  doi = {10.1103/PhysRevX.8.041015}
}

@article{low2019hamiltonian,
  title = {Hamiltonian simulation by qubitization},
  author = {Low, Guang Hao and Chuang, Isaac L.},
  journal = {Quantum},
  volume = {3},
  pages = {163},
  year = {2019},
  doi = {10.22331/q-2019-07-12-163}
}

@article{wecker2014gate,
  title = {Gate-count estimates for performing quantum chemistry on small quantum computers},
  author = {Wecker, Dave and Bauer, Bela and Clark, Bryan K. and Hastings, Matthew B. and Troyer, Matthias},
  journal = {Phys. Rev. A},
  volume = {90},
  number = {2},
  pages = {022305},
  year = {2014},
  doi = {10.1103/PhysRevA.90.022305}
}

@article{hastings2015improving,
  title = {Improving quantum algorithms for quantum chemistry},
  author = {Hastings, Matthew B. and Wecker, Dave and Bauer, Bela and Troyer, Matthias},
  journal = {Quantum Inf. Comput.},
  volume = {15},
  number = {1--2},
  pages = {1--21},
  year = {2015},
  eprint = {1403.1539},
  archiveprefix = {arXiv}
}

@article{koridon2021orbital,
  title = {Orbital transformations to reduce the 1-norm of the electronic structure Hamiltonian for quantum computing applications},
  author = {Koridon, Emiel and Yalouz, Saad and Senjean, Bruno and Buda, Francesco and O'Brien, Thomas E. and Visscher, Lucas},
  journal = {Phys. Rev. Res.},
  volume = {3},
  number = {3},
  pages = {033127},
  year = {2021},
  doi = {10.1103/PhysRevResearch.3.033127}
}

@article{miller2023bonsai,
  title = {Bonsai Algorithm: Grow Your Own Fermion-to-Qubit Mappings},
  author = {Miller, Aaron and Zimbor{\'a}s, Zolt{\'a}n and Knecht, Stefan and Maniscalco, Sabrina and Garc{\'\i}a-P{\'e}rez, Guillermo},
  journal = {PRX Quantum},
  volume = {4},
  number = {3},
  pages = {030314},
  year = {2023},
  doi = {10.1103/PRXQuantum.4.030314}
}

@article{miller2026treespilation,
  title = {Treespilation: architecture- and state-optimised fermion-to-qubit mappings},
  author = {Miller, Aaron and Glos, Adam and Zimbor{\'a}s, Zolt{\'a}n},
  journal = {npj Quantum Inf.},
  volume = {12},
  number = {1},
  pages = {26},
  year = {2026},
  doi = {10.1038/s41534-025-01170-2}
}

@misc{yamamoto2026pygridsynth,
  title = {pygridsynth: A fast numerical tool for ancilla-free {C}lifford+{T} synthesis},
  author = {Yamamoto, Shuntaro and Yoshioka, Nobuyuki},
  year = {2026},
  eprint = {2604.21333},
  archiveprefix = {arXiv},
  primaryclass = {quant-ph}
}

@article{tarocco2025aegiss,
    author = {Tarocco, Fabio and Haase, Pi A. B. and Pavošević, Fabijan and Krishna, Vijay and Guidoni, Leonardo and Knecht, Stefan and Stella, Martina},
    title = {AEGISS: atomic orbital and entropy-guided inference for active space selection in quantum chemistry},
    journal = {Digital Discovery},
    year = {2026},
    month = {11},
    issn = {2635-098X},
    doi = {10.1039/d6dd00500d},
}

@article{zhai2023block2,
  title = {Block2: A comprehensive open source framework to develop and apply state-of-the-art {DMRG} algorithms in electronic structure and beyond},
  author = {Zhai, Huanchen and Larsson, Henrik R. and Lee, Seunghoon and Cui, Zhi-Hao and Zhu, Tianyu and Sun, Chong and Peng, Linqing and Peng, Ruojing and Liao, Ke and T{\"o}lle, Johannes and Yang, Junjie and Li, Shuoxue and Chan, Garnet Kin-Lic},
  journal = {J. Chem. Phys.},
  volume = {159},
  number = {23},
  pages = {234801},
  year = {2023},
  doi = {10.1063/5.0180424}
}

@article{weigend2005balanced,
  title = {Balanced basis sets of split valence, triple zeta valence and quadruple zeta valence quality for {H} to {Rn}: Design and assessment of accuracy},
  author = {Weigend, Florian and Ahlrichs, Reinhart},
  journal = {Phys. Chem. Chem. Phys.},
  volume = {7},
  number = {18},
  pages = {3297--3305},
  year = {2005},
  doi = {10.1039/B508541A}
}

@article{landau2010frozen,
  title = {Frozen natural orbitals for ionized states within equation-of-motion coupled-cluster formalism},
  author = {Landau, Arie and Khistyaev, Kirill and Dolgikh, Stanislav and Krylov, Anna I.},
  journal = {J. Chem. Phys.},
  volume = {132},
  number = {1},
  pages = {014109},
  year = {2010},
  doi = {10.1063/1.3276630}
}

@book{nielsen2010quantum,
  title = {Quantum Computation and Quantum Information: 10th Anniversary Edition},
  author = {Nielsen, Michael A. and Chuang, Isaac L.},
  publisher = {Cambridge University Press},
  address = {Cambridge},
  year = {2010},
  doi = {10.1017/CBO9780511976667}
}

@article{rocca2024reducing,
  title = {Reducing the Runtime of Fault-Tolerant Quantum Simulations in Chemistry through Symmetry-Compressed Double Factorization},
  author = {Rocca, D. and Cortes, C. L. and Gonthier, J. and Ollitrault, P. J. and Parrish, R. M. and Anselmetti, G.-L. and Degroote, M. and Moll, N. and Santagati, R. and Streif, M.},
  journal = {J. Chem. Theory Comput.},
  volume = {20},
  number = {11},
  pages = {4639--4653},
  year = {2024},
  doi = {10.1021/acs.jctc.4c00352},
  url = {https://doi.org/10.1021/acs.jctc.4c00352}
}

@article{liepuoniute2024simulation,
  title = {Simulation of a {D}iels--{A}lder reaction on a quantum computer},
  author = {Liepuoniute, I. and Motta, M. and Pellegrini, T. and Rice, J. E. and Gujarati, T. P. and Gil, S. and Jones, G. O.},
  journal = {Phys. Chem. Chem. Phys.},
  volume = {26},
  number = {38},
  pages = {25181--25191},
  year = {2024},
  doi = {10.1039/D4CP01314J}
}

@article{zhao2025quantum,
  title = {Quantum-classical auxiliary field quantum {M}onte {C}arlo with matchgate shadows on trapped ion quantum computers},
  author = {Zhao, Luning and Goings, Joshua J. and Aboumrad, Willie and Arrasmith, Andrew and Calderin, Lazaro and Churchill, Spencer and Gabay, Dor and Harvey-Brown, Thea and Hiles, Melanie and Kaja, Magda and Keesan, Matthew and Kulesz, Karolina and Maksymov, Andrii and Maruo, Mei and Mu{\~n}oz, Mauricio and Nijholt, Bas and Schiller, Rebekah and de Sereville, Yvette and Smidutz, Amy and Tripier, Felix and Yao, Grace and Zaveri, Trishal and Collins, Coleman and Roetteler, Martin and Epifanovsky, Evgeny and Kovyrshin, Arseny and Tornberg, Lars and Broo, Anders and Hammond, Jeff R. and Chandani, Zohim and Khalate, Pradnya and Kyoseva, Elica and Chen, Yi-Ting and Kessler, Eric M. and Lin, Cedric Yen-Yu and Ramu, Gandhi and Shaffer, Ryan and Brett, Michael and Huang, Benchen and Hugues, Maxime R. and Takeshita, Tyler Y.},
  journal = {Phys. Rev. Res.},
  volume = {8},
  number = {3},
  pages = {033061},
  year = {2026},
  doi = {10.1103/n1tf-8kr7},
  eprint = {2506.22408},
  archiveprefix = {arXiv}
}

@article{lin2026utility,
  title = {Utility-Scale Quantum State Preparation: Classical Training using {P}auli Path Simulation},
  author = {Lin, Cheng-Ju and Gharibyan, Hrant and Su, Vincent P.},
  journal = {Quantum},
  volume = {10},
  pages = {2014},
  year = {2026},
  doi = {10.22331/q-2026-03-09-2014},
  eprint = {2510.02428},
  archiveprefix = {arXiv},
  primaryclass = {quant-ph}
}

@article{li2025dual,
  title = {Dual role of low-weight {P}auli propagation: A flawed simulator but a powerful initializer for variational quantum algorithms},
  author = {Li, Zong-Liang and Zhang, Shi-Xin},
  journal = {Phys. Rev. Res.},
  volume = {8},
  number = {1},
  pages = {013266},
  year = {2026},
  doi = {10.1103/4kyq-n8jb},
  eprint = {2508.06358},
  archiveprefix = {arXiv}
}

@misc{monaco2025symbolic,
  title = {Symbolic {P}auli Propagation for Gradient-Enabled Pre-Training of Quantum Circuits},
  author = {Monaco, Saverio and Slim, Jamal and Rehm, Florian and Kr{\"u}cker, Dirk and Borras, Kerstin},
  year = {2025},
  eprint = {2512.16674},
  archiveprefix = {arXiv},
  primaryclass = {quant-ph}
}

@misc{miller2026monoprop,
  title = {monoprop: Scaling {P}auli and {M}ajorana propagation via Anticommutation Indices},
  author = {Miller, Aaron},
  year = {2026},
  eprint = {2610.21000},
  archiveprefix = {arXiv},
  primaryclass = {quant-ph}
}

@article{feniou2025greedy,
  title = {Greedy gradient-free adaptive variational quantum algorithms on a noisy intermediate scale quantum computer},
  author = {Feniou, C{\'e}sar and Hassan, Muhammad and Claudon, Baptiste and Courtat, Axel and Adjoua, Olivier and Maday, Yvon and Piquemal, Jean-Philip},
  journal = {Sci. Rep.},
  volume = {15},
  number = {1},
  pages = {18689},
  year = {2025},
  doi = {10.1038/s41598-025-99962-1}
}

@misc{steiger2024sparse,
  title = {Sparse Simulation of {VQE} Circuits for Quantum Chemistry},
  author = {Steiger, Damian S. and H{\"a}ner, Thomas and Genin, Scott N. and Katzgraber, Helmut G.},
  year = {2024},
  eprint = {2404.10047},
  archiveprefix = {arXiv},
  primaryclass = {quant-ph}
}

@article{rall2019simulation,
  title = {Simulation of qubit quantum circuits via {P}auli propagation},
  author = {Rall, Patrick and Liang, Daniel and Cook, Jeremy and Kretschmer, William},
  journal = {Phys. Rev. A},
  volume = {99},
  number = {6},
  pages = {062337},
  year = {2019},
  doi = {10.1103/PhysRevA.99.062337}
}

@article{rudolph2025pauli,
  title = {Pauli Propagation: A Computational Framework for Simulating Quantum Systems},
  author = {Rudolph, Manuel S. and Jones, Tyson and Teng, Yanting and Angrisani, Armando and Holmes, Zo{\"e}},
  journal = {PRX Quantum},
  volume = {7},
  number = {3},
  pages = {032001},
  year = {2026},
  doi = {10.1103/6vd7-l9bn},
  eprint = {2505.21606},
  archiveprefix = {arXiv}
}

@article{Zhou2023CYP2C9,
  author = {Zhou, Yitian and Nevosadov{\'a}, Lenka and Eliasson, Erik and Lauschke, Volker M.},
  title = {Global distribution of functionally important {CYP2C9} alleles and their inferred metabolic consequences},
  journal = {Hum. Genomics},
  year = {2023},
  volume = {17},
  pages = {15},
  doi = {10.1186/s40246-023-00461-z}
}

@article{Lee2021,
  title = {Externally Corrected {CCSD} with Renormalized Perturbative Triples ({R-ecCCSD(T)}) and the Density Matrix Renormalization Group and Selected Configuration Interaction External Sources},
  author = {Lee, Seunghoon and Zhai, Huanchen and Sharma, Sandeep and Umrigar, C. J. and Chan, Garnet Kin-Lic},
  journal = {J. Chem. Theory Comput.},
  volume = {17},
  number = {6},
  pages = {3414--3425},
  year = {2021},
  doi = {10.1021/acs.jctc.1c00205},
  eprint = {2102.12703},
  archiveprefix = {arXiv}
}

@article{Pipek1989,
  author = {Pipek, J{\'a}nos and Mezey, Paul G.},
  title = {A fast intrinsic localization procedure applicable for ab initio
             and semiempirical linear combination of atomic orbital wave functions},
  journal = {J. Chem. Phys.},
  volume = {90},
  number = {9},
  pages = {4916--4926},
  year = {1989},
  doi = {10.1063/1.456588}
}

@article{pulay1980convergence,
  title = {Convergence acceleration of iterative sequences. {T}he case of {SCF} iteration},
  author = {Pulay, P{\'e}ter},
  journal = {Chem. Phys. Lett.},
  volume = {73},
  number = {2},
  pages = {393--398},
  year = {1980},
  doi = {10.1016/0009-2614(80)80396-4}
}

@article{scuseria1986accelerating,
  title = {Accelerating the convergence of the coupled-cluster approach: {T}he use of the {DIIS} method},
  author = {Scuseria, Gustavo E. and Lee, Timothy J. and Schaefer III, Henry F.},
  journal = {Chem. Phys. Lett.},
  volume = {130},
  number = {3},
  pages = {236--239},
  year = {1986},
  doi = {10.1016/0009-2614(86)80461-4}
}

@article{white2005density,
  title = {Density matrix renormalization group algorithms with a single center site},
  author = {White, Steven R.},
  journal = {Phys. Rev. B},
  volume = {72},
  number = {18},
  pages = {180403},
  year = {2005},
  doi = {10.1103/PhysRevB.72.180403}
}

@article{schollwock2011density,
  title = {The density-matrix renormalization group in the age of matrix product states},
  author = {Schollw{\"o}ck, Ulrich},
  journal = {Ann. Phys.},
  volume = {326},
  number = {1},
  pages = {96--192},
  year = {2011},
  doi = {10.1016/j.aop.2010.09.012}
}

@article{behler2007generalized,
  title = {Generalized Neural-Network Representation of High-Dimensional Potential-Energy Surfaces},
  author = {Behler, J{\"o}rg and Parrinello, Michele},
  journal = {Phys. Rev. Lett.},
  volume = {98},
  number = {14},
  pages = {146401},
  year = {2007},
  doi = {10.1103/PhysRevLett.98.146401}
}

@article{unke2021machine,
  title = {Machine Learning Force Fields},
  author = {Unke, Oliver T. and Chmiela, Stefan and Sauceda, Huziel E. and Gastegger, Michael and Poltavsky, Igor and Sch{\"u}tt, Kristof T. and Tkatchenko, Alexandre and M{\"u}ller, Klaus-Robert},
  journal = {Chem. Rev.},
  volume = {121},
  number = {16},
  pages = {10142--10186},
  year = {2021},
  doi = {10.1021/acs.chemrev.0c01111}
}

@article{gonthier2022measurements,
  title = {Measurements as a roadblock to near-term practical quantum advantage in chemistry: Resource analysis},
  author = {Gonthier, J{\'e}r{\^o}me F. and Radin, Maxwell D. and Buda, Corneliu and Doskocil, Eric J. and Abuan, Clena M. and Romero, Jhonathan},
  journal = {Phys. Rev. Res.},
  volume = {4},
  number = {3},
  pages = {033154},
  year = {2022},
  doi = {10.1103/PhysRevResearch.4.033154}
}

@article{bannwarth2019gfn2,
  title = {{GFN2-xTB}---An Accurate and Broadly Parametrized Self-Consistent Tight-Binding Quantum Chemical Method with Multipole Electrostatics and Density-Dependent Dispersion Contributions},
  author = {Bannwarth, Christoph and Ehlert, Sebastian and Grimme, Stefan},
  journal = {J. Chem. Theory Comput.},
  volume = {15},
  number = {3},
  pages = {1652--1671},
  year = {2019},
  doi = {10.1021/acs.jctc.8b01176}
}

@article{mulliken1955electronic,
  title = {Electronic Population Analysis on {LCAO--MO} Molecular Wave Functions. {I}},
  author = {Mulliken, R. S.},
  journal = {J. Chem. Phys.},
  volume = {23},
  number = {10},
  pages = {1833--1840},
  year = {1955},
  doi = {10.1063/1.1740588}
}

@article{noodleman1981valence,
  title = {Valence bond description of antiferromagnetic coupling in transition metal dimers},
  author = {Noodleman, Louis},
  journal = {J. Chem. Phys.},
  volume = {74},
  number = {10},
  pages = {5737--5743},
  year = {1981},
  doi = {10.1063/1.440939}
}

@article{angeli2001introduction,
  title = {Introduction of $n$-electron valence states for multireference perturbation theory},
  author = {Angeli, C. and Cimiraglia, R. and Evangelisti, S. and Leininger, T. and Malrieu, J.-P.},
  journal = {J. Chem. Phys.},
  volume = {114},
  number = {23},
  pages = {10252--10264},
  year = {2001},
  doi = {10.1063/1.1361246}
}

@article{limanni2014multiconfiguration,
  title = {Multiconfiguration Pair-Density Functional Theory},
  author = {Li Manni, Giovanni and Carlson, Rebecca K. and Luo, Sijie and Ma, Dongxia and Olsen, Jeppe and Truhlar, Donald G. and Gagliardi, Laura},
  journal = {J. Chem. Theory Comput.},
  volume = {10},
  number = {9},
  pages = {3669--3680},
  year = {2014},
  doi = {10.1021/ct500483t}
}

@article{jordan1928uber,
  title = {{\"U}ber das {P}aulische {\"A}quivalenzverbot},
  author = {Jordan, P. and Wigner, E.},
  journal = {Z. Phys.},
  volume = {47},
  number = {9--10},
  pages = {631--651},
  year = {1928},
  doi = {10.1007/BF01331938}
}

@article{zgid2008density,
  title = {The density matrix renormalization group self-consistent field method: Orbital optimization with the density matrix renormalization group method in the active space},
  author = {Zgid, Dominika and Nooijen, Marcel},
  journal = {J. Chem. Phys.},
  volume = {128},
  number = {14},
  pages = {144116},
  year = {2008},
  doi = {10.1063/1.2883981}
}

@article{ghosh2008orbital,
  title = {Orbital optimization in the density matrix renormalization group, with applications to polyenes and $\beta$-carotene},
  author = {Ghosh, Debashree and Hachmann, Johannes and Yanai, Takeshi and Chan, Garnet Kin-Lic},
  journal = {J. Chem. Phys.},
  volume = {128},
  number = {14},
  pages = {144117},
  year = {2008},
  doi = {10.1063/1.2883976}
}

@article{weigend2002efficient,
  title = {Efficient use of the correlation consistent basis sets in resolution of the identity {MP2} calculations},
  author = {Weigend, Florian and K{\"o}hn, Andreas and H{\"a}ttig, Christof},
  journal = {J. Chem. Phys.},
  volume = {116},
  number = {8},
  pages = {3175--3183},
  year = {2002},
  doi = {10.1063/1.1445115}
}

@article{weigend1998rimp2,
  title = {{RI-MP2}: optimized auxiliary basis sets and demonstration of efficiency},
  author = {Weigend, Florian and H{\"a}ser, Marco and Patzelt, Holger and Ahlrichs, Reinhart},
  journal = {Chem. Phys. Lett.},
  volume = {294},
  number = {1--3},
  pages = {143--152},
  year = {1998},
  doi = {10.1016/S0009-2614(98)00862-8}
}

@misc{langkabel2026exadmrg,
  title = {exa-dmrg: Toward exascale quantum chemistry with open-source {DMRG}, from a single {CPU} core to hundreds of {GPUs}},
  author = {Langkabel, Fabian and Tarocco, Fabio and Haase, Pi A. B. and Pavo{\v{s}}evi{\'c}, Fabijan and Knecht, Stefan and Di Remigio Eik{\aa}s, Roberto},
  year = {2026},
  eprint = {2611.41837},
  archiveprefix = {arXiv},
  primaryclass = {physics.chem-ph}
}

@misc{zhai2026extrapolation,
  title = {Classical computational simulation of the {FeMo}-cofactor model to chemical accuracy and its implications},
  author = {Zhai, Huanchen and Li, Chenghan and Zhang, Xing and Li, Zhendong and Lee, Seunghoon and Chan, Garnet Kin-Lic},
  year = {2026},
  eprint = {2601.04621},
  archiveprefix = {arXiv},
  primaryclass = {physics.chem-ph},
  url = {https://arxiv.org/abs/2601.04621}
}

\end{document}


\maketitle

\tableofcontents
\clearpage

\section{Enzyme--substrate modeling}
\label{sec:md}

\subsection{Docking}

\begin{figure}[htbp]
\centering
\includegraphics[width=0.74\textwidth]{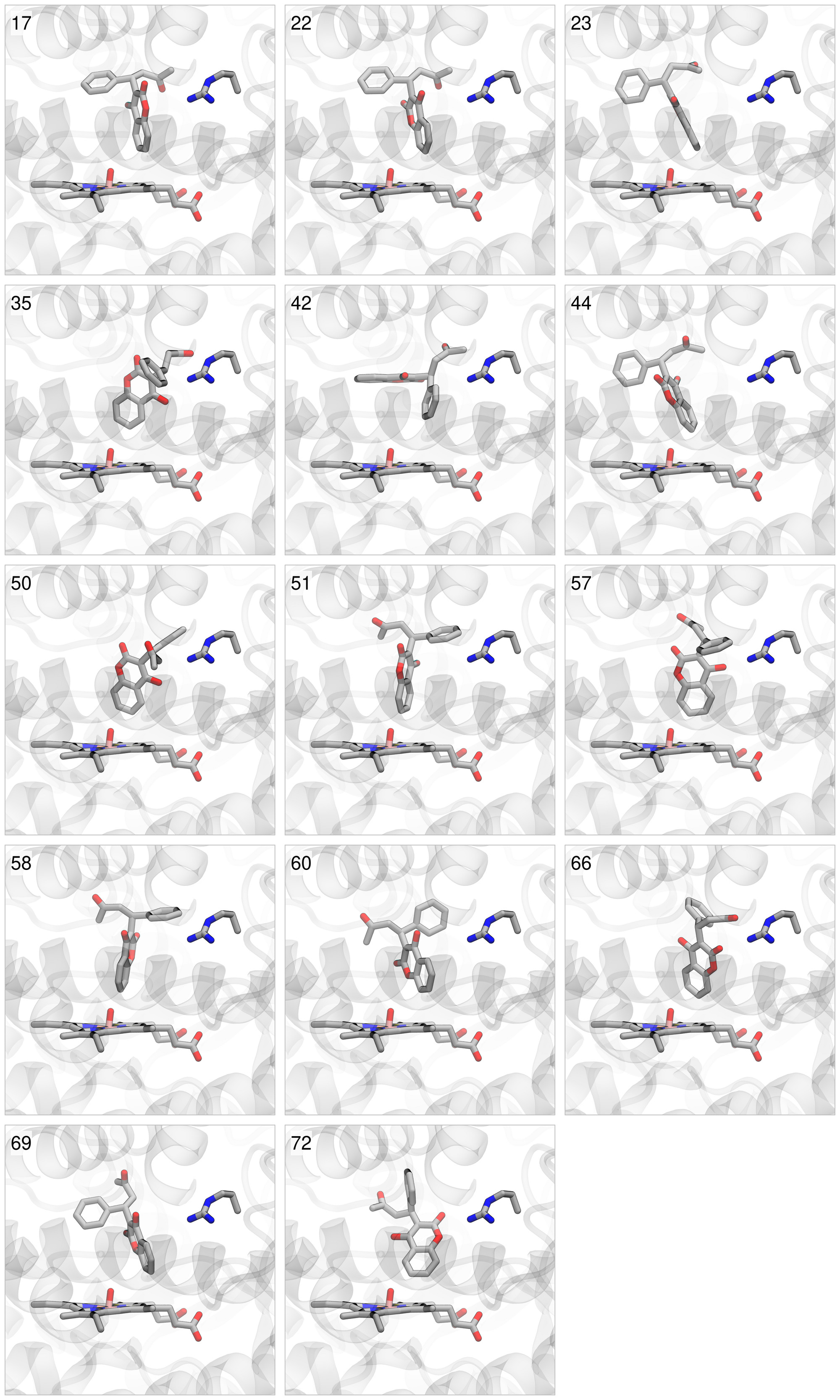}
\caption{Warfarin docking poses in CYP2C9 Compound~I with a negative docking score and an
O$_{\mathrm{oxo}}$--C$_6$ or O$_{\mathrm{oxo}}$--C$_7$ distance below 4.5~\AA{}. Warfarin,
the heme and selected active-site residues are shown as sticks and the surrounding protein as a
transparent cartoon; pose numbers appear in the upper-left corner of each panel.}
\label{fig:docking_poses}
\end{figure}

Of the 100 poses generated by AutoDock Vina, 14 combined a negative docking score with an
O$_{\mathrm{oxo}}$--C$_6$ or O$_{\mathrm{oxo}}$--C$_7$ distance below 4.5~\AA{}
(Supplementary Table~\ref{tab:docking_poses}, Supplementary Fig.~\ref{fig:docking_poses}). Pose~17
placed both carbon atoms close to the ferryl oxygen (3.51 and 3.73~\AA{}), pose~22 was closer to
C$_7$ (3.62~\AA{}) than to C$_6$ (4.56~\AA{}), and pose~23 placed the two at comparable distances
(3.39 and 3.44~\AA{}). Several substrate orientations are therefore geometrically compatible with
the initial oxygen-addition step, and static scores and distances alone do not discriminate between
the competing hydroxylation pathways.

\begin{table}[htbp]
\centering
\caption{Warfarin docking poses in CYP2C9 Compound~I with a negative docking score and an
O$_{\mathrm{oxo}}$--C$_6$ or O$_{\mathrm{oxo}}$--C$_7$ distance below 4.5~\AA{}.}
\label{tab:docking_poses}
\small
\begin{tabular}{rrrr}
\toprule
Pose & Docking score (kcal\,mol$^{-1}$) & $d$(O$_{\mathrm{oxo}}$--C$_7$) (\AA{}) & $d$(O$_{\mathrm{oxo}}$--C$_6$) (\AA{}) \\
\midrule
17 & $-8.06$ & 3.73 & 3.51 \\
22 & $-7.86$ & 3.62 & 4.56 \\
23 & $-7.77$ & 3.44 & 3.39 \\
35 & $-7.34$ & 3.60 & 3.20 \\
42 & $-6.62$ & 4.24 & 3.72 \\
44 & $-6.53$ & 2.95 & 4.11 \\
50 & $-6.13$ & 3.34 & 3.17 \\
51 & $-5.39$ & 2.38 & 3.54 \\
57 & $-4.92$ & 2.56 & 3.67 \\
58 & $-4.85$ & 2.55 & 2.79 \\
60 & $-4.61$ & 4.22 & 5.35 \\
66 & $-2.93$ & 3.20 & 3.37 \\
69 & $-1.65$ & 4.26 & 5.16 \\
72 & $-0.19$ & 3.62 & 2.45 \\
\bottomrule
\end{tabular}
\end{table}

\subsection{Molecular dynamics protocol}

Each system was minimized, heated from 50 to 300~K over 200~ps in the NVT ensemble and equilibrated
for a further 100~ps at 300~K, with harmonic positional restraints of 5~kcal\,mol$^{-1}$\,\AA{}$^{-2}$
on protein heavy atoms, the heme and warfarin throughout both stages. The box density was then
relaxed over 1~ns of restrained NPT equilibration, after which the restraints were released in three
successive 1~ns NPT runs with force constants of 2.5, 1.0 and 0.5~kcal\,mol$^{-1}$\,\AA{}$^{-2}$.
A final 5~ns of unrestrained NPT equilibration preceded the 100~ns production trajectory.

\begin{figure}[htbp]
\centering
\includegraphics[width=\textwidth]{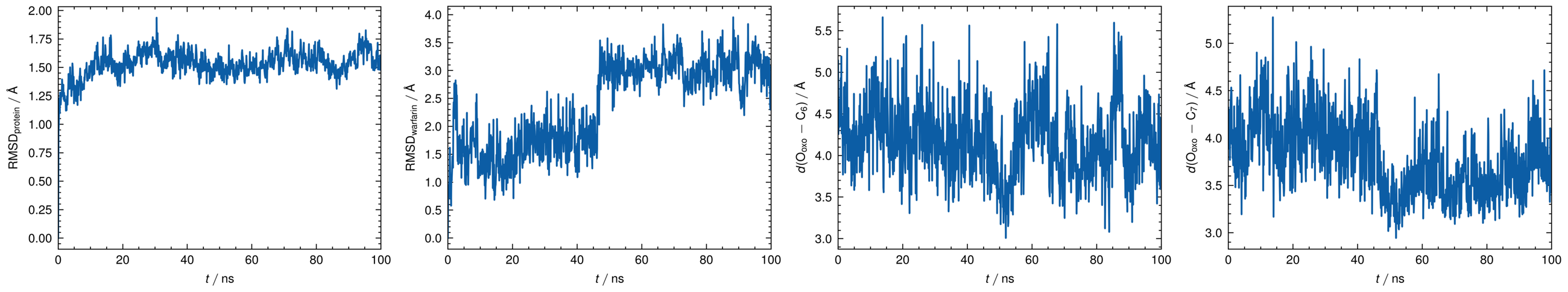}\\[6pt]
\includegraphics[width=\textwidth]{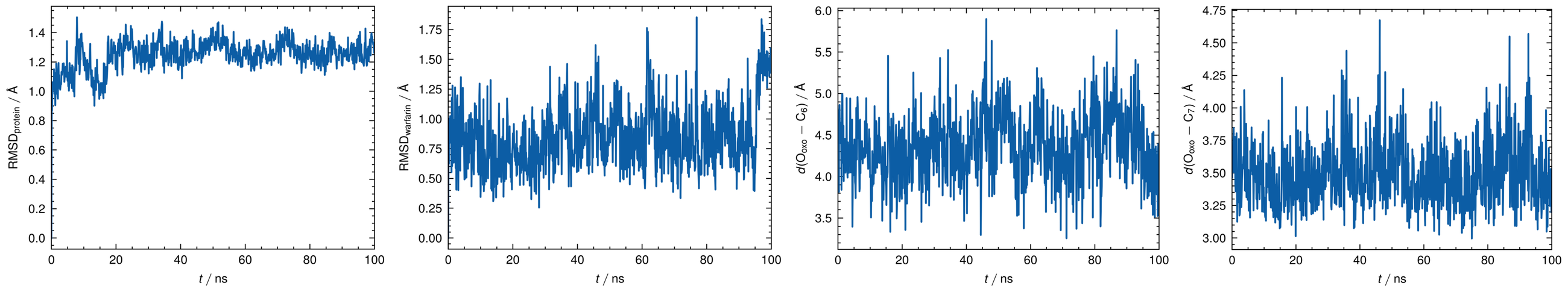}\\[6pt]
\includegraphics[width=\textwidth]{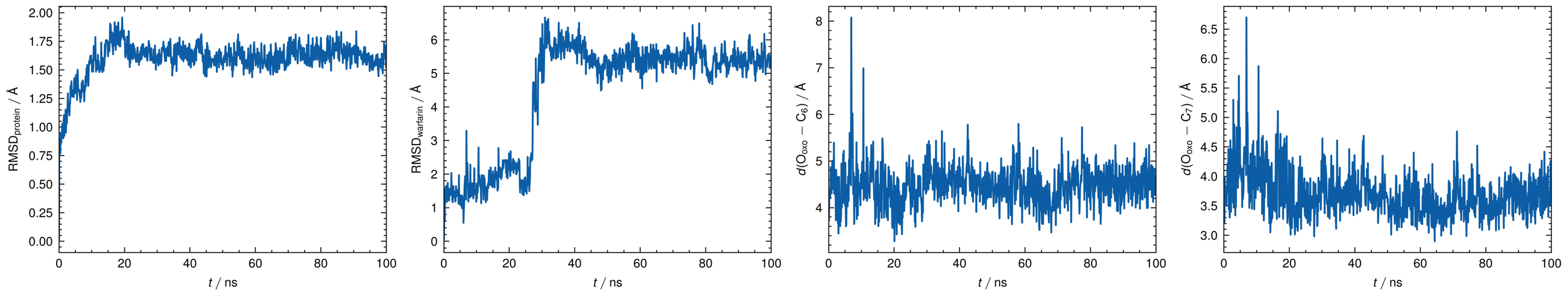}
\caption{Molecular dynamics analysis of poses 17 (top), 22 (middle) and 23 (bottom). From left to
right: protein backbone RMSD, warfarin RMSD, O$_{\mathrm{oxo}}$--C$_6$ distance and
O$_{\mathrm{oxo}}$--C$_7$ distance, over the 100~ns production trajectory.}
\label{fig:md_panels}
\end{figure}

Supplementary Fig.~\ref{fig:md_panels} shows, for each pose, the protein and warfarin RMSD and the
O$_{\mathrm{oxo}}$--C$_6$ and O$_{\mathrm{oxo}}$--C$_7$ distances along the trajectory. The protein
RMSD stabilizes within the first 20~ns in all three cases. The warfarin RMSD shows the
rearrangements described in the main text: a step at $\approx$47~ns for pose~17 and at
$\approx$27~ns for pose~23, after which both substrates remain in place, and no comparable transition
for pose~22.

\section{QM/MM reaction profiles}
\label{sec:qmmm}

Eight snapshots with O$_{\mathrm{oxo}}$--C$_7 < 3.5$~\AA{} were taken from each of the two retained
trajectories, giving 16 relaxed QM/MM scans. The resulting barriers and their decomposition into QM
and MM contributions are listed in Supplementary Table~\ref{tab:barriers}. The MM contribution ranges
from $-6.84$ to $+10.30$\kcal, indicating that the protein environment has a significant effect on the barriers.

\begin{table}[htbp]
\centering
\caption{Activation barriers (kcal\,mol$^{-1}$) for the initial C$_7$--O bond formation from the 16
QM/MM scans, decomposed into QM and MM contributions. Barriers are measured relative to the
lowest-energy point of the reactant region of each scan.}
\label{tab:barriers}
\small
\begin{tabular}{c rrr rrr}
\toprule
& \multicolumn{3}{c}{Pose 17} & \multicolumn{3}{c}{Pose 23} \\
\cmidrule(lr){2-4}\cmidrule(lr){5-7}
Scan & QM/MM & QM & MM & QM/MM & QM & MM \\
\midrule
1 & 35.25 & 37.87 & $-2.62$ & 36.85 & 30.15 & 6.70 \\
2 & 27.73 & 21.60 & 6.13 & 34.07 & 32.78 & 1.29 \\
3 & 29.21 & 36.05 & $-6.84$ & 29.48 & 28.16 & 1.32 \\
4 & 31.73 & 28.84 & 2.88 & 36.98 & 37.10 & $-0.12$ \\
5 & 32.57 & 26.79 & 5.78 & 28.80 & 25.65 & 3.15 \\
6 & 36.71 & 40.68 & $-3.97$ & 38.45 & 32.67 & 5.78 \\
7 & 29.84 & 27.45 & 2.39 & 33.42 & 28.52 & 4.90 \\
8 & 37.88 & 27.59 & 10.30 & 31.77 & 28.50 & 3.27 \\
\bottomrule
\end{tabular}
\end{table}

Supplementary Tables~\ref{tab:mulliken_pose17} and~\ref{tab:mulliken_pose23} report the Mulliken spin
populations and charges~\cite{mulliken1955electronic} together with $\Soo$ for the reactant complexes
and approximate transition states of all 16 scans. In the reactant region, the iron spin population
is 1.28--1.33 (pose~17) and 1.31--1.38 (pose~23) with 0.76--0.84 on the ferryl oxygen, negative spin
on porphyrin and cysteine, and essentially none on warfarin. Spin contamination is modest, $\Soo$ is 1.79--1.81 against 1.75 for
three unpaired electrons, as expected of a broken-symmetry unrestricted description~\cite{noodleman1981valence}. Approaching the transition state, the spin population on iron rises to 1.84--2.13 and 1.83--2.09 respectively, on ferryl oxygen it falls to 0.07--0.27, and warfarin
develops a spin population of $-0.50$ to $-0.69$ while its Mulliken charge rises from near $-1$ to
between $-0.56$ and $-0.74$. The transferred electron is taken up predominantly by the porphyrin
radical.

\begin{table}[htbp]
\caption{Mulliken spin populations and charges for the reactant complexes (RC) and approximate
transition states (TS) of the eight pose~17 scans, at B3LYP-D4/def2-TZVP level in the doublet state. The
scan number is followed by the MD snapshot identifier. Por, porphyrin; War, warfarin.}
\label{tab:mulliken_pose17}
\footnotesize
\setlength{\tabcolsep}{3.5pt}
\centering
\begin{tabular}{llcrrrrrrrrrrr}
\toprule
 & & & & \multicolumn{5}{c}{Mulliken spin population} & \multicolumn{5}{c}{Mulliken charge} \\
\cmidrule(lr){5-9}\cmidrule(lr){10-14}
Scan & Species & $d$(O--C$_7$)/\AA{} & $\Soo$ & Fe & O$_{\mathrm{oxo}}$ & Por & Cys & War & Fe & O$_{\mathrm{oxo}}$ & Por & Cys & War \\
\midrule
1 (559) & RC & 3.3 & 1.79 & 1.31 & 0.81 & $-0.49$ & $-0.63$ & 0.00 & 0.07 & $-0.43$ & 0.56 & $-0.19$ & $-1.00$ \\
 & TS & 1.9 & 1.99 & 2.13 & 0.11 & $-0.19$ & $-0.53$ & $-0.52$ & 0.07 & $-0.51$ & 0.37 & $-0.24$ & $-0.69$ \\
2 (603) & RC & 3.2 & 1.79 & 1.28 & 0.84 & $-0.62$ & $-0.48$ & $-0.01$ & 0.05 & $-0.40$ & 0.67 & $-0.33$ & $-0.99$ \\
 & TS & 1.9 & 1.74 & 1.86 & 0.13 & $-0.16$ & $-0.24$ & $-0.59$ & 0.01 & $-0.45$ & 0.42 & $-0.41$ & $-0.57$ \\
3 (701) & RC & 3.0 & 1.79 & 1.32 & 0.80 & $-0.57$ & $-0.55$ & 0.00 & 0.03 & $-0.44$ & 0.64 & $-0.22$ & $-1.01$ \\
 & TS & 1.9 & 1.74 & 1.86 & 0.07 & $-0.17$ & $-0.19$ & $-0.57$ & $-0.04$ & $-0.46$ & 0.45 & $-0.32$ & $-0.63$ \\
4 (788) & RC & 3.1 & 1.79 & 1.30 & 0.82 & $-0.61$ & $-0.50$ & 0.00 & 0.03 & $-0.43$ & 0.66 & $-0.26$ & $-1.01$ \\
 & TS & 1.9 & 1.77 & 1.91 & 0.10 & $-0.18$ & $-0.27$ & $-0.56$ & 0.01 & $-0.47$ & 0.41 & $-0.32$ & $-0.63$ \\
5 (826) & RC & 3.5 & 1.79 & 1.33 & 0.79 & $-0.47$ & $-0.52$ & $-0.13$ & 0.08 & $-0.48$ & 0.56 & $-0.28$ & $-0.88$ \\
 & TS & 2.0 & 1.78 & 1.87 & 0.23 & $-0.20$ & $-0.39$ & $-0.50$ & 0.06 & $-0.51$ & 0.37 & $-0.36$ & $-0.56$ \\
6 (863) & RC & 2.9 & 1.79 & 1.33 & 0.78 & $-0.62$ & $-0.50$ & 0.01 & 0.03 & $-0.46$ & 0.72 & $-0.27$ & $-1.02$ \\
 & TS & 1.9 & 1.79 & 1.92 & 0.09 & $-0.19$ & $-0.28$ & $-0.54$ & $-0.01$ & $-0.46$ & 0.47 & $-0.33$ & $-0.67$ \\
7 (910) & RC & 3.2 & 1.79 & 1.30 & 0.82 & $-0.64$ & $-0.48$ & 0.00 & 0.02 & $-0.42$ & 0.72 & $-0.31$ & $-1.02$ \\
 & TS & 1.9 & 1.72 & 1.84 & 0.15 & $-0.18$ & $-0.24$ & $-0.57$ & 0.00 & $-0.45$ & 0.44 & $-0.39$ & $-0.60$ \\
8 (919) & RC & 3.3 & 1.79 & 1.31 & 0.81 & $-0.59$ & $-0.53$ & 0.00 & 0.03 & $-0.44$ & 0.68 & $-0.26$ & $-1.02$ \\
 & TS & 1.9 & 1.80 & 1.94 & 0.11 & $-0.19$ & $-0.31$ & $-0.54$ & $-0.01$ & $-0.47$ & 0.45 & $-0.33$ & $-0.65$ \\
\bottomrule
\end{tabular}
\end{table}

\begin{table}[htbp]
\caption{Mulliken spin populations and charges for the reactant complexes (RC) and approximate
transition states (TS) of the eight pose~23 scans, at B3LYP-D4/def2-TZVP level in the doublet state. Scan~5
provides the structures used for the correlated calculations of the main text.}
\label{tab:mulliken_pose23}
\footnotesize
\setlength{\tabcolsep}{3.5pt}
\centering
\begin{tabular}{llcrrrrrrrrrrr}
\toprule
 & & & & \multicolumn{5}{c}{Mulliken spin population} & \multicolumn{5}{c}{Mulliken charge} \\
\cmidrule(lr){5-9}\cmidrule(lr){10-14}
Scan & Species & $d$(O--C$_7$)/\AA{} & $\Soo$ & Fe & O$_{\mathrm{oxo}}$ & Por & Cys & War & Fe & O$_{\mathrm{oxo}}$ & Por & Cys & War \\
\midrule
1 & RC & 3.4 & 1.80 & 1.34 & 0.78 & $-0.58$ & $-0.52$ & $-0.03$ & 0.02 & $-0.45$ & 0.67 & $-0.26$ & $-0.97$ \\
 & TS & 1.8 & 1.87 & 1.96 & 0.22 & $-0.19$ & $-0.31$ & $-0.68$ & $-0.01$ & $-0.46$ & 0.38 & $-0.28$ & $-0.63$ \\
2 & RC & 3.2 & 1.79 & 1.33 & 0.79 & $-0.56$ & $-0.56$ & 0.00 & 0.04 & $-0.44$ & 0.65 & $-0.23$ & $-1.01$ \\
 & TS & 1.8 & 1.96 & 2.09 & 0.19 & $-0.25$ & $-0.43$ & $-0.60$ & 0.02 & $-0.47$ & 0.42 & $-0.24$ & $-0.74$ \\
3 & RC & 3.3 & 1.80 & 1.35 & 0.78 & $-0.67$ & $-0.40$ & $-0.06$ & 0.05 & $-0.48$ & 0.72 & $-0.33$ & $-0.95$ \\
 & TS & 1.8 & 1.77 & 1.83 & 0.24 & $-0.18$ & $-0.20$ & $-0.69$ & $-0.03$ & $-0.45$ & 0.40 & $-0.33$ & $-0.59$ \\
4 & RC & 3.3 & 1.80 & 1.35 & 0.77 & $-0.68$ & $-0.45$ & 0.00 & 0.01 & $-0.47$ & 0.77 & $-0.30$ & $-1.01$ \\
 & TS & 1.8 & 1.85 & 1.94 & 0.22 & $-0.19$ & $-0.28$ & $-0.68$ & $-0.04$ & $-0.46$ & 0.43 & $-0.29$ & $-0.65$ \\
5 & RC & 3.1 & 1.79 & 1.31 & 0.80 & $-0.58$ & $-0.54$ & 0.00 & $-0.01$ & $-0.43$ & 0.69 & $-0.24$ & $-1.01$ \\
 & TS & 1.8 & 1.87 & 1.97 & 0.19 & $-0.21$ & $-0.31$ & $-0.64$ & $-0.05$ & $-0.45$ & 0.45 & $-0.26$ & $-0.69$ \\
6 & RC & 3.3 & 1.80 & 1.33 & 0.79 & $-0.64$ & $-0.48$ & 0.00 & 0.03 & $-0.44$ & 0.70 & $-0.27$ & $-1.01$ \\
 & TS & 1.8 & 1.92 & 2.02 & 0.20 & $-0.22$ & $-0.36$ & $-0.64$ & 0.02 & $-0.47$ & 0.39 & $-0.24$ & $-0.70$ \\
7 & RC & 3.3 & 1.81 & 1.38 & 0.76 & $-0.67$ & $-0.47$ & 0.00 & 0.06 & $-0.49$ & 0.74 & $-0.30$ & $-1.01$ \\
 & TS & 1.8 & 1.82 & 1.91 & 0.22 & $-0.20$ & $-0.26$ & $-0.68$ & $-0.04$ & $-0.45$ & 0.44 & $-0.32$ & $-0.63$ \\
8 & RC & 3.3 & 1.80 & 1.35 & 0.78 & $-0.53$ & $-0.52$ & $-0.09$ & 0.03 & $-0.46$ & 0.65 & $-0.30$ & $-0.92$ \\
 & TS & 1.9 & 1.80 & 1.86 & 0.27 & $-0.21$ & $-0.36$ & $-0.56$ & 0.00 & $-0.45$ & 0.40 & $-0.36$ & $-0.60$ \\
\bottomrule
\end{tabular}
\end{table}

\section{Electronic structure of the selected reactant complex and transition state}
\label{sec:electronic}

Analyzing the UHF reference wave functions of the selected structures by fragment, the Mulliken spin
populations of the Fe(IV)=O unit, porphyrin, axial thiolate (SCH$_3$) and warfarin evolve as
\begin{equation}
\begin{aligned}
&(\mathrm{Fe(IV){=}O})^{+1.98}(\mathrm{Por})^{-0.95}(\mathrm{SCH_3})^{-0.04}(\mathrm{War})^{+0.01}\\
&\qquad\longrightarrow\;
(\mathrm{Fe(IV){=}O})^{+2.39}(\mathrm{Por})^{-0.95}(\mathrm{SCH_3})^{+0.06}(\mathrm{War})^{-0.51}.
\end{aligned}
\end{equation}
The reactant complex retains the Compound~I electronic structure, with the dominant positive spin on
the ferryl unit antiferromagnetically coupled to the porphyrin and essentially no spin on thiolate or
substrate. Forming the transition state develops substantial negative spin density on warfarin and
raises the ferryl contribution, while the porphyrin spin is unchanged. The accompanying Mulliken
charges move from $+1.08$, $-0.55$, $-0.52$ and $-1.01$ to $+0.94$, $-0.70$, $-0.60$ and $-0.64$:
warfarin loses $0.37\,e$ while the three Compound~I fragments gain $0.14$, $0.15$ and $0.08\,e$, which
is electron-density transfer from substrate to oxidant, consistent with earlier analyses of arene
addition to Compound~I~\cite{bathelt2003aromatic,bathelt2008qmmm,shaik2014tutorial,lonsdale2013qmmm}.
Spin densities are shown in Supplementary Fig.~\ref{fig:spin_density}.

Spin-symmetry breaking is pronounced, with $\Soo = 4.975$ (RC) and $6.070$ (TS) against 1.75 for
three unpaired electrons, and more severe at the transition state. Substantial spin contamination
does not by itself imply strong correlation, since symmetry breaking in a UHF wave function also
reflects the missing dynamic correlation of the
reference~\cite{lee2019distinguishing,goings2022reliably}; this is what motivates the amplitude
diagnostics and the DMRG assessment reported in the main text.

\begin{figure}[htbp]
\centering
\includegraphics[width=0.46\textwidth]{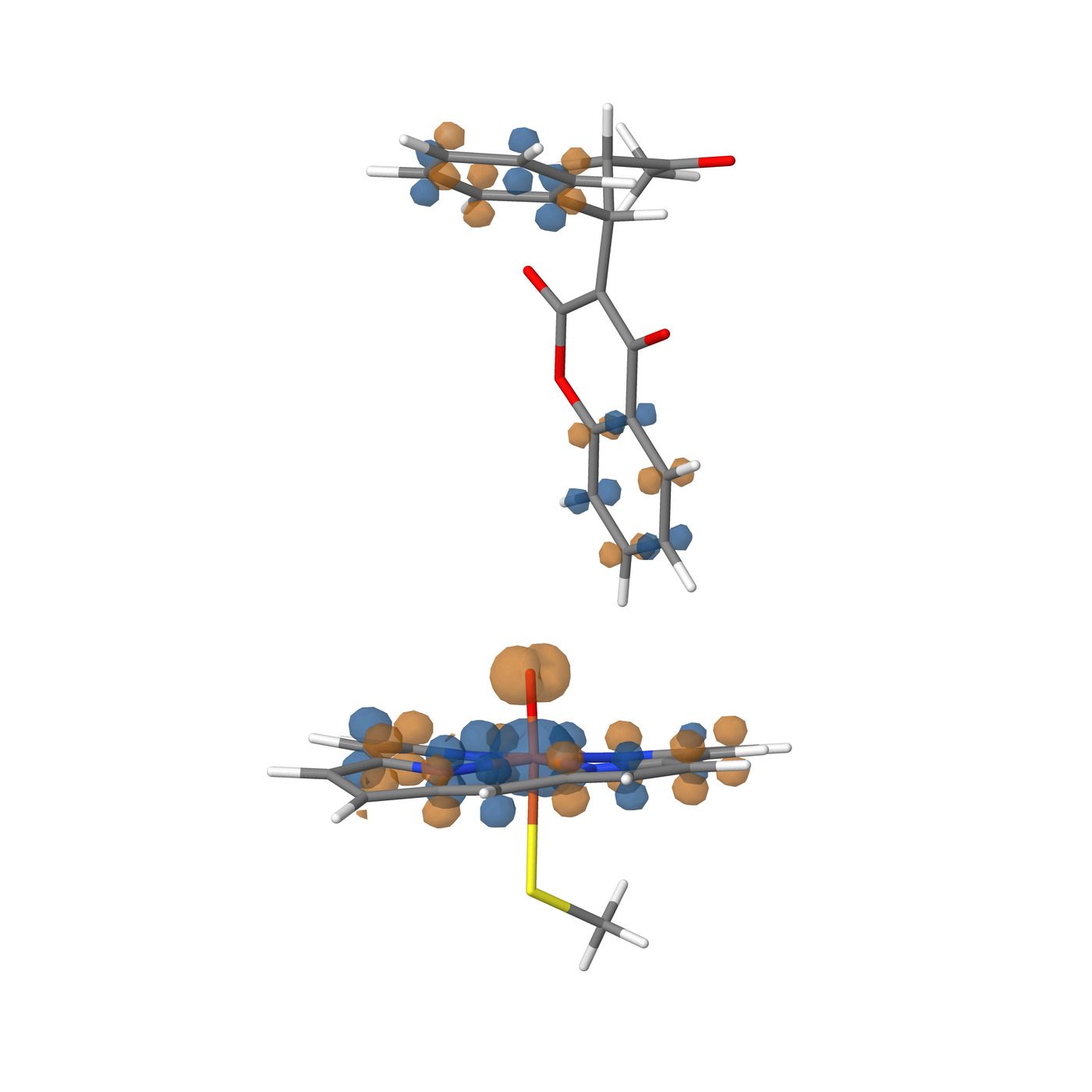}\hfill
\includegraphics[width=0.46\textwidth]{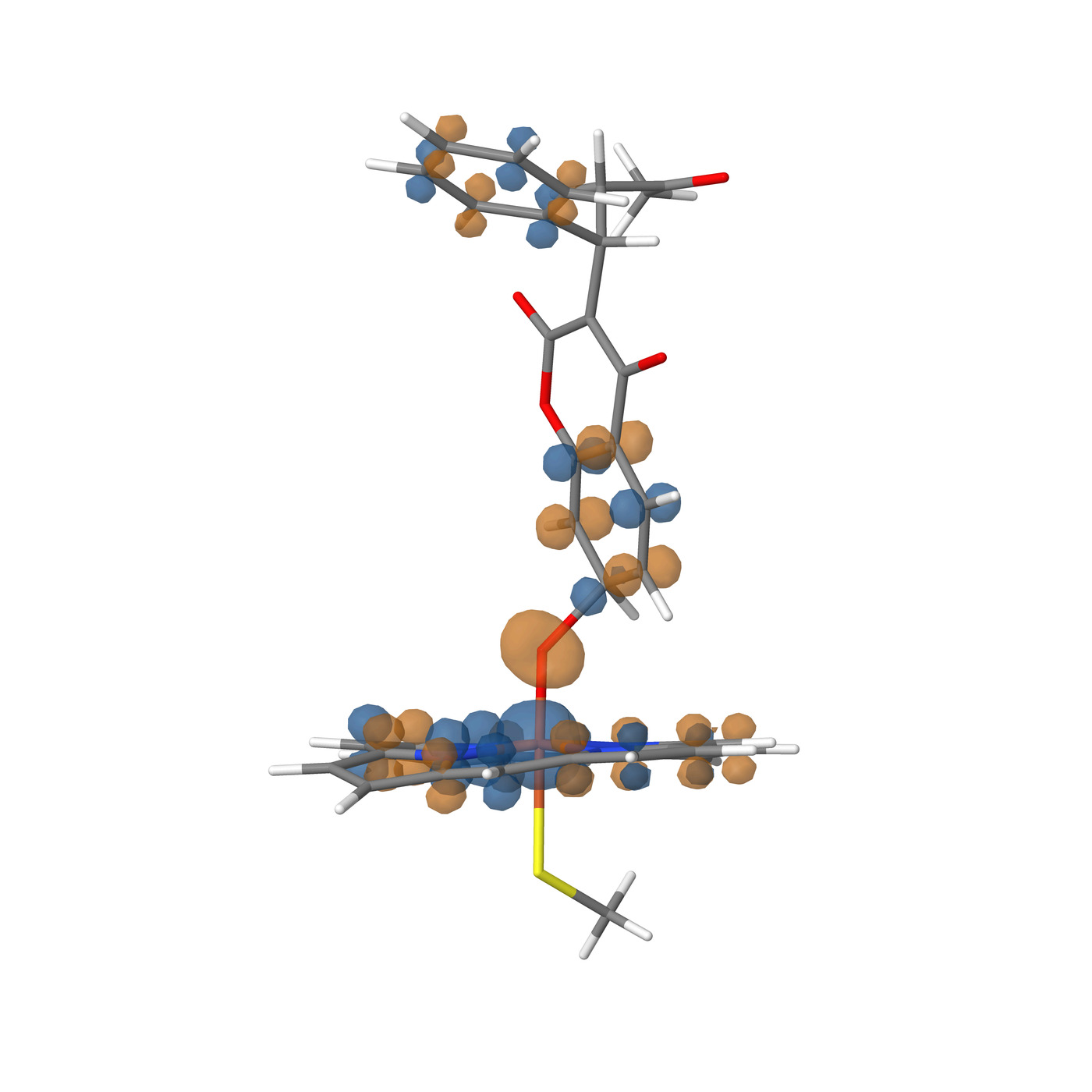}
\caption{Spin densities of the reactant complex (left) and transition state (right) of the selected
pose~23 profile (snapshot~644), from the UHF reference wave functions.}
\label{fig:spin_density}
\end{figure}

\section{Full-space coupled-cluster calculations}
\label{sec:cc}

\subsection{Implementation}

The full-space CCSD and CCSD(T) calculations were performed using our in-house distributed multi-GPU coupled-cluster code, employing density fitting and one MPI process per GPU, with tensor contractions mapped onto dense matrix multiplications. Inter-GPU communication was handled through NCCL collectives over NVLink within nodes and InfiniBand with GPUDirect RDMA between nodes. A detailed description of the implementation, optimization and computational performance will be presented in a forthcoming publication.

\subsection{Protocol and timings}

Two reference determinants were used, and the distinction matters for everything that follows. The
\emph{canonical} calculations take the UHF determinant as reference and are the ones reported in
Table~1 of the main text. A second set, referred to here as \emph{KS-based}, takes the B3LYP
Kohn--Sham determinant as reference instead; it is described at the end of this subsection.

For the canonical calculations the UHF solutions were reconverged in PySCF with the MM point charges included. Freezing the 63
lowest occupied orbitals of each spin left 128 $\alpha$ and 127 $\beta$ occupied and 706 $\alpha$ and
707 $\beta$ virtual orbitals, that is 834 correlated spatial orbitals and 255 correlated electrons in
the cc-pVDZ basis (897 basis functions); the doubles amplitudes alone comprise $2.43\times10^{10}$
elements. Density fitting used cc-pVDZ-RI~\cite{weigend2002efficient} with
def2-TZVP-RI~\cite{weigend1998rimp2} for Fe, giving 3422 auxiliary functions; the molecular-orbital
factors occupy 38~GB per state and were held on disk. The UCCSD equations were converged to an energy
change below $10^{-7}$~Ha and a residual norm below $10^{-5}$ with a ten-vector DIIS
subspace~\cite{pulay1980convergence,scuseria1986accelerating}, starting from the first-order amplitudes
whose energy is the UMP2 energy quoted in Table~1 of the main text. Calculations
ran on 16 NVIDIA H100 GPUs (80~GB) across two nodes (Supplementary Table~\ref{tab:cc_protocol}).

\paragraph{Coupled cluster on Kohn--Sham orbitals.}
The same reaction was also treated with CCSD built on B3LYP Kohn--Sham orbitals rather than UHF
orbitals. These calculations use the same setup as the canonical ones --- the same geometries, the
same cc-pVDZ basis, the same frozen-core partitioning and the same MM point charges --- so that the
reference determinant is the only thing that changes. The underlying electronic structure is that of
the QM/MM reaction profile of \ref{sec:qmmm}; it differs from the UHF solution chiefly in
the distribution of spin density over the porphyrin ring.

The results are collected in Supplementary Table~\ref{tab:ks_ccsd}. Evaluating the Hartree--Fock
energy expression on the KS determinant (B3LYP-HF) gives a barrier of 42.57\kcal, twice the
21.26\kcal\ of the UHF reference, and correlating that determinant (B3LYP-CCSD) leaves
32.87\kcal\ against 23.75\kcal\ for canonical UCCSD. The two references therefore disagree by
9.1\kcal\ at the CCSD level, far outside the spread of any of the convergence tests reported
elsewhere in this work.

The amplitude diagnostics show that this is not a failure of the correlation treatment. On KS
orbitals the $T_1$ diagnostic falls to 0.0184 (RC) and 0.0196 (TS) from 0.0649 and 0.0739 on UHF
orbitals, and $\max(|t_1|)$ falls to 0.110 and 0.102 from 0.360 and 0.321. Both are the expected
consequence of starting from orbitals that are already relaxed: the singles sector no longer has to
carry the orbital relaxation that the UHF reference leaves undone. The doubles are almost unchanged,
$\max(|t_2|) = 0.054$ and 0.057 against 0.045 and 0.060, so the amount of genuine correlation the
wave function must describe is similar in the two cases. A reference that looks better by every
singles diagnostic nevertheless gives a markedly worse barrier, which points to the difference in
the underlying electronic structure rather than to the coupled-cluster expansion.

\begin{table}[htbp]
\centering
\caption{Protocol of the full-space coupled-cluster calculations: number of GPUs (nodes), number of
CCSD iterations, and wall times of the CCSD iterations and of the (T) correction. The canonical
calculations use the UHF determinant as reference and are the ones reported in Table~1 of the main
text; the KS-based calculations use the B3LYP Kohn--Sham determinant with an otherwise identical
setup, and no (T) correction was evaluated for them.}
\label{tab:cc_protocol}
\small
\begin{tabular}{lrrrr}
\toprule
 & \multicolumn{2}{c}{Canonical (UHF ref.)} & \multicolumn{2}{c}{KS-based (B3LYP ref.)} \\
\cmidrule(lr){2-3}\cmidrule(lr){4-5}
 & RC & TS & RC & TS \\
\midrule
GPUs (nodes) & 16 (2) & 16 (2) & 16 (2) & 16 (2) \\
CCSD iterations & 74 & 82 & 39 & 36 \\
CCSD wall time & 10.4~h & 11.6~h & 3.64~h & 3.35~h \\
(T) wall time & 7.0~h & 7.9~h & --- & --- \\
\bottomrule
\end{tabular}
\end{table}

\begin{table}[htbp]
\centering
\caption{\textbf{Coupled cluster on B3LYP Kohn--Sham orbitals.} Total energies of the reactant
complex and transition state, the resulting barriers
$\Delta E^{\ddagger} = E(\mathrm{TS}) - E(\mathrm{RC})$, and the amplitude diagnostics of the
correlated wave functions. B3LYP-HF is the Hartree--Fock energy expression evaluated on the
Kohn--Sham determinant, which is the reference from which the correlation energy is measured.
The canonical UHF-based values of Table~1 of the main text are repeated in the last column for
comparison.}
\label{tab:ks_ccsd}
\footnotesize
\setlength{\tabcolsep}{5pt}
\begin{tabular}{lrrrr}
\toprule
 & $E(\mathrm{RC})$ (Ha) & $E(\mathrm{TS})$ (Ha) & $\Delta E^{\ddagger}$ (kcal\,mol$^{-1}$) & canonical \\
\midrule
B3LYP (UKS)   & $-3798.771461$ & $-3798.732323$ & 24.56 & --- \\
B3LYP-HF      & $-3784.262650$ & $-3784.194810$ & 42.57 & 21.26 \\
B3LYP-CCSD    & $-3791.995922$ & $-3791.943548$ & 32.87 & 23.75 \\
\midrule
$T_1$                    & 0.0184 & 0.0196 & & 0.0649, 0.0739 \\
$T_2$                    & 0.1344 & 0.1340 & & --- \\
$\max(|t_1|)$            & 0.110  & 0.102  & & 0.360, 0.321 \\
$\max(|t_2|)$            & 0.054  & 0.057  & & 0.045, 0.060 \\
\bottomrule
\end{tabular}
\end{table}

\section{Hamiltonian construction}
\label{sec:chem_as}

Throughout this work, we employ two complementary active-space selection
strategies. The Fermi-level-based active-space series is designed to
enable systematic enlargement of the active space, providing a consistent
framework for composite electronic-structure calculations and quantum
resource estimates. The chemically motivated active-space series is
instead designed to capture chemically relevant electron correlation,
assess the multiconfigurational character of the system, and explore
the limits of large-scale classical electronic-structure calculations.

\subsection{Frozen Natural Orbitals and Active-Space Hamiltonians}

The converged UHF molecular orbitals were used to construct systematically increasing correlated orbital spaces. For each spin component, the occupied part of the active space was constructed by selecting the highest-energy occupied molecular orbitals immediately below the Fermi level, while the virtual space was compressed using the Frozen Natural Orbital (FNO) approximation~\cite{sosa1989selection,taube2005frozen,taube2008frozen,landau2010frozen}. The FNO procedure provides a correlation-based criterion for identifying the virtual orbitals that contribute most strongly to the correlated wave function.

The FNOs were constructed from the virtual--virtual block of the second-order Møller--Plesset (MP2)~\cite{moller1934note} one-particle reduced density matrix (1-RDM)~\cite{lowdin1955quantum}. For each spin component $\sigma\in\{\alpha,\beta\}$, the virtual--virtual density matrix was diagonalized according to
\begin{equation}
    \mathbf{D}_{vv}^{\sigma}\mathbf{U}^{\sigma}
    =
    \mathbf{U}^{\sigma}\mathbf{n}^{\sigma},
    \label{eq:FNO}
\end{equation}
where the columns of $\mathbf{U}^{\sigma}$ define the virtual natural orbitals and $\mathbf{n}^{\sigma}$ contains the corresponding natural occupation numbers. The resulting FNOs were ranked in decreasing order of their natural occupation numbers, and the most highly occupied FNOs were retained in the correlated orbital space. In this way, the virtual space is compressed according to its contribution to the correlated wave function rather than according to the ordering of the canonical HF orbital energies. Furthermore, the MP2 1-RDM used for the FNO construction is computed with only the selected occupied orbitals correlated and all virtual orbitals included, so that the FNOs are tailored to the correlation of exactly that set of occupied orbitals.

\begin{figure}[htbp]
\centering
\includegraphics[width=0.40\textwidth]{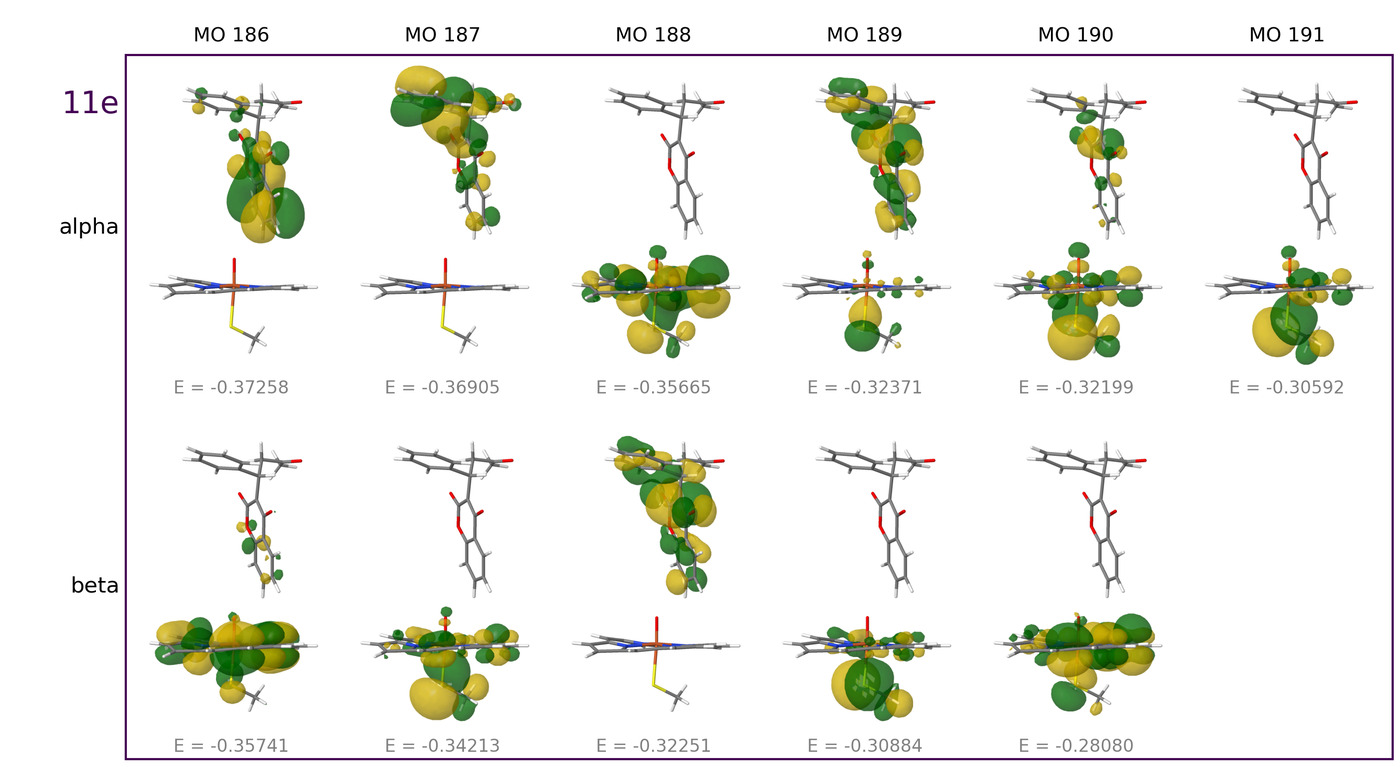}\hfill
\includegraphics[width=0.40\textwidth]{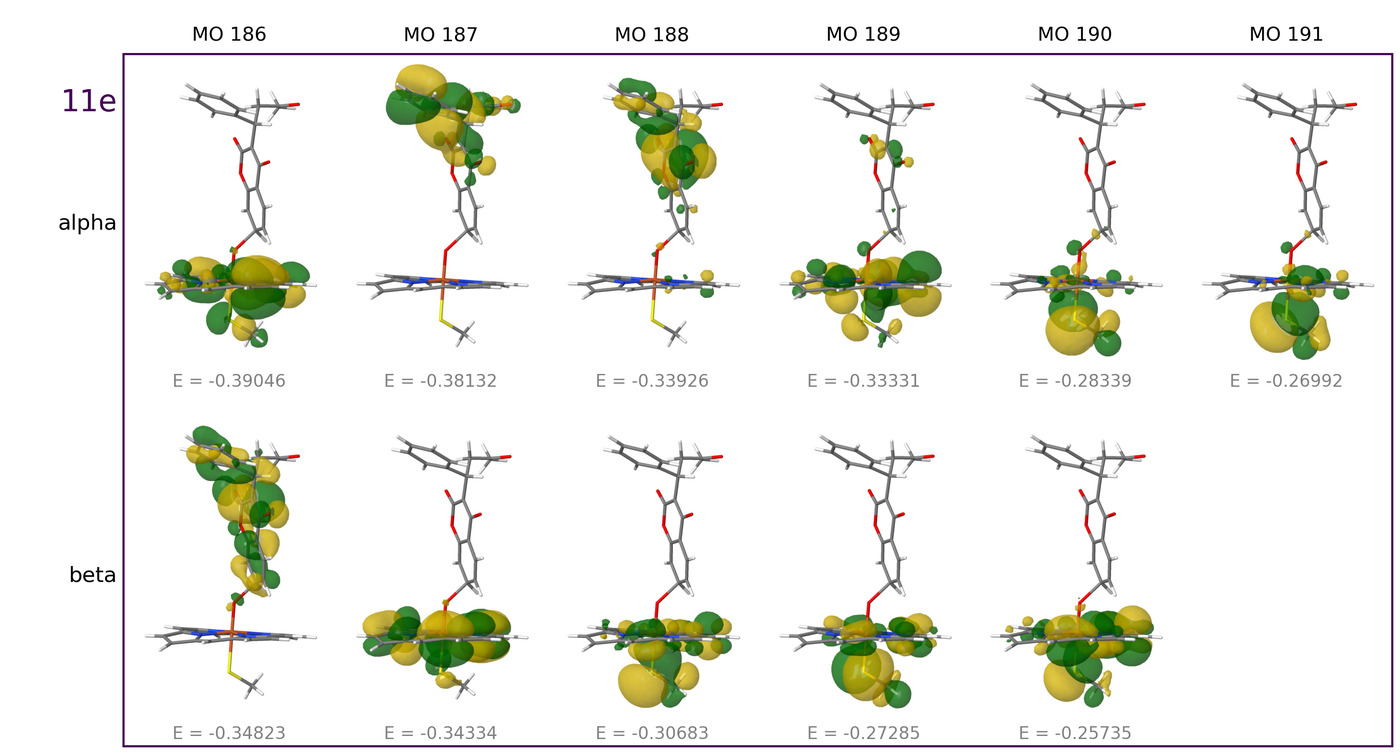}\\[2pt]
\includegraphics[width=0.40\textwidth]{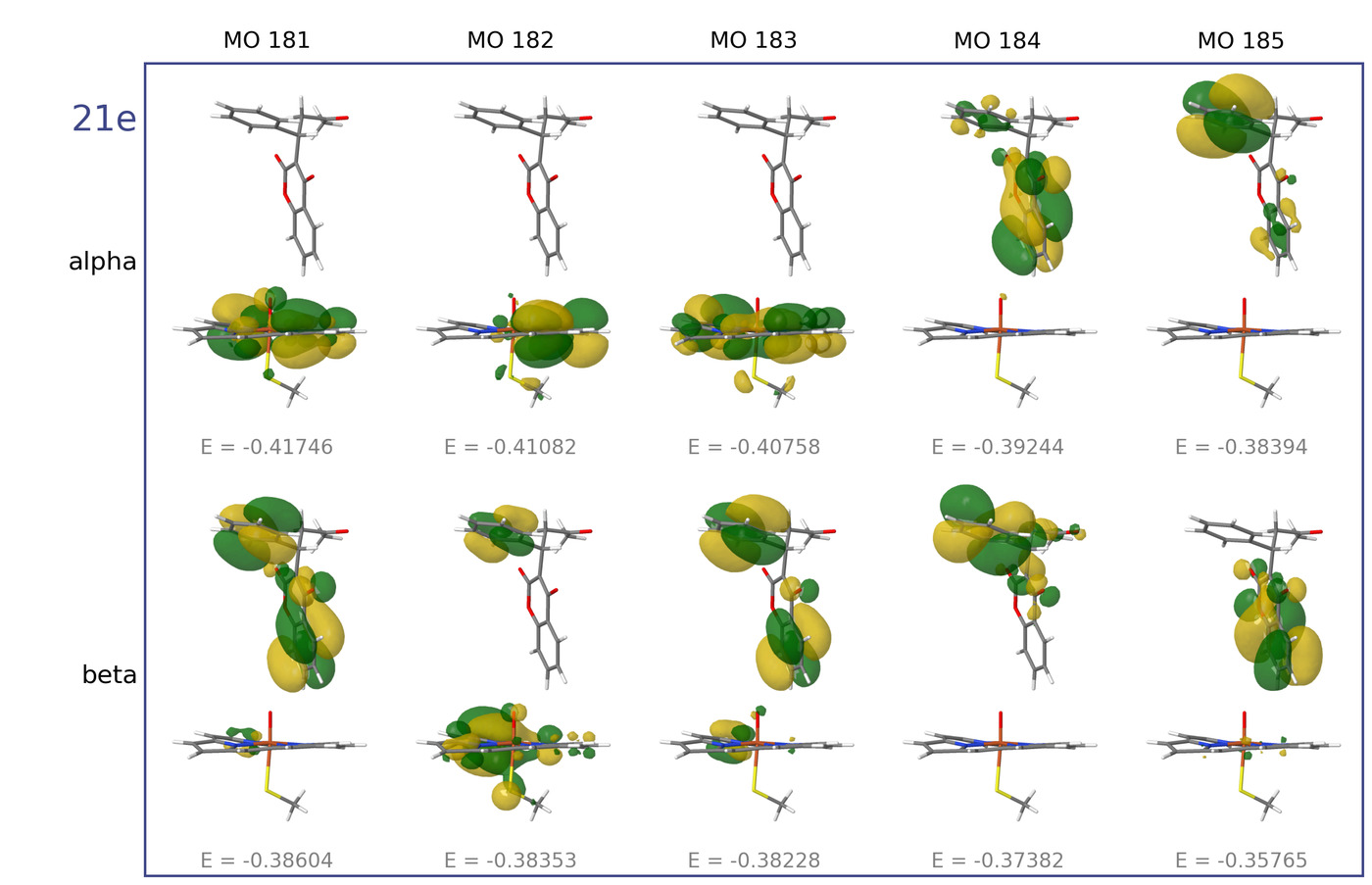}\hfill
\includegraphics[width=0.40\textwidth]{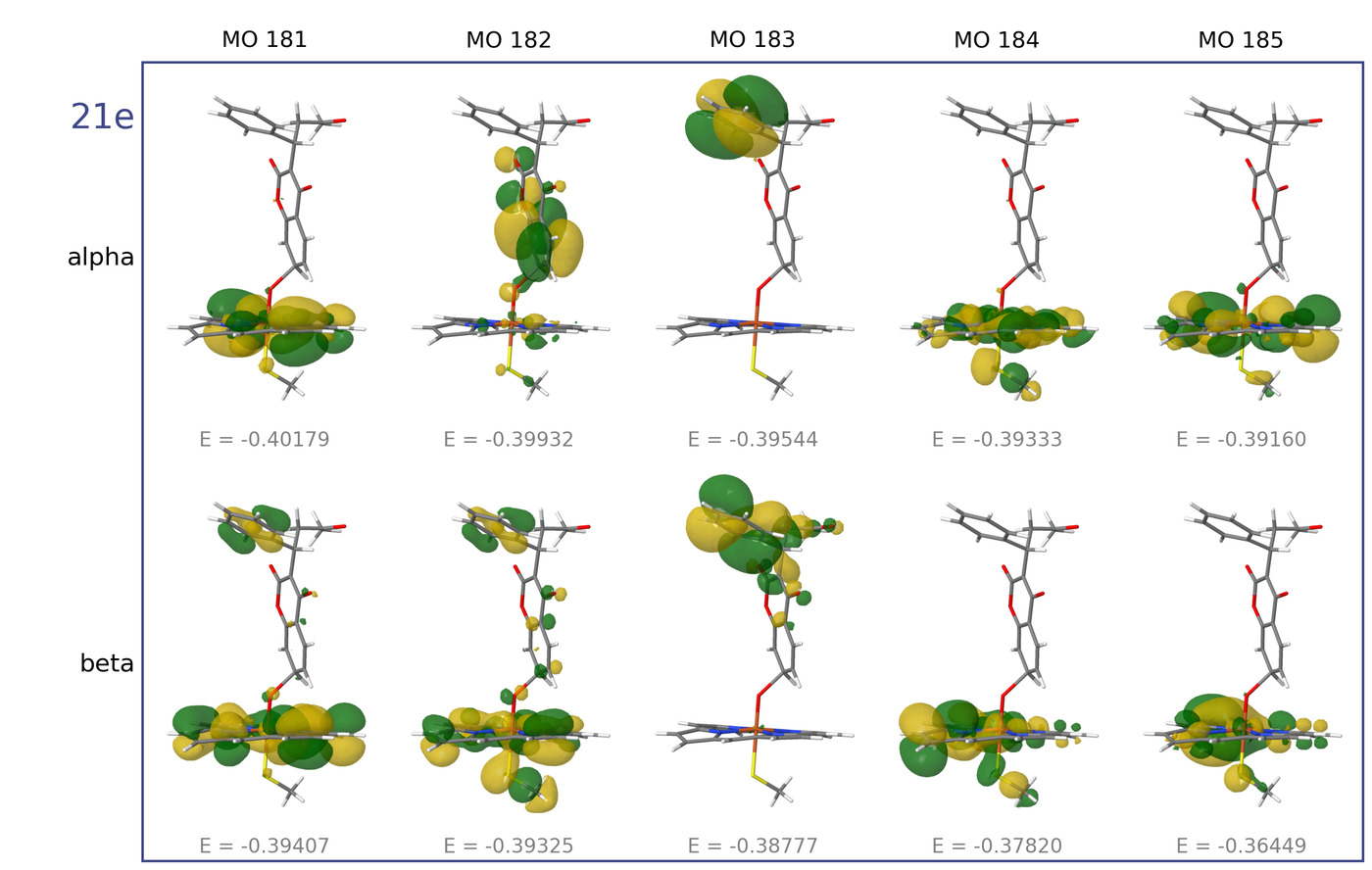}\\[2pt]
\includegraphics[width=0.40\textwidth]{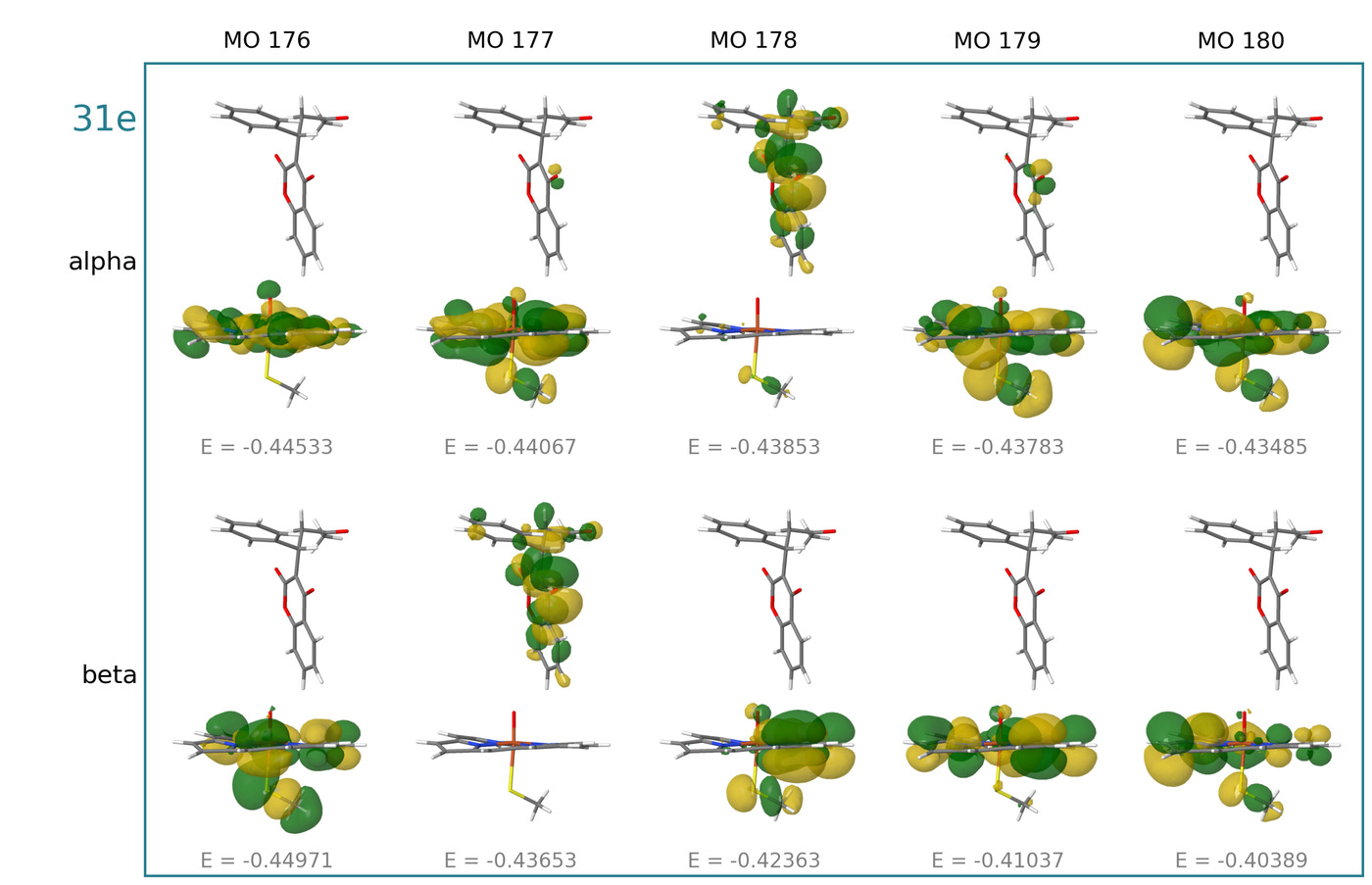}\hfill
\includegraphics[width=0.40\textwidth]{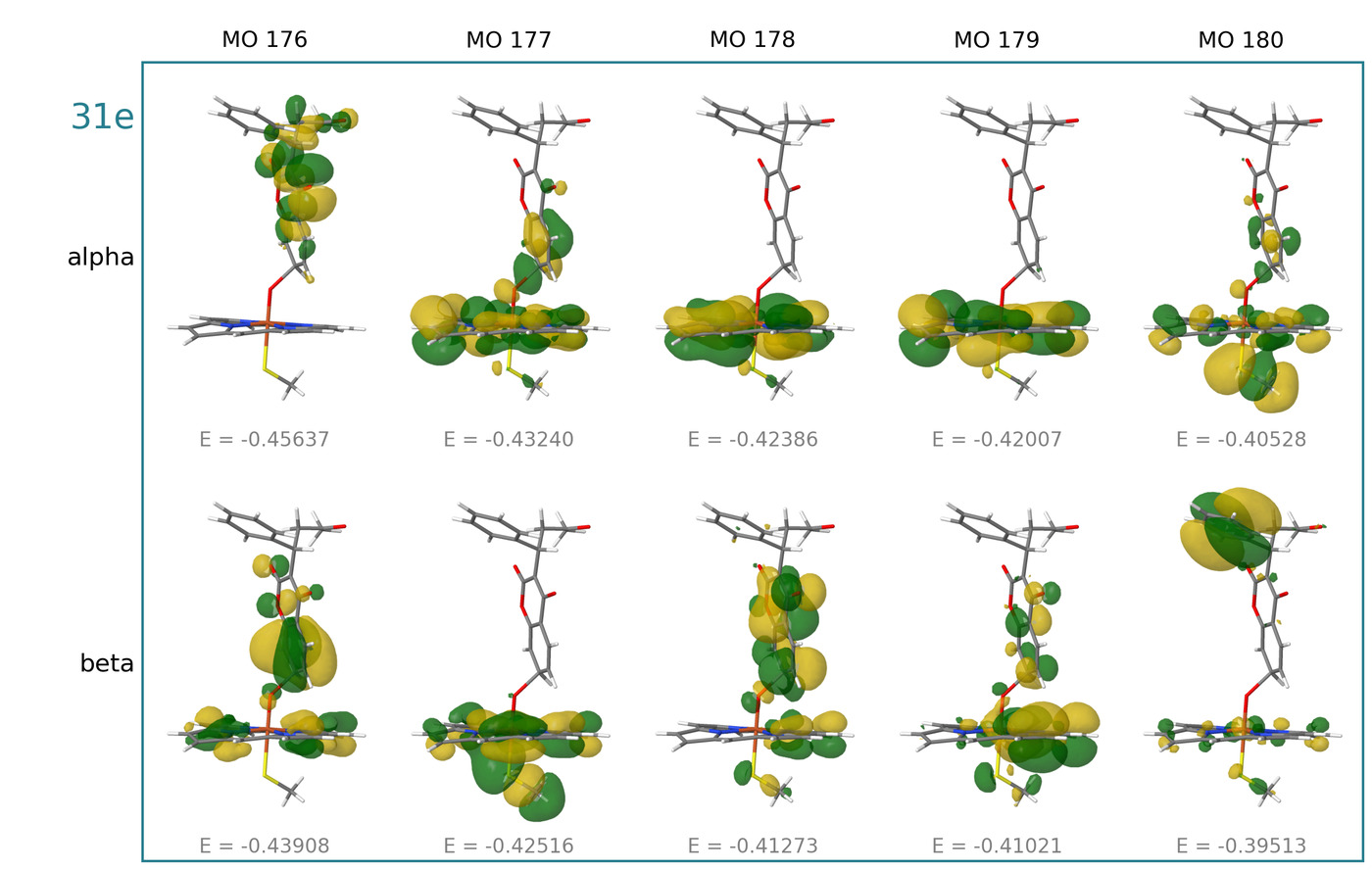}\\[2pt]
\includegraphics[width=0.40\textwidth]{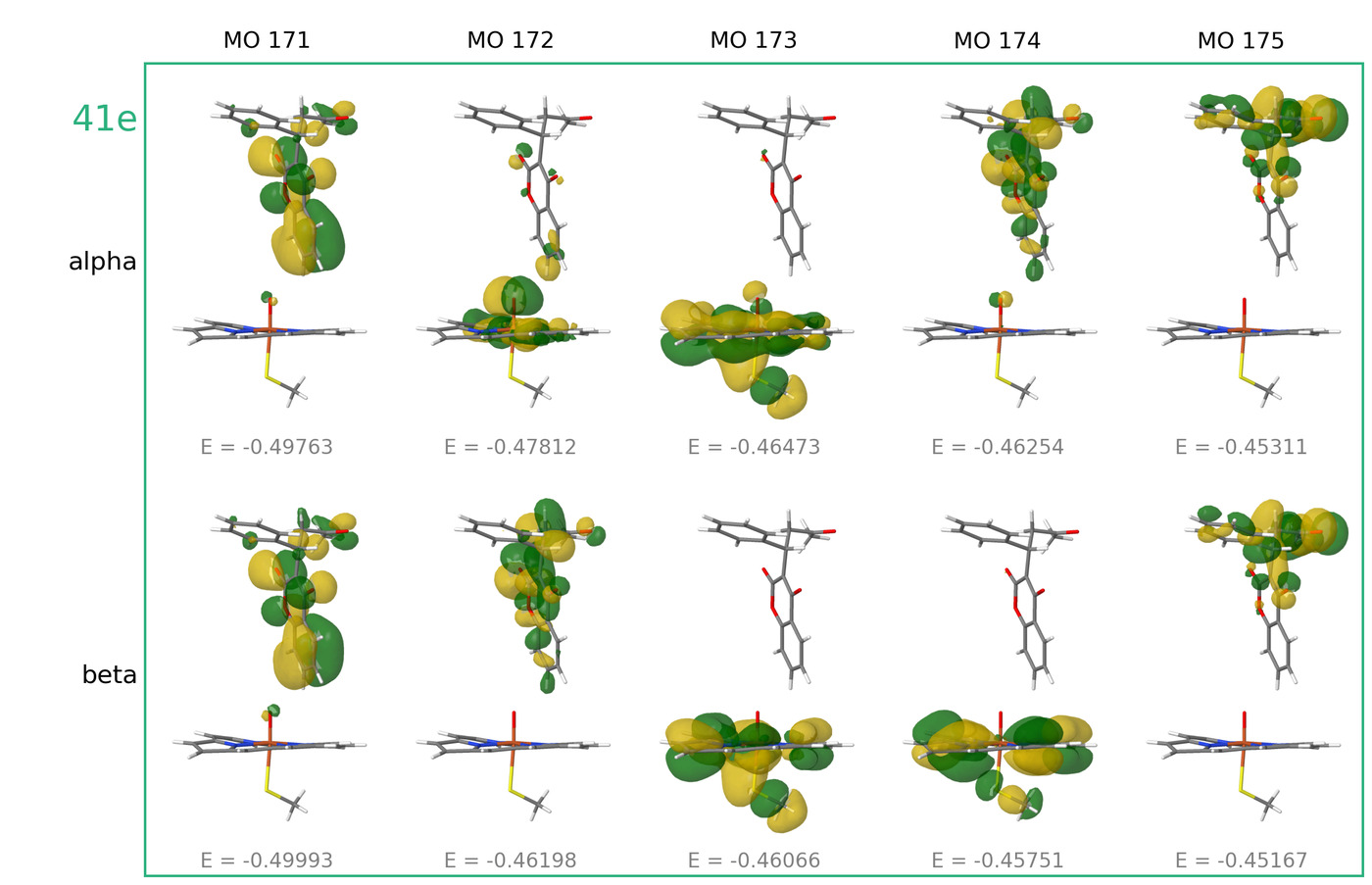}\hfill
\includegraphics[width=0.40\textwidth]{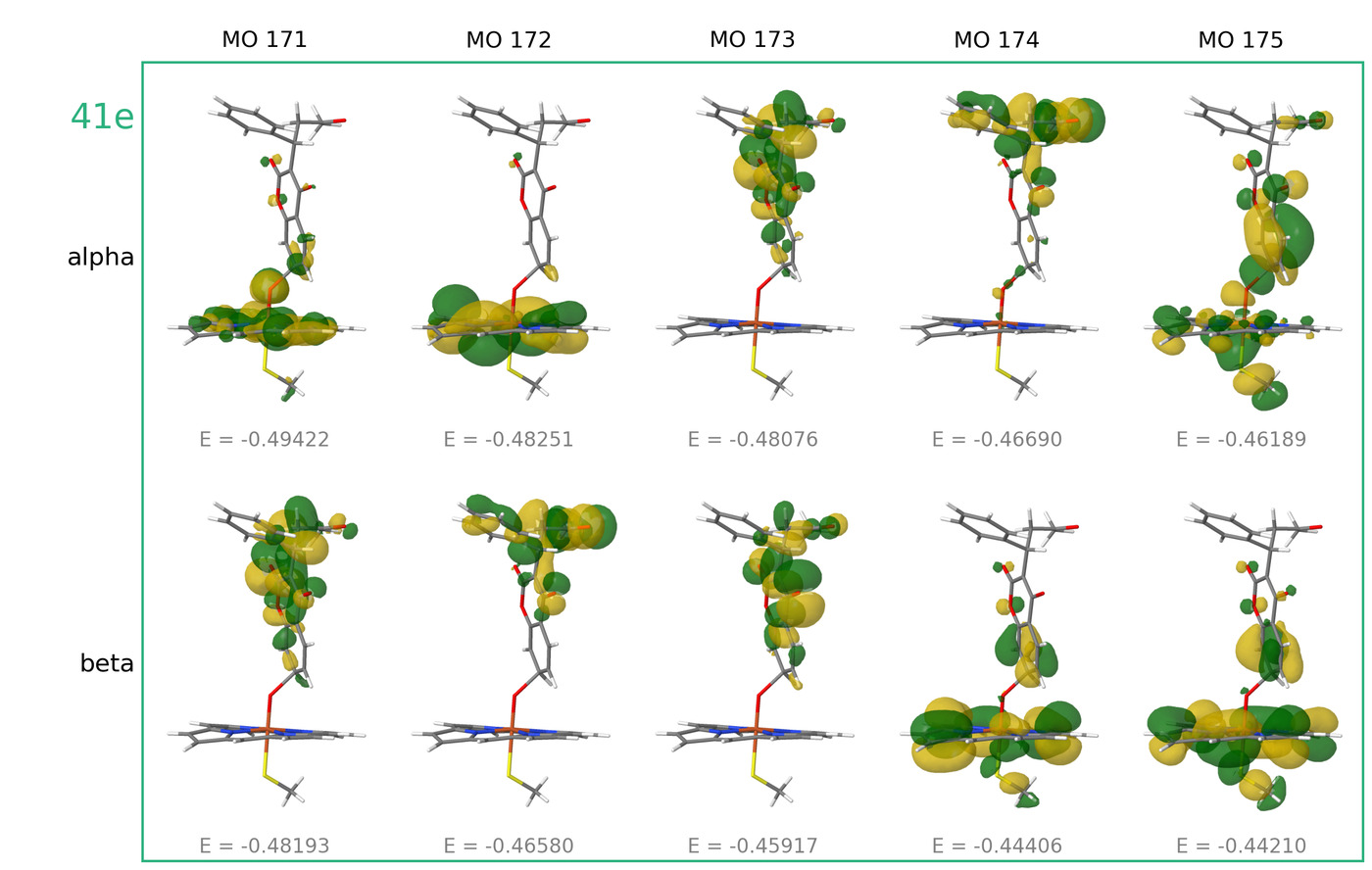}\\[2pt]
\includegraphics[width=0.40\textwidth]{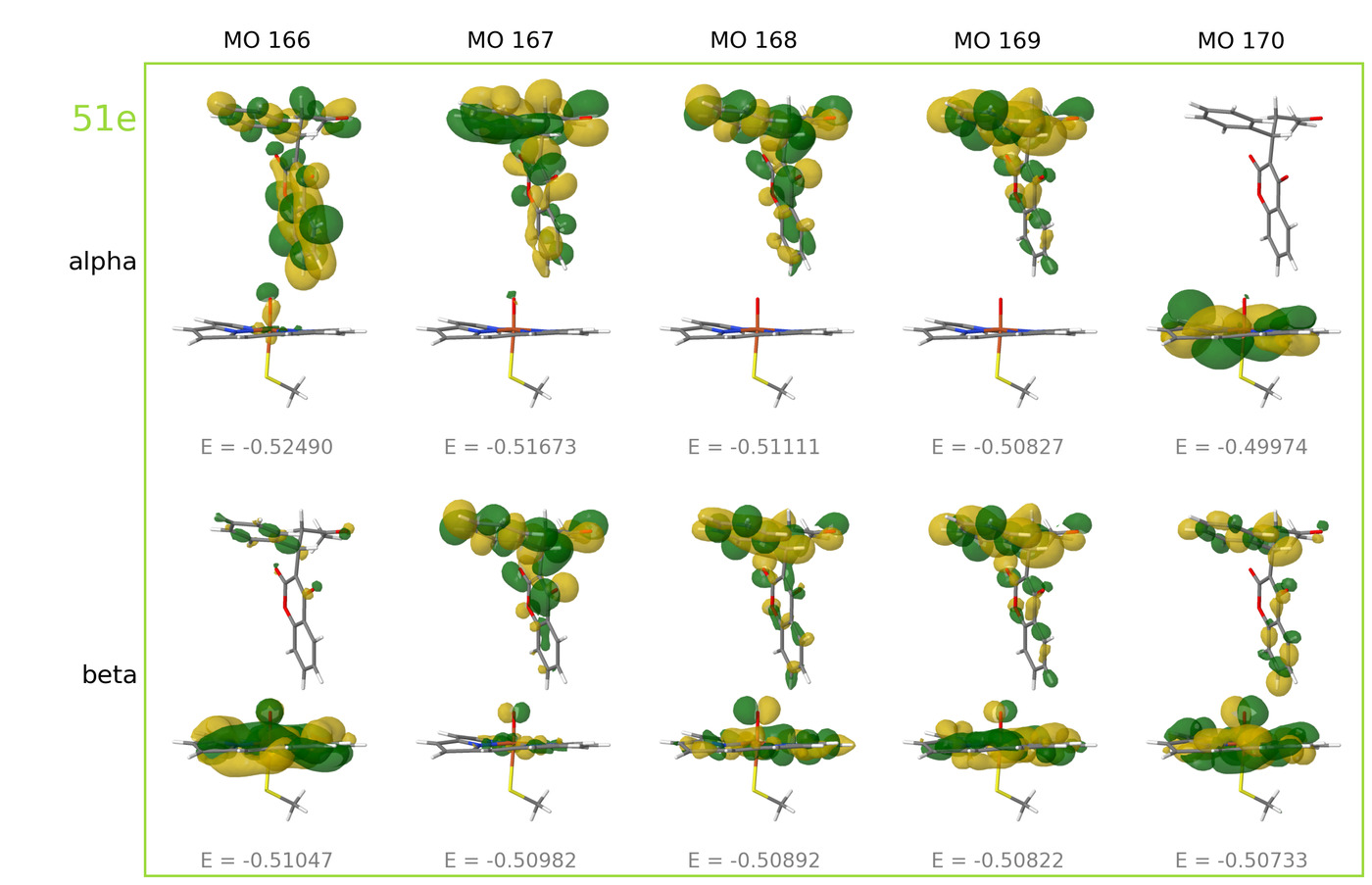}\hfill
\includegraphics[width=0.40\textwidth]{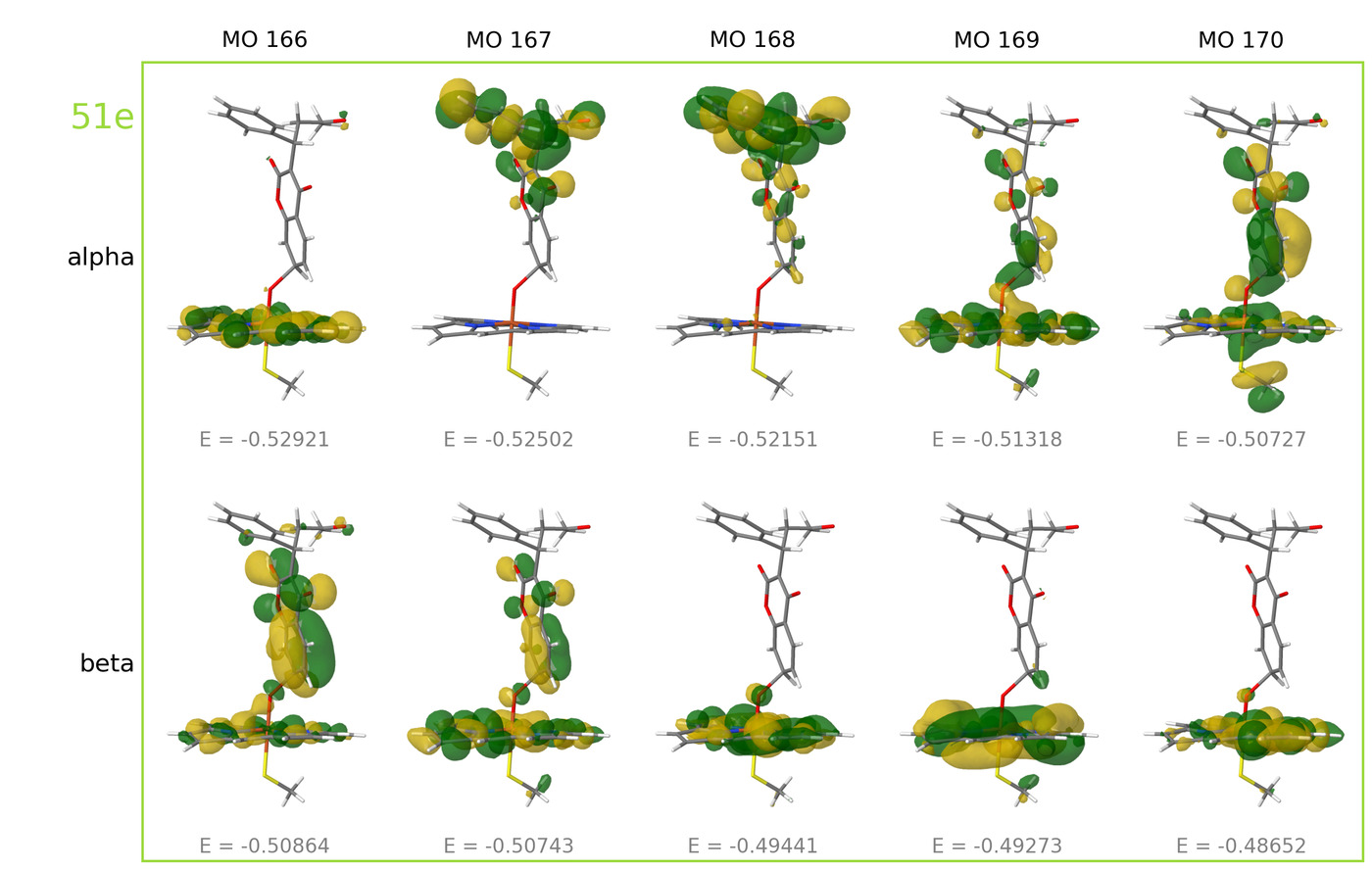}
\caption{Occupied UHF orbitals entering the systematically enlarged FNO active spaces, for the
reactant complex (left column) and transition state (right column). Rows correspond, from top to
bottom, to the orbitals added when going from $(11e,10o)$ to $(51e,50o)$.}
\label{fig:fno_orbitals}
\end{figure}

Five progressively larger active spaces were constructed for both the RC and TS: $(11e,10o)$, $(21e,20o)$, $(31e,30o)$, $(41e,40o)$, and $(51e,50o)$. Since the calculations correspond to a doublet state, each active space contains one more $\alpha$ than $\beta$ electron. The $(11e,10o)$ space therefore contains 6 occupied $\alpha$ and 5 occupied $\beta$ orbitals together with 4 $\alpha$ and 5 $\beta$ virtual FNOs. The corresponding compositions for the $(21e,20o)$, $(31e,30o)$, $(41e,40o)$, and $(51e,50o)$ spaces are $(11,10,9,10)$, $(16,15,14,15)$, $(21,20,19,20)$, and $(26,25,24,25)$ for the numbers of occupied $\alpha$, occupied $\beta$, virtual $\alpha$, and virtual $\beta$ orbitals, respectively (Fig.~\ref{fig:fno_orbitals}).

For each selected orbital space, the molecular Hamiltonian was transformed into the corresponding active molecular-orbital basis using our in-house Python package, which is built on PySCF~\cite{sun2018pyscf,sun2020recent}. The electrostatic effect of the protein environment was retained through the same MM point charges employed in the preceding calculations. Within the Born--Oppenheimer approximation, the resulting second-quantized Hamiltonian is given by
\begin{equation}
\begin{aligned}
    \hat{H}
    ={}&
    E_{\mathrm{core}}
    +
    E_{\mathrm{nuc-PC}}
    +
    \sum_{pq}
    \left(h_{pq}+v^{\mathrm{PC}}_{pq}\right)
    a_p^{\dagger}a_q
    \\
    &+
    \frac{1}{2}\sum_{pqrs}
    g_{pqrs}
    a_p^{\dagger}a_q^{\dagger}a_s a_r ,
\end{aligned}
\label{eq:active_space_hamiltonian}
\end{equation}
where $E_{\mathrm{core}}$ contains the nuclear-repulsion, inactive-orbital contributions, and MM scalar contributions, $h_{pq}$ and $g_{pqrs}$ are the one- and two-electron integrals in the selected active molecular-orbital basis, respectively, and $v^{\mathrm{PC}}_{pq}$ represents the one-electron electrostatic potential generated by the surrounding MM point charges. The indices $p,q,r,s$ denote general active spin orbitals, while $a_p^{\dagger}$ and $a_p$ are the corresponding fermionic creation and annihilation operators.

The contribution of the MM point charges to the one-electron part of the Hamiltonian is given by
\begin{equation}
    v^{\mathrm{PC}}_{pq}
    =
    -\sum_A Q_A
    \left\langle p\left|
    \frac{1}{|\mathbf{r}-\mathbf{R}_A|}
    \right|q\right\rangle ,
    \label{eq:point_charge_potential}
\end{equation}
where $Q_A$ and $\mathbf{R}_A$ denote the magnitude and position of MM point charge $A$, respectively. In addition to its interaction with the electrons, the electrostatic embedding contributes through the interaction between the QM nuclei and the MM point charges,
\begin{equation}
    E_{\mathrm{nuc-PC}}
    =
    \sum_{IA}
    \frac{Z_I Q_A}
    {|\mathbf{R}_I-\mathbf{R}_A|},
    \label{eq:nuclear_point_charge}
\end{equation}
where $Z_I$ and $\mathbf{R}_I$ are the nuclear charge and position of QM atom $I$, respectively. Thus, the surrounding protein point charges enter the Hamiltonian through the one-electron external potential $v^{\mathrm{PC}}_{pq}$ and the scalar QM-nuclear--MM-point-charge interaction $E_{\mathrm{nuc-PC}}$.

The resulting active-space Hamiltonians were constructed for both the RC and TS structures for each of the orbital spaces. The occupied orbitals entering the corresponding energy-ordered series, for comparison, are shown
in Supplementary Fig.~\ref{fig:fno_orbitals}. The same FNO-selected orbital spaces and corresponding one- and two-electron Hamiltonian matrix elements were subsequently used for the FNO-CCSD and DMRG calculations, as well as for the quantum-computing calculations described below.

\subsection{Chemically Motivated Active Spaces}
\subsubsection{Choice of orbitals}

Canonical orbitals of a system of this size are delocalized over the iron porphyrin, the thiolate
ligand and the substrate, so selection by orbital energy alone does not guarantee that the orbitals
changing most along the reaction coordinate are included. We therefore also constructed active spaces
from localized orbitals assigned to chemical fragments, which makes explicit which parts of the
electronic structure are correlated. Five fragments are relevant to the activation barrier: (i) the
Fe--O core, in particular the Fe $3d$ and O $2p$ orbitals carrying the two unpaired electrons of the
ferryl unit and forming the bonds broken and formed during oxygen transfer; (ii) the $\pi$ system of
the fused benzene ring of warfarin nearest Compound~I, which donates density as the C--O bond forms;
(iii) the porphyrin $\pi$ system, which hosts the radical cation; (iv) the $\sigma$ lone pairs of the
four nitrogen atoms coordinating Fe, which set the equatorial ligand field; and (v) the $3p$ orbitals
of the axial sulfur, whose donation into the Fe--O unit (the thiolate ``push'' effect) modulates
Compound~I reactivity.

\subsubsection{Construction}

\textit{Localization.} The $\alpha$ and $\beta$ occupied UHF orbitals were localized separately with
the Pipek--Mezey scheme using Mulliken charges, as implemented in
PySCF~\cite{Pipek1989,sun2018pyscf,sun2020recent}. Virtual orbitals were not localized.

\textit{Fragment assignment.} Each localized orbital was projected onto the atomic orbitals of the
five fragments with the AEGISS package~\cite{tarocco2025aegiss}, and orbitals with a large overlap
with one fragment were selected.

\begin{figure}[t]
\centering
\includegraphics[width=\textwidth]{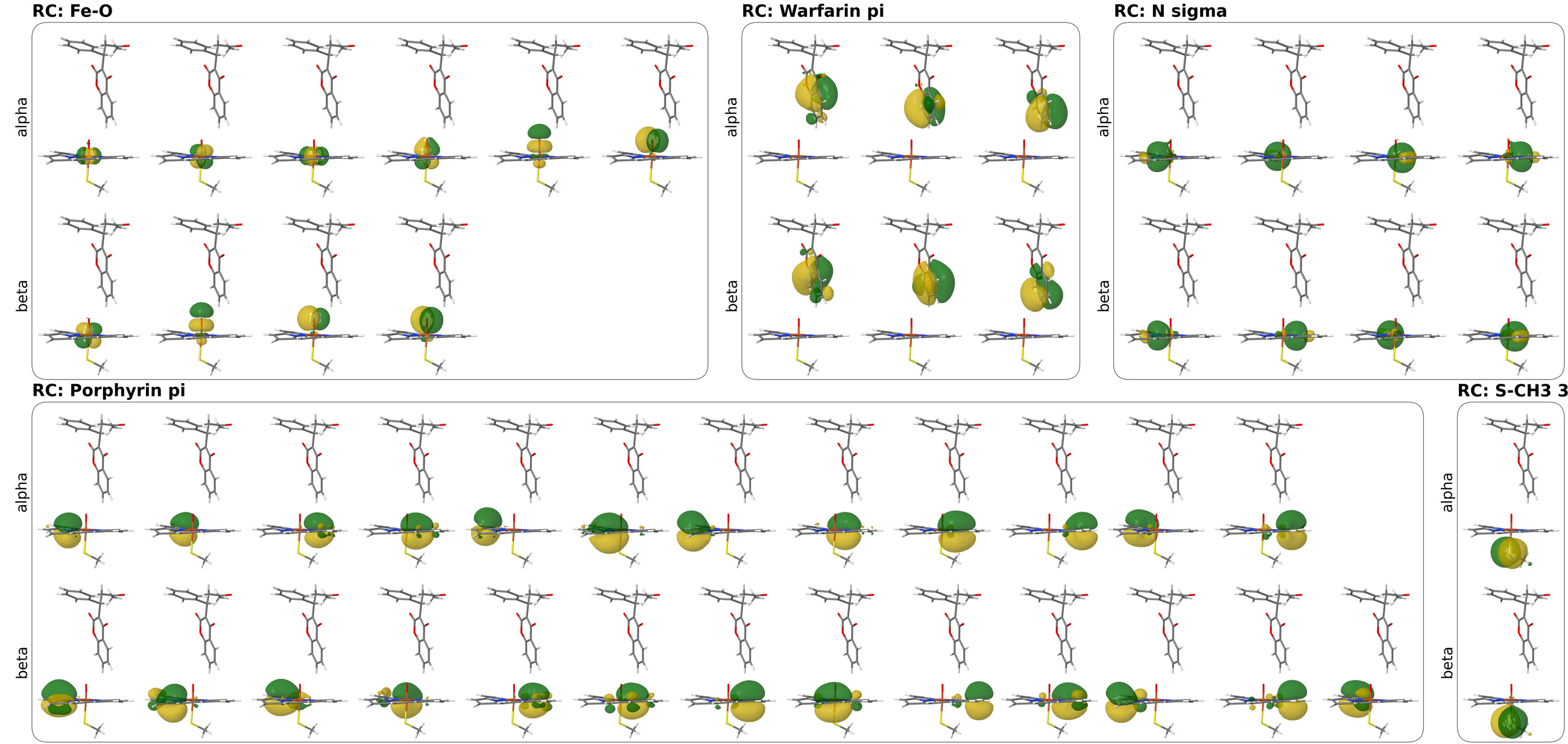}
\caption{Selected localized occupied orbitals, grouped by fragment, for the reactant complex. Numbers
are indices of the localized orbitals in the full UHF orbital set.}
\label{fig:sel_loc_rc}
\end{figure}

\begin{figure}[htbp]
\centering
\includegraphics[width=\textwidth]{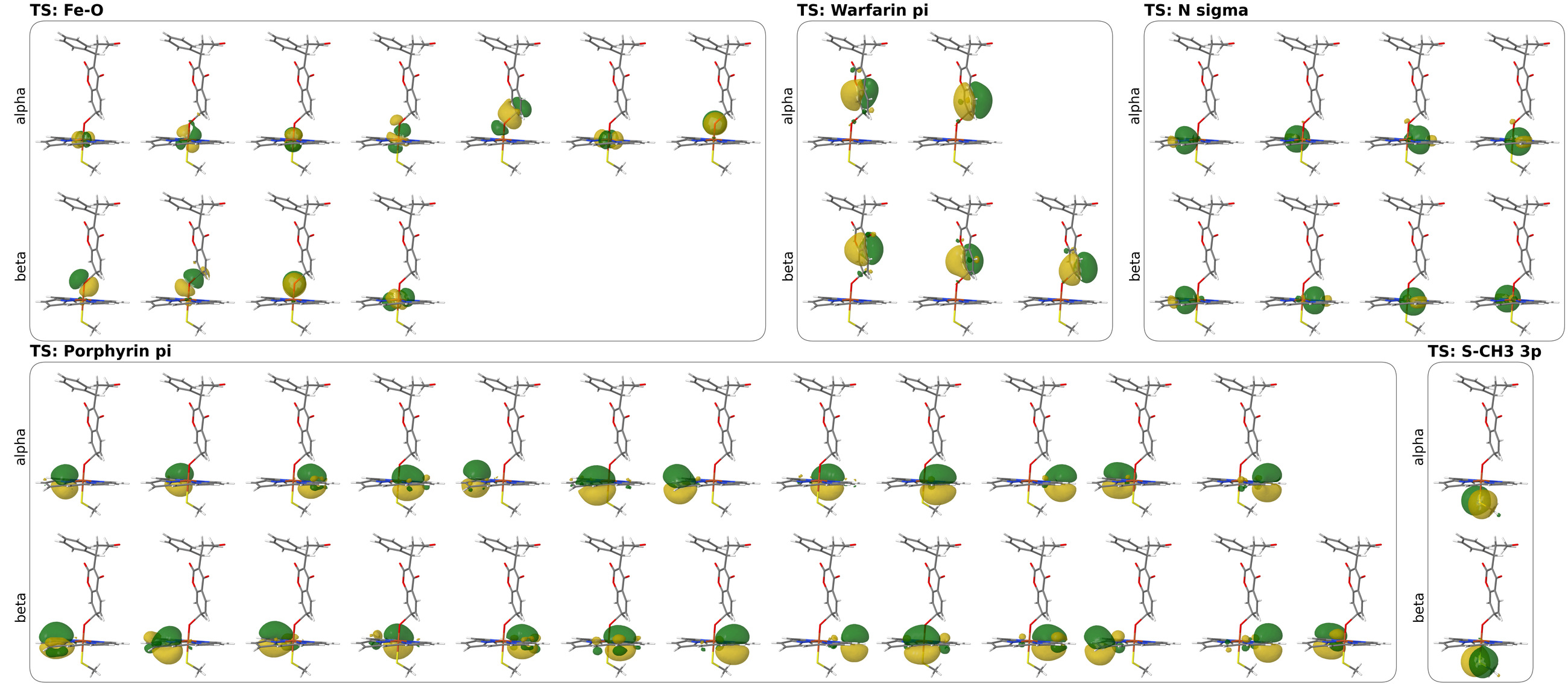}
\caption{Selected localized occupied orbitals, grouped by fragment, for the transition state.}
\label{fig:sel_loc_ts}
\end{figure}

\textit{Consistency check.} For the RC, the Fe--O core should carry two unpaired $\alpha$ electrons
and the porphyrin $\pi$ system one unpaired electron, which in the selected set has $\beta$ spin and
therefore couples antiferromagnetically. For the TS, the main-text analysis showed warfarin
transferring one electron to Compound~I with most of the transferred density on the Fe--O core;
correspondingly, the selected warfarin $\pi$ system has one $\alpha$ orbital fewer in the TS than in
the RC and the Fe--O core one more (Supplementary Table~\ref{tab:occupations}). Both structures have
26 $\alpha$ and 25 $\beta$ selected occupied orbitals (Supplementary
Figs.~\ref{fig:sel_loc_rc} and~\ref{fig:sel_loc_ts}).

\begin{figure}[htbp]
\centering
\includegraphics[width=0.86\textwidth]{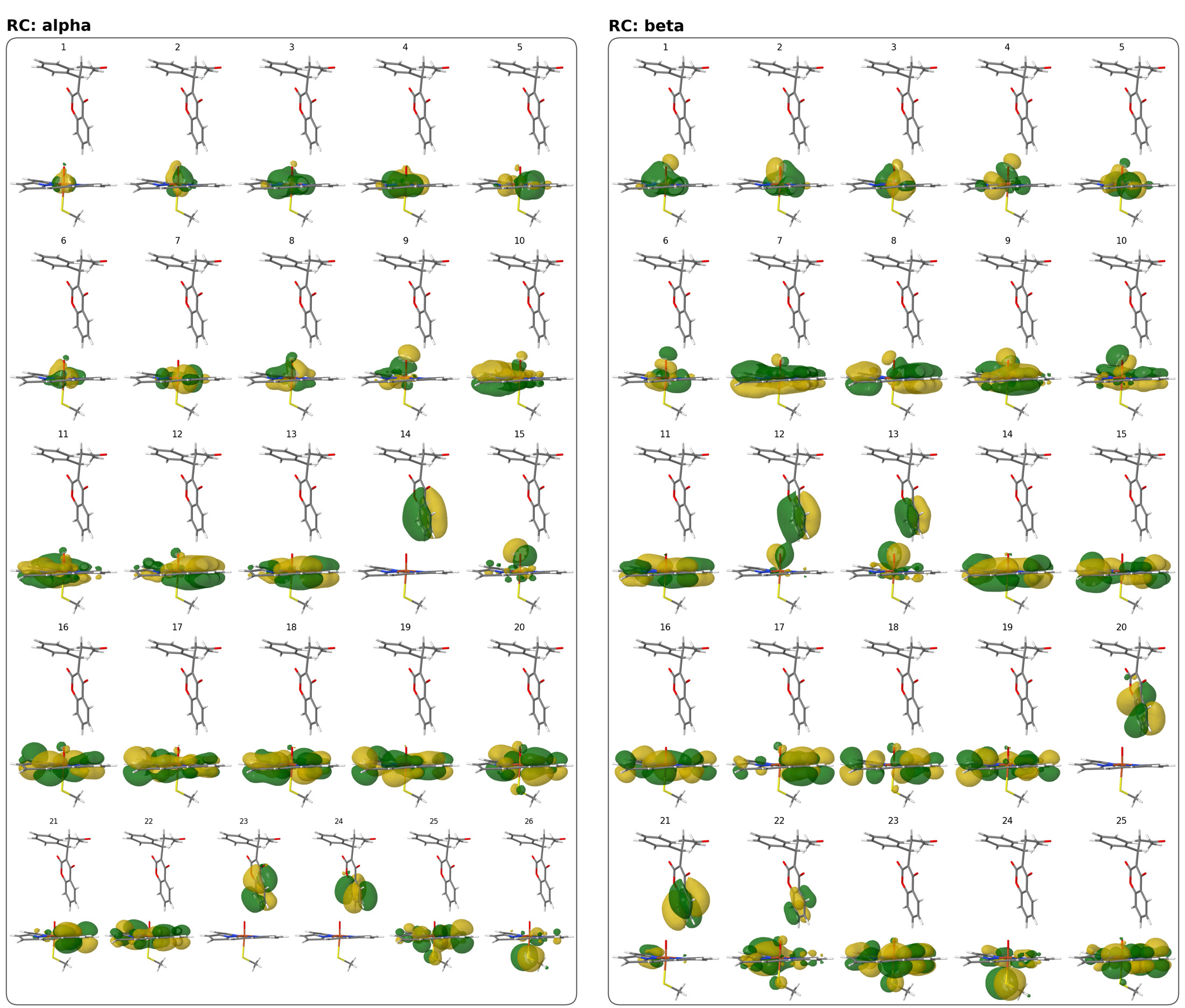}
\caption{Canonicalized selected occupied orbitals ($\alpha$ left, $\beta$ right) for the reactant
complex.}
\label{fig:sel_can_rc}
\end{figure}

\begin{figure}[htbp]
\centering
\includegraphics[width=0.86\textwidth]{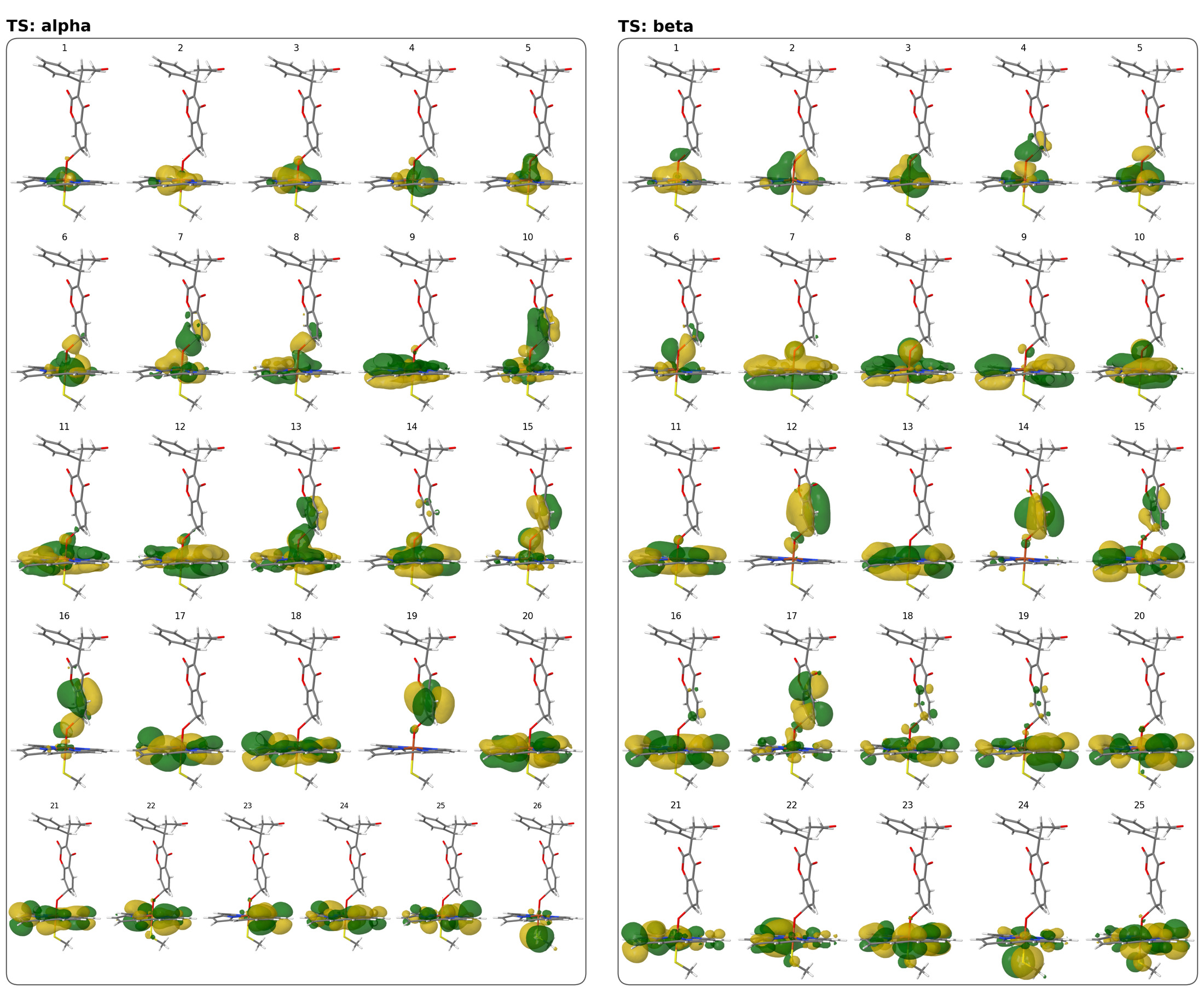}
\caption{Canonicalized selected occupied orbitals ($\alpha$ left, $\beta$ right) for the transition
state.}
\label{fig:sel_can_ts}
\end{figure}

\textit{Canonicalization.} The selected localized orbitals were canonicalized within their subspace
by diagonalizing the projected UHF Fock matrix,
\begin{equation}
F^{\sigma}_{ij} = \langle\phi^{\sigma}_i|\hat{f}^{\sigma}|\phi^{\sigma}_j\rangle,\qquad
\mathbf{F}^{\sigma}\mathbf{U}^{\sigma} = \mathbf{U}^{\sigma}\boldsymbol{\varepsilon}^{\sigma},\qquad
\tilde{\phi}^{\sigma}_k = \sum_i \phi^{\sigma}_i U^{\sigma}_{ik},
\end{equation}
where $\hat{f}^{\sigma}$ is the converged UHF Fock operator built from the full density. The rotation
mixes only orbitals within the selected set, so the resulting orbitals remain localized on the chosen
fragments while having a diagonal Fock matrix, as required by the MP2 step below. Unselected occupied
orbitals are frozen as in a standard frozen-core treatment (Supplementary
Figs.~\ref{fig:sel_can_rc} and~\ref{fig:sel_can_ts}).

\textit{Frozen natural orbitals.} A UMP2 calculation correlating only the canonicalized selected
occupied orbitals, with the full virtual space, provided virtual orbitals; diagonalizing the $\alpha$
and $\beta$ virtual blocks of the MP2 one-particle density matrix separately gave FNOs, of which 24
$\alpha$ and 25 $\beta$ were retained. The smallest retained natural orbital occupation numbers are
0.005--0.007. The final spaces contain 51 electrons (26 $\alpha$, 25 $\beta$) in 50 orbitals.

\begin{table}[t]
\centering
\caption{Number of selected occupied localized UHF orbitals ($\alpha/\beta$) per fragment for the
reactant complex and transition state.}
\label{tab:occupations}
\small
\begin{tabular}{lccccc}
\toprule
    &  \multicolumn{2}{c}{(51e,50o)} &  & \multicolumn{2}{c}{(77e,76o/100o)} \\
                  \cmidrule{2-3}\cmidrule{5-6}
Fragment & RC ($\alpha/\beta$) & TS ($\alpha/\beta$) &  & RC ($\alpha/\beta$) & TS ($\alpha/\beta$) \\
\midrule
Fe--O             & 6/4   & 7/4   &  & 6/4   & 7/4   \\
Warfarin $\pi$    & 3/3   & 2/3   &  & 7/7   & 6/7   \\
Warfarin $\sigma$ & -     & -     &  & 7/7   & 7/7   \\
Porphyrin $\pi$   & 12/13 & 12/13 &  & 12/13 & 12/13 \\
N $\sigma$        & 4/4   & 4/4   &  & 4/4   & 4/4   \\
S--CH$_3$ $3p$    & 1/1   & 1/1   &  & 3/3   & 3/3   \\
\midrule
Total             & 26/25 & 26/25 &  & 39/38 & 39/38 \\
\bottomrule
\end{tabular}
\end{table}

\subsubsection{Selected orbitals}

The selected localized orbitals are cleanly assigned to their fragments. In the RC the Fe--O orbitals
are combinations of Fe $3d$ and O $2p$ along and perpendicular to the Fe--O axis; in the TS several
of them ($\alpha$ 161 and 167; $\beta$ 140, 149 and 160) extend onto the attacked carbon of warfarin,
reflecting the partially formed C--O bond. The warfarin $\pi$ orbitals are confined to the fused
benzene ring facing the oxo group, three per spin in the RC and two $\alpha$ and three $\beta$ in the
TS. The porphyrin $\pi$ orbitals are localized on individual pyrrole and meso fragments, the N
$\sigma$ orbitals are lone pairs pointing toward Fe, and the S--CH$_3$ fragment contributes one
$3p$ orbital per spin perpendicular to the Fe--S axis.

After canonicalization the orbitals mix within the selected space. In the RC most become combinations
of Fe--O and porphyrin $\pi$ character while the warfarin $\pi$ orbitals remain largely separate
($\alpha$ 14, 23, 24 and $\beta$ 20--22), consistent with weak electronic coupling between substrate
and oxidant in the reactant complex. In the TS several canonicalized orbitals are delocalized over
both the warfarin ring and the Fe--O unit ($\alpha$ 7, 10, 13, 15, 16 and $\beta$ 4, 12, 14, 15, 17),
showing the coupling between the fragments and indicating that the space describes the electron
transfer.

\clearpage
\section{Active-space coupled-cluster and DMRG calculations}
\label{sec:dmrg}

The active-space Hamiltonians built in \ref{sec:chem_as} were solved with two
families of methods: frozen-natural-orbital coupled cluster, which is the reference against which
the composite expression of the main text is evaluated, and DMRG, which provides the near-exact
solution of the same Hamiltonians and the correlated wave functions used for state preparation.
Both act on identical one- and two-electron integrals, so any difference between them reflects the
method alone.

\subsection{Frozen-natural-orbital coupled cluster: protocol}
\label{subsec:fnocc_protocol}

The active-space Hamiltonians are small enough for conventional software, so the coupled-cluster
calculations in these spaces were carried out with PySCF~\cite{sun2018pyscf,sun2020recent}, rather
than with the distributed multi-GPU program used for the full-space benchmark of
\ref{sec:cc}. All calculations use an unrestricted reference and the same
frozen-core partitioning as the Hamiltonian construction, so the active-space and full-space
barriers are directly comparable.

Two levels of triples appear below, and they are not the same approximation. The energy-ordered
series was treated with full triples, FNO-CCSDT, whereas the chemically motivated series was
treated with perturbative triples, FNO-CCSD(T), matching the full-space UCCSD(T) benchmark. 
The composite expression of the main text uses the CCSD barriers of both series. Its variant with
perturbative triples can be evaluated only for the chemically motivated series, because the
full-space and active-space terms must be at the same level of theory.

\subsection{Barriers in the energy-ordered series}
\label{subsec:fnocc_ordered}

The energy-ordered spaces were treated with FNO-CCSD and FNO-CCSDT
(Supplementary Table~\ref{tab:as_cc_ordered}). The barriers vary strongly and non-monotonically
with active-space size, from 14.45 to 40.60\,kcal\,mol$^{-1}$, and the two coupled-cluster levels
agree with one another to better than 0.15\,kcal\,mol$^{-1}$ throughout.

\begin{table}[htbp]
\centering
\caption{\textbf{Energy-ordered active spaces.} Total energies of the reactant complex and
transition state from FNO-CCSD and FNO-CCSDT, and the resulting barrier
$\Delta E^{\ddagger} = E(\mathrm{TS}) - E(\mathrm{RC})$.}
\label{tab:as_cc_ordered}
\footnotesize
\begin{tabular}{llrrr}
\toprule
Active space & Method & $E(\mathrm{RC})$ (Ha) & $E(\mathrm{TS})$ (Ha) & $\Delta E^{\ddagger}$ (kcal\,mol$^{-1}$) \\
\midrule
$(11e,10o)$    & FNO-CCSD  & $-3784.769643$ & $-3784.738179$ & 19.74 \\
             & FNO-CCSDT & $-3784.769660$ & $-3784.738198$ & 19.74 \\
\addlinespace
$(21e,20o)$    & FNO-CCSD  & $-3784.843203$ & $-3784.778505$ & 40.60 \\
             & FNO-CCSDT & $-3784.843407$ & $-3784.778623$ & 40.65 \\
\addlinespace
$(31e,30o)$    & FNO-CCSD  & $-3784.887986$ & $-3784.864954$ & 14.45 \\
             & FNO-CCSDT & $-3784.888863$ & $-3784.865867$ & 14.43 \\
\addlinespace
$(41e,40o)$    & FNO-CCSD  & $-3784.975442$ & $-3784.924610$ & 31.90 \\
             & FNO-CCSDT & $-3784.977758$ & $-3784.927166$ & 31.75 \\
\addlinespace
$(51e,50o)$    & FNO-CCSD  & $-3785.044272$ & $-3784.983666$ & 38.03 \\
             & FNO-CCSDT & $-3785.048910$ & $-3784.988059$ & 38.18 \\
\bottomrule
\end{tabular}
\end{table}

\subsection{Barriers in the chemically motivated series}
\label{subsec:fnocc_selected}

The chemically motivated spaces were treated with FNO-CCSD and FNO-CCSD(T)
(Supplementary Table~\ref{tab:as_cc_selected}). The barrier falls monotonically as the space is
enlarged, from 37.13 to 31.61\,kcal\,mol$^{-1}$ at the CCSD level and from 38.02 to
33.02\,kcal\,mol$^{-1}$ with perturbative triples.

The gain over the energy-ordered construction at equal size is large. At $(51e,50o)$ the FNO-CCSD
energies are $-3785.190643$~Ha (RC) and $-3785.131466$~Ha (TS); relative to the UHF energies ($-3784.740931$ and
$-3784.707050$~Ha) these correspond to correlation energies of $-0.4497$ and $-0.4244$~Ha. The
energy-ordered 50-orbital spaces give $-3785.044272$~Ha (RC) and $-3784.983666$~Ha (TS), correlation
energies of $-0.3033$ and $-0.2766$~Ha and a barrier of 38.03\kcal. The chemically motivated spaces
therefore recover 48.3\% (RC) and 53.4\% (TS) more correlation energy at equal size, an additional
0.1464 and 0.1478~Ha; the difference of 1.4~mHa (0.9\kcal) between these two increments is what lowers
the barrier from 38.03 to 37.13\kcal. The barrier thus depends only weakly on the choice of orbitals
even though the recovered correlation energy changes considerably.

The triples correction behaves differently inside these active spaces than it does in the full
space. Within the active space it \emph{raises} the barrier, by 0.89, 1.14 and
1.42\,kcal\,mol$^{-1}$ for the three spaces in order of increasing size, whereas in the full space
the $(T)$ correction lowers it by 3.58\,kcal\,mol$^{-1}$ (
\ref{sec:cc}). The sign difference means the triples contribution from orbitals outside the
active space is large and of opposite sign to the part inside it, which is why the composite
expression of the main text must subtract and add the same level of theory.

\begin{table}[htbp]
\centering
\caption{\textbf{Chemically motivated active spaces.} Total energies of the reactant complex and
transition state from FNO-CCSD and FNO-CCSD(T), and the resulting barrier
$\Delta E^{\ddagger} = E(\mathrm{TS}) - E(\mathrm{RC})$. These are the active-space terms of the
composite expression evaluated in the main text.}
\label{tab:as_cc_selected}
\footnotesize
\begin{tabular}{llrrr}
\toprule
Active space & Method & $E(\mathrm{RC})$ (Ha) & $E(\mathrm{TS})$ (Ha) & $\Delta E^{\ddagger}$ (kcal\,mol$^{-1}$) \\
\midrule
$(51e,50o)$  & FNO-CCSD    & $-3785.190643$ & $-3785.131466$ & 37.13 \\
             & FNO-CCSD(T) & $-3785.201331$ & $-3785.140740$ & 38.02 \\
\addlinespace
$(77e,76o)$  & FNO-CCSD    & $-3785.442720$ & $-3785.388418$ & 34.08 \\
             & FNO-CCSD(T) & $-3785.459880$ & $-3785.403757$ & 35.22 \\
\addlinespace
$(77e,100o)$ & FNO-CCSD    & $-3785.697893$ & $-3785.647526$ & 31.61 \\
             & FNO-CCSD(T) & $-3785.722194$ & $-3785.669571$ & 33.02 \\
\bottomrule
\end{tabular}
\end{table}

\subsection{DMRG: method and implementation}

DMRG~\cite{white1992density,white1993density} optimizes the ground state within the matrix product
state (MPS) ansatz~\cite{schollwock2011density},
\begin{equation}
\ket{\Psi} = \sum_{n_1,\dots,n_K}\mathbf{A}^{n_1}\mathbf{A}^{n_2}\cdots\mathbf{A}^{n_K}\ket{n_1 n_2\cdots n_K},
\label{eq:mps}
\end{equation}
where $\ket{n_i}\in\{\ket{0},\ket{\uparrow},\ket{\downarrow},\ket{\uparrow\downarrow}\}$ and the
matrices $\mathbf{A}^{n_i}$ have dimension at most $D\times D$. The wave function is optimized by
sweeping along the orbital lattice: at each step the energy is minimized in the combined basis of a
left block, two explicit orbitals and a right block with the Davidson
method~\cite{davidson1975iterative}, after which the enlarged block is truncated back to $D$
renormalized states using the eigendecomposition of its reduced density matrix. The discarded weight
$\delta = 1-\sum_{i=1}^{D}\lambda_i$ quantifies the truncation error~\cite{legeza1996accuracy}, and a
small perturbative noise term is added during the first sweeps~\cite{white2005density}. Folding partial
summations over the integrals into $\mathcal{O}(K^2)$ renormalized normal and complementary
operators~\cite{xiang1996density,white1999abinitio,chan2002highly} reduces the cost of a sweep to
$\mathcal{O}(K^3D^3+K^4D^2)$ with $\mathcal{O}(K^2D^2)$ memory, and particle number and spin
projection are conserved exactly through a block-sparse representation. Since the $\alpha$ and
$\beta$ active orbitals of these UHF-based spaces differ, with separate one-electron integrals and
separate $\alpha\alpha$, $\alpha\beta$ and $\beta\beta$ two-electron integrals, the calculations are
spin-unrestricted; SU(2)-adapted formulations require identical spatial orbitals for both spins and
do not apply.

Block2~\cite{zhai2023block2}, the de facto standard open-source \textit{ab initio} DMRG code, runs on
CPUs, which in practice limits routine calculations to about 30 orbitals at bond dimensions of a few
thousand. Two multi-GPU implementations have been reported, Focus~\cite{xiang2024distributed} and the
Budapest DMRG code~\cite{menczer2024parallel}. The calculations required here, open-shell active
spaces of 50 orbitals at $D=8000$ including reduced density matrices, motivated the development of
\texttt{exa-dmrg}~\cite{langkabel2026exadmrg}, a distributed code for multi-node GPU clusters that is
openly available.

\texttt{exa-dmrg} runs one MPI process per GPU, distributing the $\mathcal{O}(K^2)$ renormalized
operators over the processes; each evaluates its share of $\boldsymbol{\sigma} = \mathbf{H}\boldsymbol{\Psi}$,
the dominant operation of a sweep, on its GPU, with all contractions organized into large batches of
dense matrix multiplications over quantum-number blocks and partial $\boldsymbol{\sigma}$ vectors
summed with NCCL collectives. Operator renormalization and the Davidson eigensolver also run on the
GPUs, with subspace vectors distributed by rows so that the subspace need not fit on one device.

The decisive difference from the two earlier multi-GPU codes is the distribution of memory. Every
class of renormalized operator is distributed, including the $\mathcal{O}(K)$ creation and
annihilation operators and the complementary operators; only block Hamiltonians and structural
metadata are replicated. Memory per GPU therefore scales as
$\mathcal{O}\!\left((K^2D^2+KD^2)/n_{\mathrm{GPU}}+D^2\right)$ and decreases with the number of GPUs,
whereas in Focus the creation and annihilation operators are replicated on every process, leaving a
$KD^2$ term that does not decrease and bounds the memory per device at large $K$ and
$D$~\cite{xiang2024distributed}; the Budapest code runs on a single DGX-H100 node, where host--device
communication dominates beyond the bond dimensions treated in that work~\cite{menczer2024parallel}.
Memory is further organized as a hierarchy of GPU memory, host memory and disk, with operator blocks
paged out and prefetched asynchronously: for a 50-orbital space at $D=8000$ the
out-of-core scratch data reached about 11~TB summed over all processes. Neither single-GPU nor
single-node memory therefore bounds the problem size.

Beyond energies, the code evaluates spin-resolved one- and two-particle reduced density matrices,
natural-orbital occupations, $\Soo$ including the overlap between $\alpha$ and $\beta$ active
orbitals, and the coefficients of individual Slater determinants in the MPS, either for a supplied
list or for all determinants above a threshold; the latter provide the Hartree--Fock weights reported
in the main text and the determinants used in the overlap analysis of \ref{sec:overlap}. Converged states can be projected to a different bond dimension, as required
for the ladders below. The implementation reproduces FCI energies of small systems for restricted and
unrestricted integrals to numerical precision and agrees with Block2 for benchmark active spaces. 
In our tests on a single NVIDIA A100 GPU it outperformed Block2 on 56 CPU cores by a factor of 50 to 70. For
a 50-orbital space at $D=8000$ on 16 NVIDIA H100 GPUs over four nodes, the batched matrix
multiplications of the $\mathbf{H}\boldsymbol{\Psi}$ step sustain 528--540~TFLOPS in total, that is
33.0--33.7~TFLOPS per GPU. The renormalization step reaches 32~TFLOPS per GPU, and the complete
Davidson step, including host-side work and communication, 394--413~TFLOPS. The scaling of the
code up to 512 GPUs, where a full sweep sustains 9.6~PFLOPS, is reported in
Ref.~\cite{langkabel2026exadmrg}.

\subsection{DMRG: protocol, energies and extrapolation}

All calculations target the ground state with $2S_z=1$ for both structures. For each state, a main
calculation at the largest bond dimension $D_{\mathrm{max}}$ was followed by evaluation of $\Soo$ and
the RDMs and by a descending ladder of four smaller bond dimensions, each rung obtained by projecting
the converged state of the previous rung and re-optimizing. Sweeps continued until the energy changed
by less than $10^{-6}$~Ha or the sweep limit was reached: 40 sweeps for the main calculation and 20
per rung. Initial renormalized bases were built from low-energy eigenstates of the growing block
Hamiltonians at bond dimension 1000 (200 for the smallest space). Bond dimensions, GPU counts and
wall times are given in Supplementary Table~\ref{tab:dmrg_protocol}.

\begin{table}[htbp]
\centering
\caption{Protocol of the DMRG calculations: largest bond dimension $D_{\mathrm{max}}$, bond
dimensions of the ladder, number of GPUs (nodes) and total wall time per state, including the main
calculation, the RDM evaluation and the ladder.}
\label{tab:dmrg_protocol}
\small
\begin{tabular}{lrlcrr}
\toprule
Active space & $D_{\mathrm{max}}$ & Ladder & GPUs (nodes) & RC & TS \\
\midrule
$(11e,10o)$ & 200 & 150, 100, 50, 25 & 4 (1) & $<1$~min & $<1$~min \\
$(21e,20o)$ & 1200 & 1000, 800, 600, 400 & 4 (1) & 11~min & 8~min \\
$(31e,30o)$ & 3000 & 2500, 2000, 1500, 1000 & 4 (1) & 2.0~h & 2.0~h \\
$(41e,40o)$ & 5000 & 4500, 4000, 3000, 2500 & 8 (2) & 9.4~h & 9.3~h \\
$(51e,50o)$ & 8000 & 7000, 6000, 5000, 4000 & 16 (4) & 33.8~h & 26.9~h \\
\bottomrule
\end{tabular}
\end{table}

Since every DMRG energy is a variational upper bound, and the error is approximately proportional to
the discarded weight in the asymptotic regime, energies were extrapolated
linearly~\cite{olivares2015abinitio},
\begin{equation}
E(\delta) = E(\delta\to0) + a\,\delta ,
\label{eq:dw_extrapolation}
\end{equation}
with the maximum absolute residual $\varepsilon$ of the fit as an estimate of the extrapolation
uncertainty. The extrapolation is valid only for sufficiently large $D$: at the lower end of a ladder
the discarded weight saturates while the energy still changes, so the lowest bond dimension of each
FNO ladder was excluded. The uncertainty of each barrier combines the RC and TS residuals in
quadrature. Variational and extrapolated energies are given in Supplementary
Tables~\ref{tab:dmrg_variational} and~\ref{tab:dmrg_extrapolated}.

\begin{remark}[Convergence of the largest calculations]
As noted in the main text, the extrapolated DMRG energies lie above the FNO-CCSD energies of the same active space by 1.8~mHa (RC) and 0.2~mHa (TS) at $(41e,40o)$ and by 4.0~mHa (RC) and
2.0~mHa (TS) at $(51e,50o)$. Although the CCSD energy does not constitute a variational upper bound to the exact ground-state energy, the higher DMRG energies relative to the corresponding CCSD energies, together with their dependence on bond dimension, indicate that further increases in bond dimension may be required to achieve convergence in these active spaces. The corresponding composite barriers, and the
separation between DMRG and CCSD at 40 and 50 orbitals, carry this uncertainty.
\end{remark}

\begin{table}[htbp]
\centering
\caption{DMRG energies at the largest bond dimension $D_{\mathrm{max}}$ of each ladder and the
resulting barrier $\Delta E^{\ddagger} = E(\mathrm{TS})-E(\mathrm{RC})$.}
\label{tab:dmrg_variational}
\small
\begin{tabular}{lrrrr}
\toprule
Active space & $D_{\mathrm{max}}$ & $E(\mathrm{RC})$ (Ha) & $E(\mathrm{TS})$ (Ha) & $\Delta E^{\ddagger}$ (kcal\,mol$^{-1}$) \\
\midrule
$(11e,10o)$ & 200 & $-3784.76967$ & $-3784.73820$ & 19.7 \\
$(21e,20o)$ & 1200 & $-3784.84318$ & $-3784.77858$ & 40.5 \\
$(31e,30o)$ & 3000 & $-3784.88722$ & $-3784.86465$ & 14.2 \\
$(41e,40o)$ & 5000 & $-3784.97180$ & $-3784.92284$ & 30.7 \\
$(51e,50o)$ & 8000 & $-3785.03722$ & $-3784.97737$ & 37.6 \\
\bottomrule
\end{tabular}
\end{table}

\begin{table}[htbp]
\centering
\caption{DMRG energies extrapolated to vanishing discarded weight with
Eq.~\eqref{eq:dw_extrapolation}. $\varepsilon$ is the maximum absolute residual of each fit, and the
uncertainty of $\Delta E^{\ddagger}$ combines the RC and TS residuals in quadrature.}
\label{tab:dmrg_extrapolated}
\small
\begin{tabular}{lrrrrr}
\toprule
 & \multicolumn{2}{c}{RC} & \multicolumn{2}{c}{TS} & \\
\cmidrule(lr){2-3}\cmidrule(lr){4-5}
Active space & $E(\delta\to0)$ (Ha) & $\varepsilon$ (mHa) & $E(\delta\to0)$ (Ha) & $\varepsilon$ (mHa) & $\Delta E^{\ddagger}$ (kcal\,mol$^{-1}$) \\
\midrule
$(11e,10o)$ & $-3784.76967$ & $<0.01$ & $-3784.73820$ & $<0.01$ & $19.75\pm0.00$ \\
$(21e,20o)$ & $-3784.84327$ & 0.08 & $-3784.77861$ & $<0.01$ & $40.57\pm0.05$ \\
$(31e,30o)$ & $-3784.88796$ & 0.11 & $-3784.86505$ & 0.11 & $14.38\pm0.10$ \\
$(41e,40o)$ & $-3784.97365$ & 0.44 & $-3784.92441$ & 0.31 & $30.90\pm0.34$ \\
$(51e,50o)$ & $-3785.04027$ & 0.86 & $-3784.98163$ & 0.50 & $36.79\pm0.63$ \\
\bottomrule
\end{tabular}
\end{table}

\subsection{DMRG: the chemically motivated series}
\label{subsec:selected_series}

To investigate the extent of electron correlation and the 
multiconfigurational character of the system, we extended the 
chemically motivated active-space series to $(51e,50o)$, 
$(77e,76o)$ and $(77e,100o)$, at maximum bond dimensions of 
7000, 10\,000 and 12\,000, respectively. The last represents 
the largest DMRG calculation performed for this system. 
Energies, barriers and Hartree--Fock weights are collected 
in Supplementary Table~\ref{tab:selected_series}. The energies are those reported with the
release of \texttt{exa-dmrg}~\cite{langkabel2026exadmrg}, which describes the calculations in
detail. The protocol is summarized below.

\begin{table}[t]
\centering
\caption{Chemically motivated active spaces: variational DMRG energies at the maximum bond
dimension $D_{\mathrm{max}}$, energies extrapolated in $D$ as described in the text, the
corresponding activation energies, and the weight $|\langle\mathrm{HF}|\Psi\rangle|^{2}$ of the
Hartree--Fock determinant in the variational state. Uncertainties on the extrapolated energies, given in parentheses in units of the last digit, are
the largest deviation among the six fit variants; the uncertainty on $\Delta E^{\ddagger}$ is
smaller than that of the individual energies because the reactant complex and transition state are
combined variant by variant, so part of the extrapolation error cancels.}
\label{tab:selected_series}
\small
\setlength{\tabcolsep}{4pt}
\begin{tabular}{lrrrrr}
\toprule
 & & \multicolumn{2}{c}{Reactant complex} & \multicolumn{2}{c}{Transition state} \\
\cmidrule(lr){3-4}\cmidrule(lr){5-6}
Active space & $D_{\mathrm{max}}$ & variational (Ha) & $D\to\infty$ (Ha) & variational (Ha) & $D\to\infty$ (Ha) \\
\midrule
$(51e,50o)$  & 7\,000  & $-3785.204886$ & $-3785.206725(250)$ & $-3785.144530$ & $-3785.145520(60)$ \\
$(77e,76o)$  & 10\,000 & $-3785.464649$ & $-3785.465846(300)$ & $-3785.408464$ & $-3785.409605(760)$ \\
$(77e,100o)$ & 12\,000 & $-3785.724375$ & $-3785.728625(1270)$ & $-3785.672400$ & $-3785.676197(1090)$ \\
\midrule
 & & \multicolumn{2}{c}{$\Delta E^{\ddagger}$ (kcal\,mol$^{-1}$)} & \multicolumn{2}{c}{$|\langle\mathrm{HF}|\Psi\rangle|^{2}$} \\
\cmidrule(lr){3-4}\cmidrule(lr){5-6}
Active space & $D_{\mathrm{max}}$ & variational & $D\to\infty$ & RC & TS \\
\midrule
$(51e,50o)$  & 7\,000  & 37.87 & $38.41\pm0.16$ & 0.5186 & 0.5511 \\
$(77e,76o)$  & 10\,000 & 35.26 & $35.29\pm0.30$ & 0.4508 & 0.4658 \\
$(77e,100o)$ & 12\,000 & 32.62 & $32.90\pm0.20$ & 0.3975 & 0.4068 \\
\bottomrule
\end{tabular}
\end{table}

\paragraph{Variational energies.} Each quoted variational energy is the top point of its run, taken
after two tight sweeps at the maximum bond dimension.

\paragraph{Protocol.} The protocol is described in Ref.~\cite{langkabel2026exadmrg}; in brief,
the $\alpha$ and $\beta$ orbitals were paired on the sites by a rotation within the occupied and
within the virtual space, which changes neither the Hartree--Fock determinant nor the
active-space energies, and ordered by the Fiedler vector of the exchange integrals. Each
calculation started from the Hartree--Fock determinant at $D=1000$ with perturbative noise in
the first sweeps and was then optimized at $D_{\mathrm{max}}$ until four further sweeps lowered
the energy by less than 0.1~mHa, followed by two sweeps with a Davidson threshold of $10^{-6}$.
The calculations ran on 32, 96 and 128 NVIDIA H100 GPUs for the three active spaces.

\paragraph{Extrapolation.} These energies were extrapolated in the bond dimension $D$ rather than in
the discarded weight. Each run provides six points: the top point together with five points from a
reverse schedule of decreasing $D$. The reported value is the mean of two fits over all six points,
\begin{equation}
E(D) = E_{\infty} + c\exp\bigl[-\kappa\ln^{2}D\bigr]
\qquad\text{and}\qquad
E(D) = E_{\infty} + cD^{-p},
\label{eq:d_extrapolation}
\end{equation}
the first of which follows the form used by Zhai \textit{et al.}~\cite{zhai2026extrapolation}. A
hold-out test supports this choice over the discarded-weight extrapolation of
Eq.~\eqref{eq:dw_extrapolation}: fitted only to the four smallest bond dimensions of each run, the
two $D$-based forms predict the two largest-$D$ energies to within 1--30~$\mu$Ha, whereas a linear
fit in the discarded weight misses them by 60--430~$\mu$Ha. The quoted uncertainty is the largest
deviation from the reported mean among six variants, namely both functional forms fitted to all six
points, to all but the top point, and to all but the lowest-$D$ point. Activation energies combine
the reactant complex and transition state variant by variant, so that part of the extrapolation
error cancels; this is why their uncertainties are smaller than those of the individual energies.

\paragraph{Hartree--Fock weights.} The weights were evaluated on the tight top-point matrix product
state for $(77e,76o)$ and $(77e,100o)$. For $(51e,50o)$ they were evaluated after one additional
sweep at $D=7000$ started from the top state, whose energy differs from the top point by at most
0.2~$\mu$Ha. The coefficients were obtained by the matrix-product contraction of
Eq.~\eqref{eq:amp}, with the sign convention of Eq.~\eqref{eq:sign}.

\subsection{Total spin of the DMRG states}

The $\Soo$ evaluated from the active-space RDMs with the overlap between $\alpha$ and $\beta$ active
orbitals refers to the active space alone, since that expression assumes a spin-paired inactive core
orthogonal to both active spin spaces. With UHF orbitals the core is neither spin-paired nor
orthogonal to the active orbitals of opposite spin, so the active-space value is not $\Soo$ of the
full state. For the product of the inactive core determinant and the DMRG active-space state the
exact expectation value is
\begin{equation}
\Soo_{\mathrm{full}} = \Soo_{\mathrm{AS}} + \Soo_{\mathrm{core}} - X_\alpha - X_\beta ,
\label{eq:s2_decomposition}
\end{equation}
with
\begin{equation}
\Soo_{\mathrm{core}} = N_{\mathrm{core}} - \norm{\mathbf{W}_{cc}}_F^2 ,\qquad
X_\alpha = \mathrm{Tr}\!\left[\mathbf{W}_{ac}\mathbf{W}_{ac}^{T}\boldsymbol{\gamma}^{\alpha}\right],\qquad
X_\beta = \mathrm{Tr}\!\left[\mathbf{W}_{ca}^{T}\mathbf{W}_{ca}\boldsymbol{\gamma}^{\beta}\right],
\label{eq:s2_terms}
\end{equation}
where $\mathbf{W}_{xy} = \mathbf{C}_{x,\alpha}^{T}\mathbf{S}_{\mathrm{AO}}\mathbf{C}_{y,\beta}$ is the
overlap between the $\alpha$ orbitals of set $x$ and the $\beta$ orbitals of set $y$, with $c$ the
inactive core and $a$ the active orbitals, $\mathbf{S}_{\mathrm{AO}}$ the atomic-orbital overlap
matrix, $\boldsymbol{\gamma}^{\sigma}$ the active one-particle RDM of spin $\sigma$ and
$N_{\mathrm{core}}$ the number of core orbitals per spin. Terms combining core and active orbitals of
the same spin vanish, so only orbital overlaps and the active RDMs enter. Applied to the UHF
determinant expressed in the active basis, the decomposition reproduces the full-space UHF $\Soo$ to
better than $10^{-7}$. Values for the DMRG states at $D_{\mathrm{max}}$ are listed in Supplementary
Table~\ref{tab:dmrg_s2}; the full-state values fall systematically with active-space size but remain
far above the spin-pure value of 1.75.

\begin{table}[htbp]
\centering
\caption{Total-spin expectation values of the UHF reference (full space) and of the DMRG states at
$D_{\mathrm{max}}$, decomposed with Eq.~\eqref{eq:s2_decomposition} into the core contribution, the active-space value (AS) and the value of the full state. The spin-pure doublet value for three
unpaired electrons is 1.75. These expectation values were evaluated on the wave functions of the
protocol of Supplementary Table~\ref{tab:dmrg_protocol}.}
\label{tab:dmrg_s2}
\small
\begin{tabular}{lrrrrrrrr}
\toprule
 & \multicolumn{4}{c}{RC} & \multicolumn{4}{c}{TS} \\
\cmidrule(lr){2-5}\cmidrule(lr){6-9}
Active space & UHF & core & AS & full & UHF & core & AS & full \\
\midrule
$(11e,10o)$ & 4.975 & 5.266 & 2.388 & 4.975 & 6.070 & 6.243 & 2.643 & 6.064 \\
$(21e,20o)$ & 4.975 & 4.516 & 2.580 & 4.628 & 6.070 & 6.760 & 4.927 & 5.956 \\
$(31e,30o)$ & 4.975 & 4.001 & 3.468 & 4.518 & 6.070 & 5.478 & 5.412 & 5.744 \\
$(41e,40o)$ & 4.975 & 3.311 & 3.242 & 4.373 & 6.070 & 4.694 & 5.281 & 5.516 \\
$(51e,50o)$ & 4.975 & 4.033 & 4.300 & 4.214 & 6.070 & 4.598 & 5.405 & 5.324 \\
\bottomrule
\end{tabular}
\end{table}

\section{Majorana propagation and state-preparation settings}
\label{sec:stateprep}

\subsection{Majorana propagation}

Inspired by Pauli propagation~\cite{rall2019simulation,rudolph2025pauli}, Majorana propagation
(MP)~\cite{miller2025simulation} estimates expectation values of fermionic observables evolved through
fermionic circuits. The Hamiltonian is written as a linear combination of Majorana monomials, that
is, products of Majorana operators, the number of operators in a monomial being its length. The
circuit consists of rotations $e^{-\mathrm{i}\theta_j M_{\gamma_j}/2}$ generated by single monomials.
MP propagates each monomial of the Hamiltonian through the gates: a monomial that commutes with a
gate is unchanged, while one that anticommutes branches into two,
\begin{equation}
M_\nu \longrightarrow \cos\theta_j\,M_\nu + \mathrm{i}\sin\theta_j\,M_{\gamma_j}M_\nu ,
\label{eq:branch}
\end{equation}
where $M_{\gamma_j}M_\nu$ is again a monomial up to a phase. Following these branches produces a
propagation graph whose size can grow exponentially with the number of gates. MP keeps it polynomial
by discarding every branch whose monomial length exceeds a cutoff $c$; since the number of monomials
of a given length is polynomial in the number of modes, so is the number of retained terms. Two
observations justify the truncation: for unstructured circuits, high-length monomials are
exponentially unlikely to contribute to expectation values, and the backflow from high-length to
low-length monomials is quadratically suppressed. The approximation error therefore decays
exponentially with the cutoff, and estimating expectation values to fixed precision for typical
circuit ensembles requires only polynomial resources~\cite{miller2025simulation}; these guarantees are
derived for circuits of random length-four monomial rotations and random second-quantized
Hamiltonians.

After propagation, the energy estimate is obtained from the overlap of the evolved Hamiltonian with
the initial Fock state. Only monomials that are products of on-site occupation operators have nonzero
overlap with a Fock state, and their contribution is read directly from the occupation numbers. MP
can equivalently propagate the initial state forward and take the overlap with the Hamiltonian; under
length truncation both pictures retain the same paths and give identical results, so gates may be
added at either end of a circuit without affecting the approximation
error~\cite{chakraborty2026scalablequantumcircuitgeneration}. Because length truncation does not
depend on the parameter values, the branching structure of Eq.~\eqref{eq:branch} is fixed for a given
circuit, so the propagation is stored once as a surrogate graph from which the energy and its
analytic gradient are evaluated rapidly for any parameters, yielding a smooth optimization
landscape~\cite{chakraborty2026scalablequantumcircuitgeneration}. In our MPI-distributed C++
implementation \texttt{monoprop}~\cite{miller2026monoprop}, the surrogate graph costs roughly one
propagation to build, after which energies and full gradients take a fraction of that time; rather
than testing every tracked monomial against every gate, \texttt{monoprop} keeps an index of the
monomials containing each Majorana operator and reads off the anticommuting ones directly, reducing
the cost per gate from $\mathcal{O}(KN)$ to $\mathcal{O}(K/N)$ for $K$ monomials on $N$ modes.

Because MP returns energies and gradients of parameterized fermionic circuits at polynomial cost, it
can replace the quantum processor in a variational algorithm, so that state-preparation circuits are
optimized entirely classically and the quantum computer executes only the final circuit. We refer to
this classical counterpart of the variational quantum eigensolver as the variational Majorana
propagation eigensolver (VMPE). The same paradigm of classically training state-preparation circuits
has been pursued with Pauli propagation for qubit
systems~\cite{lin2026utility,li2025dual,monaco2025symbolic}; MP, which propagates fermionic rather
than qubit operators, is the natural choice for molecular Hamiltonians. ADAPT-VMPE builds the circuit
adaptively in the spirit of ADAPT-VQE~\cite{grimsley2019adapt,tang2021qubit,grimsley2023adapt},
appending one gate per iteration from a pool of fermionic-local gates, re-optimizing all parameters
after each addition together with the orbital rotations, and selecting gates with
GGF~\cite{feniou2025greedy}. Since each gate compiles to a single $Z$ rotation, the $T$ count grows
linearly with the number of iterations, and for a fixed cutoff the runtime is polynomial in the
number of qubits and iterations.

\subsection{Settings and cutoff convergence}

Circuits were generated independently for the RC and TS using the same FNO active-space Hamiltonians
as the FNO-CCSD and DMRG calculations, for CAS$(11e,10o)$ through CAS$(51e,50o)$, that is 20, 40, 60,
80 and 100 spin orbitals, starting from the corresponding unrestricted Hartree--Fock determinant. All
runs were performed in the Schrödinger picture, with each selected fermionic generator appended to
the circuit before the active-space orbital rotations, which were optimized simultaneously with the
adaptive parameters. Each generator was a 2- or 4-long Majorana monomial as proposed in~\cite{miller2026treespilation}.  The MP cutoff during construction was $c=8$ for the 20- and 40-qubit spaces and
$c=6$ for 60 to 100 qubits. To reduce the cost of gate selection the pool was
trimmed~\cite{chakraborty2026scalablequantumcircuitgeneration}: every 20 iterations the full pool was
evaluated and ranked and only the highest-ranked 5\% of candidates were evaluated during the
following 19 iterations. Each run comprised 200 iterations.

To assess the accuracy of the MP energies, the final circuits were re-evaluated with all parameters
fixed at higher cutoffs than those used during construction (Supplementary Table~\ref{tab:cutoff}).
The energies converge with the cutoff: the change from cutoff 8 to 10 is typically an order of
magnitude smaller than from 6 to 8, and the total change from 6 to 10 remains below 1~mHa for all
active spaces. The differences are positive, or negligibly small for the 20- and 40-qubit circuits
built at cutoff 8, so the truncation does not artificially lower the optimized energies, consistent
with previous observations for
ADAPT-VMPE~\cite{chakraborty2026scalablequantumcircuitgeneration}.

\begin{table}[htbp]
\centering
\caption{Convergence of the ADAPT-VMPE energies with the Majorana-propagation cutoff. Differences
between the energies of the final circuits evaluated at cutoffs 6, 8 and 10 ($E_6$, $E_8$, $E_{10}$)
for the RC and TS after 50 and 200 iterations, in mHa. The 20- and 40-qubit circuits were generated
with $c=8$, so $E_6-E_8$ is not reported for them.}
\label{tab:cutoff}
\small
\begin{tabular}{lllrrrrr}
\toprule
& & & \multicolumn{5}{c}{Qubits}\\
\cmidrule(lr){4-8}
& Iter. & Difference & 20 & 40 & 60 & 80 & 100 \\
\midrule
\multirow{4}{*}{RC} & \multirow{2}{*}{50} & $E_6-E_8$ & -- & -- & 0.419 & 0.238 & 0.463 \\
 & & $E_8-E_{10}$ & $-0.004$ & 0.013 & 0.038 & 0.041 & 0.044 \\
 & \multirow{2}{*}{200} & $E_6-E_8$ & -- & -- & 0.467 & 0.637 & 0.911 \\
 & & $E_8-E_{10}$ & $-0.004$ & 0.012 & 0.033 & 0.019 & 0.053 \\
\midrule
\multirow{4}{*}{TS} & \multirow{2}{*}{50} & $E_6-E_8$ & -- & -- & 0.493 & 0.591 & 0.524 \\
 & & $E_8-E_{10}$ & $-0.0001$ & 0.004 & 0.025 & 0.018 & 0.031 \\
 & \multirow{2}{*}{200} & $E_6-E_8$ & -- & -- & 0.674 & 0.749 & 0.512 \\
 & & $E_8-E_{10}$ & $-0.0001$ & 0.003 & 0.022 & 0.013 & 0.041 \\
\bottomrule
\end{tabular}
\end{table}

\section{Hamiltonian dressing}
\label{sec:dressing}

The ADAPT-VMPE state-preparation circuit consists of the Hartree--Fock determinant, the adaptively
selected gates, and a final orbital rotation that acts next to the Hamiltonian. Since an orbital
rotation is a fermionic Gaussian unitary, it need not be implemented on the quantum computer: it can
be absorbed into the Hamiltonian, giving a dressed Hamiltonian. At iteration $K$, with
$U_{\mathrm{orb}}^{(K)}(\boldsymbol{\kappa}) = \exp[\sum_{pq}\kappa_{pq}(a_p^{\dagger}a_q - a_q^{\dagger}a_p)]$,
the dressed Hamiltonian $\tilde{H}^{(K)} = U_{\mathrm{orb}}^{\dagger}HU_{\mathrm{orb}}$ retains the
second-quantized form of $H$ with transformed integrals. Since the rotation is spin-unrestricted,
with one-particle matrices $\mathbf{U}^{\sigma} = e^{\boldsymbol{\kappa}^{\sigma,(K)}}$ for
$\sigma\in\{\alpha,\beta\}$,
\begin{equation}
\tilde{h}^{\sigma,(K)}_{pq} = \sum_{ij}U^{\sigma}_{ip}h^{\sigma}_{ij}U^{\sigma}_{jq},
\qquad
\tilde{g}^{\sigma\tau,(K)}_{pqrs} = \sum_{ijkl}U^{\sigma}_{ip}U^{\sigma}_{jq}g^{\sigma\tau}_{ijkl}U^{\tau}_{kr}U^{\tau}_{ls},
\label{eq:dressed_integrals}
\end{equation}
in chemists' notation $g_{pqrs} = (pq|rs)$. The dressed Hamiltonian serves two purposes: it is the
Hamiltonian on which the DMRG reference calculations for the overlap analysis are performed, and it
is the operator on which phase estimation would be performed, with the circuit minus its final
orbital rotation as input state. For the latter, dressing must neither change the outcome of phase
estimation nor increase its cost.

\subsection*{Dressing does not change the outcome}

Since $\tilde{H}$ is related to $H$ by a unitary transformation, both have the same eigenvalues, and
every eigenstate $\ket{E_k}$ of $H$ corresponds to the eigenstate $U_{\mathrm{orb}}^{\dagger}\ket{E_k}$
of $\tilde{H}$ at the same energy. Writing the prepared state as
$\ket{\Psi} = U_{\mathrm{orb}}\ket{\Phi}$, where $\ket{\Phi}$ is prepared by the circuit without its
final orbital rotation,
\begin{equation}
\braket{E_k}{\Psi} = \bra{E_k}U_{\mathrm{orb}}\ket{\Phi} = \bigl(\bra{E_k}U_{\mathrm{orb}}\bigr)\ket{\Phi},
\end{equation}
so the overlap of $\ket{\Psi}$ with $\ket{E_k}$ equals the overlap of $\ket{\Phi}$ with the
corresponding eigenstate of $\tilde{H}$. Phase estimation on $\tilde{H}$ with input $\ket{\Phi}$
therefore returns the same energies with the same probabilities as phase estimation on $H$ with input
$\ket{\Psi}$. The rotations act separately on $\alpha$ and $\beta$ orbitals and conserve particle
number, so $\tilde{H}$ has the same particle-number and $S_z$ symmetries as $H$. The dressing is thus
exact and introduces no approximation.

\subsection*{Dressing does not increase the cost}

\begin{figure}[htbp]
\centering
\includegraphics[width=\textwidth]{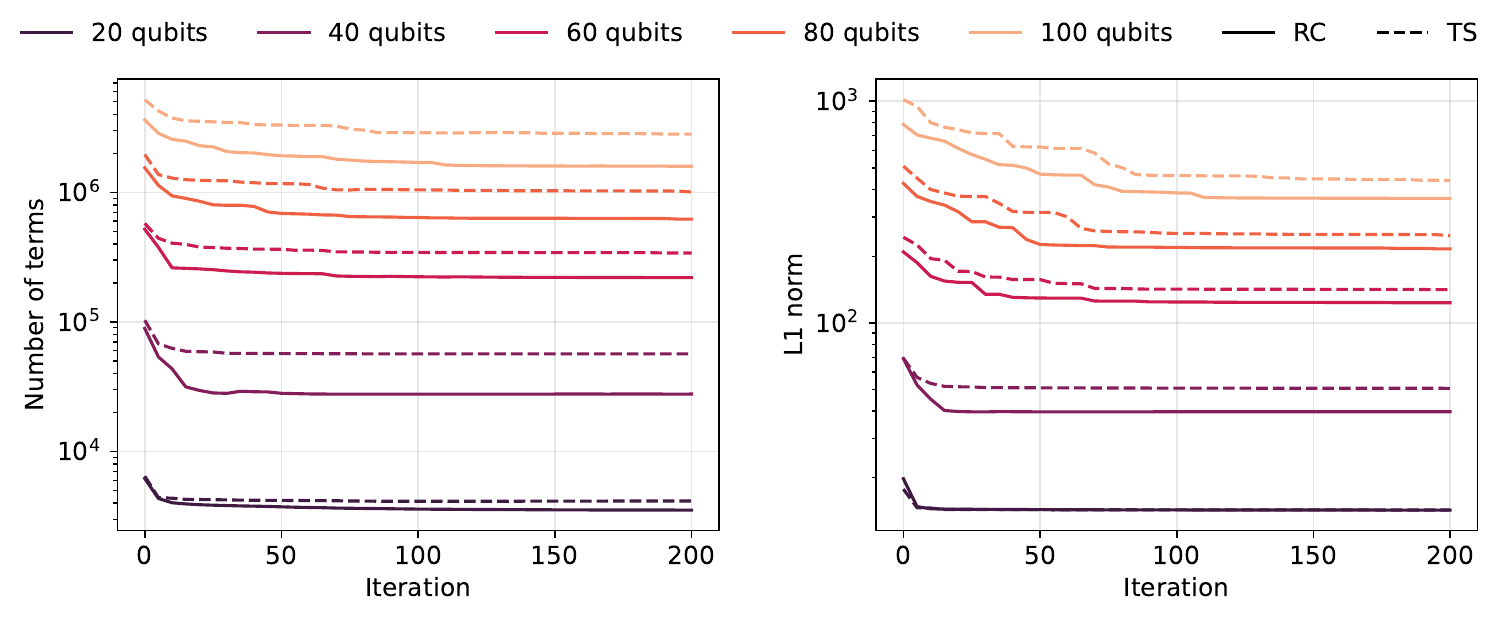}
\caption{Impact of dressing on the Hamiltonian. Left: number of Pauli terms needed to reach 99\% of
the operator norm. Right: $L_1$ norm of the Hamiltonian coefficients. Both are shown against the
number of ADAPT-VMPE iterations, for the RC (solid) and TS (dashed) of each active space, and both
decrease.}
\label{fig:dressing}
\end{figure}

The spectrum is unchanged but the coefficients are not, so the cost of phase estimation could in
principle rise. We monitor two standard indicators: the $L_1$ norm of the coefficients of the qubit
Hamiltonian, and the number of Pauli terms required to reach 99\% of the operator norm. In
qubitization-based phase estimation the $L_1$ norm sets the number of applications of the block
encoding while the number of terms sets the cost of each~\cite{babbush2018encoding,lee2021even}; in
product-formula implementations the number of terms likewise sets the cost of each Trotter
step~\cite{wecker2014gate,hastings2015improving}. Since every Majorana monomial maps to a single Pauli
string under any fermion-to-qubit mapping, both indicators are independent of that choice. The $L_1$
norm of an electronic Hamiltonian is not invariant under orbital rotations, and orbital
transformations have been used deliberately to reduce it~\cite{koridon2021orbital}. We observe the
same effect here: both indicators decrease with the number of ADAPT-VMPE iterations, most of the
reduction occurring in the first iterations where the orbital rotations change most rapidly
(Supplementary Fig.~\ref{fig:dressing}). Dressing therefore does not increase, and in fact reduces,
the cost of phase estimation, making it the preferred option in this setting. The cost of the
alternative, implementing the rotations explicitly, is shown in
Supplementary Fig.~\ref{fig:tcount_explicit}.

\begin{figure}[htbp]
\centering
\includegraphics[width=0.62\textwidth]{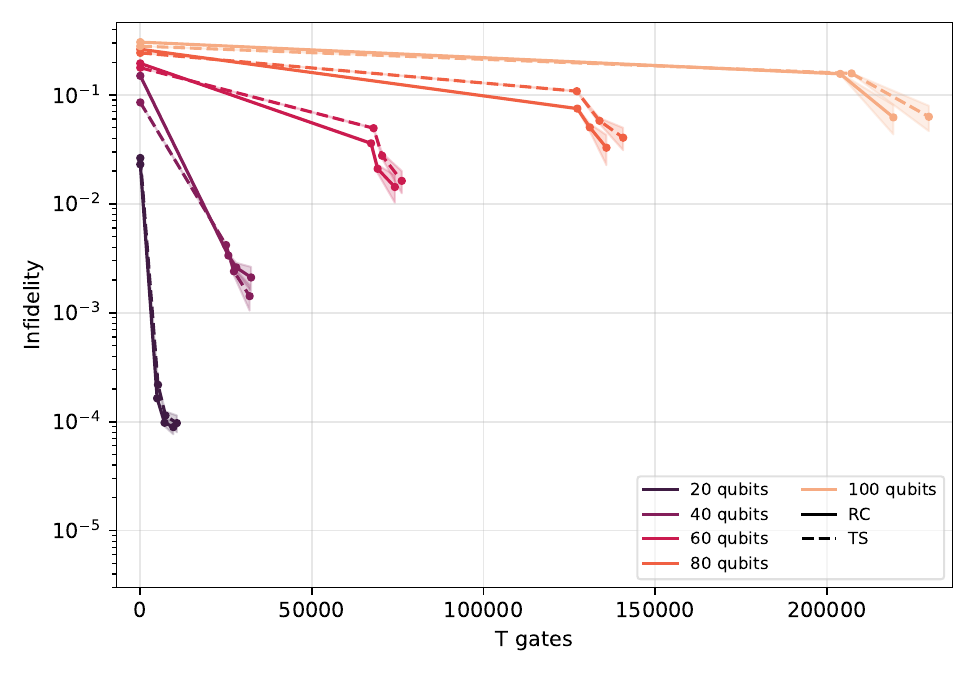}
\caption{Infidelity with the ground state against $T$-gate count for the ADAPT-VMPE circuits with the
orbital rotations implemented explicitly in the circuit, rather than dressed into the Hamiltonian.
Markers correspond to 50, 100 and 200 iterations and shaded regions to the overlap bounds of
\ref{sec:overlap}. Compared with the dressed case in Fig.~5c of
the main text the $T$ count rises by about two orders of magnitude, since the spin-unrestricted
orbital rotations contain $\mathcal{O}(n^2)$ independent parameters for $n$ active spatial orbitals,
each contributing non-Clifford rotations; even then the count remains far below the
phase-estimation estimates discussed in the main text, so explicit implementation stays viable where
dressing is undesirable. The reported infidelities are evaluated against the DMRG reference states before Clifford$+T$ synthesis. The $T$ counts were computed for a target synthesis infidelity of $\eta=0.01$ using \texttt{pygridsynth}.}
\label{fig:tcount_explicit}
\end{figure}

\section{Overlap estimation and rigorous bounds}
\label{sec:overlap}

Majorana propagation approximates expectation values efficiently but does not construct the wave
function, so overlaps must be obtained separately. We simulate the ADAPT-VMPE circuits, excluding the
orbital rotations, with a sparse-wave-function simulator~\cite{steiger2024sparse} and evaluate their
overlap with the DMRG state of the correspondingly dressed Hamiltonian. For the comparison to be on
an equal footing both methods must work in the same orbital basis: ADAPT-VMPE optimizes orbital
rotations within the active space together with the circuit parameters, whereas a standard
active-space DMRG calculation uses a fixed basis. Active--active rotations are redundant for the
exact active-space energy and are therefore excluded in standard
DMRG-SCF~\cite{zgid2008density,ghosh2008orbital}; they become non-redundant once the bond dimension is
truncated, since the orbital basis then affects the entanglement structure and hence the accuracy of
the MPS. We therefore transfer the rotation optimized by ADAPT-VMPE to the DMRG calculation by
dressing the Hamiltonian, using the unrestricted integrals of Eq.~\eqref{eq:dressed_integrals} as
input; the computational setup otherwise follows that of the benchmark DMRG calculations
(\ref{sec:dmrg}).

\subsection{Determinant coefficients from the MPS}

Let $\ket{\chi}$ be a matrix product state on $K$ spatial orbitals with site tensors $A^{[k]}$ whose
physical index $n_k$ runs over the four local states $\{0,\alpha,\beta,2\}$. A determinant $D$ fixes
one value $n_k(D)$ at every site, and its coefficient is the corresponding matrix product,
\begin{equation}
\braket{D}{\chi} = A^{[1]}_{n_1(D)}A^{[2]}_{n_2(D)}\cdots A^{[K]}_{n_K(D)},
\label{eq:amp}
\end{equation}
the open boundary indices being one-dimensional. Coefficients are reported in the convention in which
all $\alpha$ creation operators precede all $\beta$ ones, which differs from the site ordering of
Eq.~\eqref{eq:amp} by the permutation parity
\begin{equation}
\xi(D) = (-1)^{\nu(D)},\qquad
\nu(D) = \sum_{p} b_p\,\bigl|\{\,q>p : a_q = 1\,\}\bigr| ,
\label{eq:sign}
\end{equation}
with $a_p,b_p\in\{0,1\}$ the $\alpha$ and $\beta$ occupations of orbital $p$, so that
$c_D = \xi(D)\braket{D}{\chi}$.

The established use of Eq.~\eqref{eq:amp} is to extract every determinant whose coefficient exceeds a
threshold, by traversing the tree of partial occupations and
pruning~\cite{Lee2021,zhai2023block2}. Carrying the partial contraction
$v^{(k)}(n_1,\dots,n_k) = A^{[1]}_{n_1}\cdots A^{[k]}_{n_k}$ on a right-canonical state, everything
below site $k$ is orthonormal, so the total weight of all completions of a given prefix is exactly
$\norm{v^{(k)}}^2$ and hence $|c_D|\le\norm{v^{(k)}}$ for each. Discarding a branch when
$\norm{v^{(k)}}\le\varepsilon$ therefore cannot lose any determinant with $|c_D|>\varepsilon$, and the
enumeration $\mathcal{D}_\varepsilon = \{D : |c_D|>\varepsilon\}$ is exact above the threshold rather
than approximate. This procedure provides the Hartree--Fock determinant coefficients quoted in the
main text.

For the overlap calculation the set of determinants is supplied rather than discovered: $\{D_I\}$ is
the support of the circuit statevector, projected onto the $(N,2S_z)$ sector of the state. No
threshold is applied, so a determinant the state does not occupy returns an exact zero rather than
being omitted, and coefficients are returned in the order supplied. A determinant outside the
$(N,2S_z)$ sector of $\ket{\Psi}$ is rejected rather than evaluated, since a zero returned by symmetry
would be indistinguishable from a zero returned because the state does not occupy it.

\subsection{Bounds on the overlap}

Let $\mathcal{H}$ be the $2^n$-dimensional state space with computational basis $\{\ket{b}\}$. The
simulation alternates exact unitaries with truncations,
\begin{equation}
\ket{\psi_i} = U_i\ket{\psi_{i-1}},\qquad
\ket{\tilde\varphi_i} = T_iU_i\ket{\tilde\varphi_{i-1}},\qquad i = 1,\dots,m,
\end{equation}
starting from the same normalized state $\ket{\psi_0} = \ket{\tilde\varphi_0}$, the computational
basis state representing the Hartree--Fock determinant, where $T_i$ is the orthogonal projector onto
the basis states whose amplitude exceeds a threshold $\eta$ in modulus. A tilde marks every state
resulting from the sparse-wave-function simulation, which is in general subnormalized; we write
$\ket{\psi} = \ket{\psi_m}$ for the exact normalized state and $\ket{\tilde\varphi} = \ket{\tilde\varphi_m}$
for the simulated one. The unitary is applied exactly first and the coefficients dropped only
afterward. Since $U_i = \exp(-\mathrm{i}tP)$ for some real $t$ and Pauli operator $P$,
$U_i\ket{\tilde\varphi_{i-1}}$ is spanned by at most twice as many computational basis states as
$\ket{\tilde\varphi_{i-1}}$, and $\eta$ trades the exponential growth of that support against the
accuracy of the approximation.

The goal is to estimate the fidelity $F = |\braket{\chi}{\psi}|^2$ with the target state $\ket{\chi}$,
here the MPS produced by DMRG for the Hamiltonian dressed with the ADAPT-VMPE orbital rotations,
using $\ket{\tilde\varphi}$ in place of $\ket{\psi}$. Note that the circuit without active rotations
has the same overlap with this state as the circuit with active rotations has with the ground state of
the original Hamiltonian, by unitarity of the rotations; since the rotations are implemented to
numerical precision, the only source of numerical error is the truncation. We define:
\begin{enumerate}
\item the per-gate discarded norms $\varepsilon_i = \norm{(\Id-T_i)U_i\ket{\tilde\varphi_{i-1}}}$ and
their sum $\norm{\varepsilon}_1 = \sum_{i=1}^{m}\varepsilon_i$;
\item the norm of the truncated state $L \coloneqq \norm{\ket{\tilde\varphi}} = \sqrt{\braket{\tilde\varphi}{\tilde\varphi}} \le 1$,
assumed positive throughout, and the normalized simulated state $\ket{\varphi} = \ket{\tilde\varphi}/L$;
\item the measured overlap $\tilde F_{\mathrm{est}} = |\braket{\chi}{\tilde\varphi}|^2$ and its
normalized version $F_{\mathrm{est}} = \tilde F_{\mathrm{est}}/L^2 = |\braket{\chi}{\varphi}|^2$.
\end{enumerate}
Even with $\ket{\chi}$ given as an MPS, $\tilde F_{\mathrm{est}}$ can be computed exactly and
efficiently, since $\ket{\tilde\varphi}$ is a superposition of a manageable number of computational
basis states and it suffices to evaluate the MPS coefficients for those states; by construction the
coefficients of $\ket{\tilde\varphi}$ vanish for the rest. The bounds below therefore account
rigorously for the truncation of the sparse-wave-function simulation, and the only remaining
approximation is the convergence of the DMRG reference state $\ket{\chi}$ to the true ground state.

\begin{lemma}\label{lem:linear}
$\displaystyle \norm{\ket{\psi}-\ket{\tilde\varphi}} \leq \norm{\varepsilon}_1$.
\end{lemma}

\begin{proof}
Put $e_i = \norm{\ket{\psi_i}-\ket{\tilde\varphi_i}}$, so $e_0 = 0$ since
$\ket{\tilde\varphi_0} = \ket{\psi_0}$. Inserting and subtracting the intermediate vector
$U_i\ket{\tilde\varphi_{i-1}}$ and applying the triangle inequality,
\begin{align}
e_i &= \norm{U_i\ket{\psi_{i-1}} - T_iU_i\ket{\tilde\varphi_{i-1}}} \notag\\
&\leq \underbrace{\norm{U_i\left(\ket{\psi_{i-1}}-\ket{\tilde\varphi_{i-1}}\right)}}_{=\,e_{i-1}\ \text{(unitarity)}}
+ \underbrace{\norm{(\Id-T_i)U_i\ket{\tilde\varphi_{i-1}}}}_{=\,\varepsilon_i}
= e_{i-1} + \varepsilon_i .
\end{align}
Telescoping from $i=1$ to $m$ gives $e_m \leq \sum_i\varepsilon_i = \norm{\varepsilon}_1$.
\end{proof}

\begin{lemma}\label{lem:renorm}
$\norm{\ket{\tilde\varphi}-\ket{\varphi}} = 1-L$ and
$\norm{\ket{\psi}-\ket{\varphi}} \leq \delta' \coloneqq \norm{\varepsilon}_1 + (1-L)$.
\end{lemma}

\begin{proof}
By definition $\ket{\tilde\varphi} = L\ket{\varphi}$, so
$\ket{\tilde\varphi}-\ket{\varphi} = (L-1)\ket{\varphi}$ has norm $|L-1|$, and $L\le1$ because each
$T_i$ is a contraction. The second claim is the triangle inequality
$\norm{\ket{\psi}-\ket{\varphi}} \leq \norm{\ket{\psi}-\ket{\tilde\varphi}} + \norm{\ket{\tilde\varphi}-\ket{\varphi}}$
combined with Supplementary Lemma~\ref{lem:linear}.
\end{proof}

\begin{lemma}\label{lem:chord}
Let the error angle $\Delta$ be defined as
\begin{equation}
\Delta \coloneqq
\begin{cases}
\arccos\left(1-\tfrac{1}{2}\delta'^2\right) & \text{if } \delta'\le2,\\[2pt]
\tfrac{\pi}{2} & \text{if } \delta'>2 .
\end{cases}
\label{eq:Delta}
\end{equation}
Then $\arccos|\braket{\varphi}{\psi}| \leq \Delta$.
\end{lemma}

\begin{proof}
We first show that for normalized $\ket{u},\ket{v}$ with $\norm{\ket{u}-\ket{v}}\le d\le 2$,
$|\braket{u}{v}| \geq 1-\tfrac{1}{2}d^2$. Expanding the square,
\begin{equation}
\norm{\ket{u}-\ket{v}}^2 = \braket{u}{u} + \braket{v}{v} - 2\,\mathrm{Re}\braket{u}{v}
= 2 - 2\,\mathrm{Re}\braket{u}{v} \geq 2 - 2|\braket{u}{v}| ,
\end{equation}
since $\mathrm{Re}\,z \le |z|$. Rearranging and using $\norm{\ket{u}-\ket{v}}\le d$ gives the claim;
applying the decreasing function $\arccos$ yields
$\arccos|\braket{u}{v}| \le \arccos(1-\tfrac{1}{2}d^2)$. By Supplementary Lemma~\ref{lem:renorm},
$\norm{\ket{\psi}-\ket{\varphi}}\le\delta'$. If $\delta'\le2$, applying the bound with $d = \delta'$,
$\ket{u} = \ket{\varphi}$ and $\ket{v} = \ket{\psi}$ gives
$\arccos|\braket{\varphi}{\psi}| \le \arccos(1-\tfrac{1}{2}\delta'^2) = \Delta$. If $\delta'>2$ the
bound is vacuous, but $\Delta = \pi/2$ trivially bounds $\arccos|\braket{\varphi}{\psi}|$, which always
lies in $[0,\pi/2]$.
\end{proof}

The final bound uses the Bures angle $A(\ket{u},\ket{v}) = \arccos|\braket{u}{v}| \in [0,\pi/2]$,
whose argument is the square root of the fidelity between the two states. The Bures angle is a metric
and in particular satisfies the triangle inequality (Sec.~9.2.2 of ref.~\citenum{nielsen2010quantum}),
from which
\begin{equation}
A(\ket{\chi},\ket{\varphi}) - A(\ket{\varphi},\ket{\psi})
\leq A(\ket{\chi},\ket{\psi}) \leq
A(\ket{\chi},\ket{\varphi}) + A(\ket{\varphi},\ket{\psi}) .
\label{eq:sandwich}
\end{equation}

\begin{theorem}\label{thm:bures}
Let $L>0$, let $\theta = \arccos\sqrt{F_{\mathrm{est}}} \in [0,\tfrac{\pi}{2}]$, and let $\Delta$ be
the error angle of Eq.~\eqref{eq:Delta}. Then
\begin{equation}
\cos^2\left(\min\left(\tfrac{\pi}{2},\theta+\Delta\right)\right)
\leq F \leq
\cos^2\left(\max\left(0,\theta-\Delta\right)\right) .
\label{eq:main_bound}
\end{equation}
\end{theorem}

\begin{proof}
$A(\ket{\chi},\ket{\psi}) = \arccos\sqrt{F}$, and by definition $A(\ket{\chi},\ket{\varphi}) = \theta$,
while Supplementary Lemma~\ref{lem:chord} gives $A(\ket{\varphi},\ket{\psi}) \le \Delta$.
Substituting both into Eq.~\eqref{eq:sandwich},
\begin{equation}
\theta - \Delta \leq \arccos\sqrt{F} \leq \theta + \Delta .
\end{equation}
Since $\arccos\sqrt{F}\in[0,\pi/2]$, the bounds $\theta\mp\Delta$ may be clipped to that interval
without weakening the inequalities. Applying $t\mapsto\cos^2 t$, which is decreasing on $[0,\pi/2]$
and therefore reverses them, yields Eq.~\eqref{eq:main_bound}.
\end{proof}

The lower bounds quoted in the main text, 91.9\% for the RC and 92.0\% for the TS at 100 qubits,
follow from the left-hand side of Eq.~\eqref{eq:main_bound}.

\section{Fault-tolerant transpilation}
\label{sec:transpilation}

The usual model for fault-tolerant transpilation assumes hardware implementing arbitrary Clifford
operations and $T$ gates~\cite{nielsen2010quantum}, with cost measured by the $T$ count, which is
expected to dominate. The circuits produced by ADAPT-VMPE have the form
\begin{equation}
\prod_{m=1}^{M}\exp(-\mathrm{i}t_m G_m)\ket{\mathrm{HF}},
\end{equation}
where $G_m$ is a Hermitian generator given by a linear combination of commuting Pauli operators and
$t_m$ are real coefficients. For a large family of fermion-to-qubit
mappings~\cite{miller2023bonsai}, $\ket{\mathrm{HF}}$ is implemented by Clifford $X$ gates alone, while
$\exp(-\mathrm{i}t_mG_m)$ transpiles into Clifford operations and single-qubit $Z$ rotations, for
which Clifford circuits can be found with the method of ref.~\citenum{miller2026treespilation}. Since
we do not minimize CNOT counts, we use the Jordan--Wigner mapping~\cite{jordan1928uber} and the method
in the appendix of that reference, with all-to-all connectivity; neither choice affects the final $T$
count.

Since $Z$ rotations are the only non-Clifford single-qubit gates in this decomposition, the synthesis
error budget targets them. The goal is a circuit representing a state $\ket{\tilde\psi}$ with
infidelity at most $\eta\in(0,1]$ with respect to $\ket{\psi}$,
\begin{equation}
1-\left|\braket{\psi}{\tilde\psi}\right|^2 \le \eta ,
\label{eq:goal}
\end{equation}
noting that $\eta = 0$ is unattainable for general $t_m$, since a continuously parameterized space of
states is being approximated by a discrete space of Clifford$+T$ circuits. The procedure is:
\begin{enumerate}
\item optionally extract the active rotations and dress them onto the Hamiltonian, which is exact
since active rotations map second-quantized operators to second-quantized operators, and permits more
efficient synthesis~\cite{chakraborty2026scalablequantumcircuitgeneration,miller2025simulation};
\item map the remaining ansatz under the Jordan--Wigner mapping, the choice of product-preserving
ternary-tree mapping~\cite{miller2023bonsai,miller2026treespilation} having no effect on the final $T$ count;
\item remove all gates with $|t_m| \le 10^{-8}$, which in practice removes no gate added during the
ADAPT-VMPE stage but may remove negligible active rotations;
\item apply first-order Trotterization to the active rotations, the only gates whose generators
involve more than two Pauli operators; this is exact because the Pauli operators in those generators
commute, after which all non-Clifford operations are of the form $\exp(-\mathrm{i}t'_kP_k)$;
\item decompose each $\exp(-\mathrm{i}t'_kP_k)$ into Clifford operations and a single-qubit $Z$
rotation of angle $\theta_k$ with the method of ref.~\citenum{miller2026treespilation};
\item replace each of the $K$ non-Clifford $Z$ rotations with its Clifford$+T$ approximation from
PyGridSynth~\cite{yamamoto2026pygridsynth}, using \texttt{gridsynth\_gates} with fixed tolerance
$\varepsilon = 2\sin(\arcsin\sqrt{\eta}/K)$.
\end{enumerate}

We now show that this per-rotation error allocation ensures Eq.~\eqref{eq:goal}. For a unitary $R$
write $\mathcal{R}(\rho) = R\rho R^{\dagger}$ for its quantum channel. For each exact $Z$ rotation
$R_i$, PyGridSynth returns an approximation $\widetilde{R}_i$ whose channel satisfies the
diamond-norm guarantee
\begin{equation}
\left\|\mathcal{R}_i - \widetilde{\mathcal{R}}_i\right\|_{\diamond} \le \varepsilon
\label{eq:diamond}
\end{equation}
for the requested tolerance~\cite{yamamoto2026pygridsynth}, and we select the same tolerance for every
rotation,
\begin{equation}
\varepsilon = 2\sin\!\left(\frac{\arcsin\sqrt{\eta}}{K}\right),\qquad \eta\in(0,1],\ K\ge1 .
\label{eq:allocation}
\end{equation}

\begin{lemma}\label{lem:one-gate}
For any pure state $\ket{v}$, including one entangled with qubits on which the rotation acts
trivially,
\begin{equation}
A\!\left(R_i\ket{v},\widetilde{R}_i\ket{v}\right) \le \arcsin\!\left(\frac{\varepsilon}{2}\right).
\label{eq:one-gate-angle}
\end{equation}
\end{lemma}

\begin{proof}
Put $\rho_i = \mathcal{R}_i(\ket{v}\!\bra{v})$ and
$\widetilde\rho_i = \widetilde{\mathcal{R}}_i(\ket{v}\!\bra{v})$. By the definition of the diamond
norm and Eq.~\eqref{eq:diamond},
\begin{equation}
\tfrac{1}{2}\trnorm{\rho_i-\widetilde\rho_i}
\le \tfrac{1}{2}\left\|\mathcal{R}_i-\widetilde{\mathcal{R}}_i\right\|_{\diamond}
\le \frac{\varepsilon}{2}.
\end{equation}
The trace distance between pure states obeys
\begin{equation}
\tfrac{1}{2}\trnorm{\rho_i-\widetilde\rho_i}
= \sqrt{1-\left|\bra{v}R_i^{\dagger}\widetilde{R}_i\ket{v}\right|^2}
= \sin A\!\left(R_i\ket{v},\widetilde{R}_i\ket{v}\right).
\end{equation}
Both sides lie in $[0,1]$ and $\arcsin$ is increasing there, so applying $\arcsin$ proves the claim.
\end{proof}

Write the original circuit as $U = U_L\cdots U_1$ and its synthesized version as
$\widetilde{U} = \widetilde{U}_L\cdots\widetilde{U}_1$, where $\widetilde{U}_j = U_j$ for Clifford
gates and each non-Clifford $U_j$ is replaced by a unitary approximating it within the requested
tolerance. Define hybrid circuits $C_0,\dots,C_K$ in which $C_k$ uses the synthesized rotation at the
first $k$ changed positions and the exact rotation at the rest, so that $C_0 = U$ and
$C_K = \widetilde{U}$. For a fixed pure input $\ket{\phi}$ let $\ket{\psi_k} = C_k\ket{\phi}$.
Consecutive states differ at exactly one rotation, all gates after that rotation are identical, and
the Bures angle is invariant under a common unitary, so Supplementary Lemma~\ref{lem:one-gate} gives
\begin{equation}
A(\ket{\psi_{k-1}},\ket{\psi_k}) \le \arcsin\!\left(\frac{\varepsilon}{2}\right).
\label{eq:hybrid-step}
\end{equation}

\begin{lemma}\label{lem:sum}
With $\ket{\psi}\equiv\ket{\psi_0} = U\ket{\phi}$ and
$\ket{\tilde\psi}\equiv\ket{\psi_K} = \widetilde{U}\ket{\phi}$ the exact and synthesized outputs on
the same input,
\begin{equation}
A(\ket{\psi},\ket{\tilde\psi}) \le K\arcsin\!\left(\frac{\varepsilon}{2}\right).
\label{eq:angle-sum}
\end{equation}
\end{lemma}

\begin{proof}
The Bures angle is a metric on pure states (Sec.~9.2.2 of ref.~\citenum{nielsen2010quantum}), so
repeated use of its triangle inequality along the hybrid sequence gives
\begin{equation}
A(\ket{\psi_0},\ket{\psi_K}) \le \sum_{k=1}^{K}A(\ket{\psi_{k-1}},\ket{\psi_k})
\le K\arcsin\!\left(\frac{\varepsilon}{2}\right),
\end{equation}
using Eq.~\eqref{eq:hybrid-step}.
\end{proof}

\begin{theorem}\label{thm:correctness}
The procedure above with tolerance Eq.~\eqref{eq:allocation} guarantees
$1-\left|\braket{\psi}{\tilde\psi}\right|^2 \le \eta$ for the exact output $\ket{\psi} = U\ket{\phi}$
and the synthesized output $\ket{\tilde\psi} = \widetilde{U}\ket{\phi}$, for every pure input
$\ket{\phi}$.
\end{theorem}

\begin{proof}
Substituting Eq.~\eqref{eq:allocation} into Supplementary Lemma~\ref{lem:sum},
\begin{align}
A(\ket{\psi},\ket{\tilde\psi}) = A(\ket{\psi_0},\ket{\psi_K})
&\le K\arcsin\!\left[\sin\!\left(\frac{\arcsin\sqrt{\eta}}{K}\right)\right]
= K\,\frac{\arcsin\sqrt{\eta}}{K} = \arcsin\sqrt{\eta},
\end{align}
where $0 \le \arcsin\sqrt{\eta}/K \le \pi/2$, so $\arcsin(\sin x) = x$ on the required interval. By
the definition of the Bures angle,
$1-\left|\braket{\psi}{\tilde\psi}\right|^2 = \sin^2 A(\ket{\psi},\ket{\tilde\psi})$, and since the
sine is increasing on $[0,\pi/2]$,
\begin{equation}
1-\left|\braket{\psi}{\tilde\psi}\right|^2 = \sin^2 A(\ket{\psi},\ket{\tilde\psi})
\le \sin^2\!\left(\arcsin\sqrt{\eta}\right) = \eta .
\end{equation}
\end{proof}
All $T$ counts reported in the main text use $\eta=0.01$, corresponding to a guaranteed fidelity of at least 0.99 between the synthesized and exact circuit states. The overlap bounds with the DMRG reference states are evaluated before synthesis.

\clearpage
\bibliography{references}